\documentclass[11pt,a4paper]{amsart}

\usepackage[foot]{amsaddr}

\usepackage{amsthm}
\usepackage{amsmath}
\usepackage{amssymb}
\usepackage{amsfonts}
\usepackage{enumitem}
\usepackage{bm}
\usepackage[top=3cm,bottom=3cm,left=2.5cm,right=2.5cm]{geometry}
\usepackage{enumitem}
\usepackage[dvipsnames]{xcolor}
\usepackage{graphicx}
\usepackage{multirow}
\usepackage{url}
\usepackage{booktabs}
\usepackage{soul}
\usepackage{tikz}
\usepackage{pgfplots}
\pgfplotsset{compat=1.17}
\usepgfplotslibrary{groupplots}
\usepackage{subfigure}
\usepackage[normalem]{ulem}
\usepackage{placeins}

\newtheorem{theorem}{Theorem}
\newtheorem{lemma}[theorem]{Lemma}
\newtheorem{proposition}[theorem]{Proposition}

\newtheorem{definition}{Definition}
\newtheorem{remark}{Remark}

\numberwithin{equation}{section}

\newcommand{\angstrom}{\mbox{\normalfont\AA}}

\def\Z{\mathbb{Z}}
\def\R{\mathbb{R}}

\def\bbS{\mathbb{S}}

\def\br{{\bm r}}

\def\bn{{\bm n}}
\def\bnu{{\bm \nu}}
\def\bL{{\bm L}}

\def\calB{\mathcal{B}}
\def\calT{\mathcal{T}}

\def\rcut{r_{\rm cut}}

\def\<{\langle}
\def\>{\rangle}

\newcommand\blfootnote[1]{%
  \begingroup
  \renewcommand\thefootnote{}\footnote{#1}%
  \addtocounter{footnote}{-1}%
  \endgroup
}

\newcommand{\norm}[1]{\left\lVert#1\right\rVert}
\newcommand{\bk}{\mathbf{k}}
\newcommand{\bu}{\mathbf{u}}
\newcommand{\ba}{\mathbf{a}}

\newcommand{\sY}{\mathcal{Y}}                 
\newcommand{\tp}{^{\top}}
\newcommand{\hess}{\nabla\nabla\tp}
\newcommand{\gau}[1]{\gamma_{#1}}             
\newcommand{\smin}{s_{\min}}
\newcommand{\smax}{s_{\max}}
\def\so{s_0}                                
\newcommand{\lmax}{\ell_{\max}}
\newcommand{\Pmax}{P_{\max}}
\newcommand{\Ns}{N_{s}}
\newcommand{\Nrad}{N_{\mathrm{rad}}}
\newcommand{\cA}{\mathcal{A}}                 
\newcommand{\raw}{\chi}                       
\newcommand{\ii}{\mathrm{i}}

\DeclareMathOperator{\Tr}{Tr}
\DeclareMathOperator{\diag}{diag}
\DeclareMathOperator{\erf}{erf}
\DeclareMathOperator{\cut}{cut}

\title{Ewaldian dualectics}

\author{Victoria Valeeva}
\address{Department of Mathematics,
University of British Columbia,
1984 Mathematics Road,
Vancouver, BC, V6T 1Z2}
\email{vicval@math.ubc.ca}

\date{\today}

\begin{document}

\begin{abstract}
    \textit{Thesis.} Ewald summation is long-range, but defined only for pair interactions. \textit{Antithesis.} The atomic cluster expansion is many-body, but defined only within a cutoff radius. \textit{Synthesis.} We reconcile the two on the dual lattice: by Poisson summation, an $n$-body energy of a periodic system reduces, term by term, to $n-1$ particle-mesh sums, without a real-space cutoff, whenever its kernel is a sum of products of one-particle functions. We apply this construction to many-body dispersion, whose energy is a series of $n$-body energies with ring kernels, the traces of products of $n$ damped dipole couplings. On one GPU, the resulting method, which we call \textbf{\textit{dualectic}}, sums the two-, three- and four-body terms over all distances, $200$ to $60\,000$ times faster than direct diagonalization, and returns deterministic energies, forces and stresses. This makes long-range many-body interactions available to machine-learned interatomic potentials.
  \end{abstract}

\maketitle

\blfootnote{
    {\it Acknowledgements:} The bulk of this manuscript has been written at the Carlile psychiatric unit for the youth in North Vancouver. I would like to thank all the staff for their support and care during this time. I would also like to thank my PhD advisor, Christoph Ortner, for his support during my program and stay at the unit; along with advice on this manuscript. I would like to thank the Digital Research Alliance of Canada for providing the compute resources that made this work possible. I was supported by the Natural Sciences and Engineering Research Council of Canada (NSERC, AWD-017790, AWD-029724) and the Canadian Cancer Society (AWD-031274).
}

\blfootnote{
    {\it Code Availability:} All the code required to reproduce the results in this manuscript, along with the \textbf{\textit{dualectic}} software package, is available at \url{https://github.com/vicvaleeva/dualectic}.
}

\setcounter{tocdepth}{1}

\section{Pleasure to meet you: Introduction}
\label{sec:intro}

Machine-learned interatomic potentials (MLIPs) \cite{Drautz2019-ace, mace, nequip} write the energy of a system as a sum of atomic contributions, each depending on the atoms within a cutoff of a few \angstrom. This locality is what lets them scale linearly with the number of atoms, and it is also what removes every interaction that decays slowly. For electrostatics, a substantial body of work adds the missing part \cite{behler4g, lode, les, macepolar}. For dispersion, the common practice is a pairwise correction such as DFT-D3 \cite{d3}, whose lattice sum can be evaluated on a mesh without a real-space cutoff as in our earlier work \textit{FourierD3} \cite{fourierd3}.

Dispersion, however, is not a sum over pairs. Every atom responds to the fluctuating dipoles of all the others, and this collective response changes the lattice energies and the polymorph ordering of molecular crystals \cite{reilly2015} and the power laws of the interaction between nanostructures \cite{ambrosetti2016, hermann2017}. The many-body dispersion (MBD) model of Tkatchenko et al. \cite{mbd1, mbd_theory1, mbd_theory2} describes it with one harmonic oscillator per atom, coupled to the others through dipole fields. Its energy follows from the eigenvalues of a $3N\times 3N$ matrix for $N$ atoms, at a cost proportional to $N^3$ \cite{libmbd}, and a periodic cell takes one such matrix for every point of a grid in the Brillouin zone \cite{mbd2}.

Several works lower this cost: Poier, Lagard\`ere and Piquemal estimate the MBD energy with a stochastic Lanczos method in linear time \cite{poier2022}, and combine it with the smooth particle-mesh Ewald method for periodic systems \cite{poier2023}. Muhli, Ala-Nissila and Caro approximate MBD atom by atom, again with linear scaling \cite{muhli2025}. MBD-ML \cite{mbdml} learns the inputs of MBD, the atomic polarizabilities and $C_6$ coefficients, and keeps the eigenvalue solver.

Here, we take a different approach. We give up the exact MBD energy for the first terms of its expansion in powers of the dipole coupling, and evaluate every term deterministically, with forces, by particle-mesh sums. The construction rests on two classical devices. The first is Ewald summation \cite{ewald}: the smooth, slowly decaying part of a lattice sum over pairs is evaluated in reciprocal space, where the atoms enter only through the structure factor, and particle-mesh methods compute the structure factor with fast Fourier transforms in $O(N\log N)$ operations \cite{pme, spme}. The second is the density trick of the atomic cluster expansion (ACE) \cite{Drautz2019-ace, Dusson2022-ace}: a sum over all tuples of $n-1$ neighbours of an atom is a product of $n-1$ sums over single neighbours, whenever the summand is a product of functions of one neighbour each.

Section \ref{sec:recip_density_trick} combines the two: by Poisson summation, a translation-invariant $n$-body energy of a crystal is a sum over $n-1$ reciprocal lattice vectors of the Fourier transform of its kernel, weighted by a product of structure factors. If this transform is a sum of products of functions of one wave vector each, the sum separates, and every term costs $n-1$ sums of the Ewald type. Each such sum collects, at one atom, a field generated by all atoms of the crystal. Long-range features of this kind were introduced to machine learning as LODE \cite{lode, lode_multiscale}; here the coefficients of their products are not fitted, but computed from the kernel.

Our example is MBD: its energy expands into a series whose term of order $n$ is an $n$-body energy, with a kernel that is the trace of a ring of $n$ dipole couplings, one for every step of a closed walk through $n$ atoms. The term of order two is the pairwise energy, and the many-body part begins at order three. A ring is not a product of functions of one variable each. For a dipole coupling with Gaussian damping we prove that a ring is nevertheless an $L^2$ limit of sums of such products, with factors that are polynomials times Gaussians centred at one atom of the ring, the pivot (Section \ref{sec:basis}, Theorem \ref{thm:ring_kernel_span}).

Section \ref{approximation} analyses the error of a finite basis. Our bounds trace it to the couplings centred far from the pivot: a coupling centred at the distance $a$ takes an angular cutoff proportional to $\eta a$, where $1/\eta$ is the damping length (Lemma \ref{lem:angular}), and the bound decays only algebraically in the cutoff (Theorem \ref{thm:near_far}). Section \ref{sec:projection} turns the expansion into an algorithm. The coefficients of the kernel are integrals over free space, computed once for all cells and all $\eta$. Every ring is evaluated from an atom next to its short couplings, which leaves the energy unchanged and keeps these couplings near the pivot, up to a Gaussian tail (Proposition \ref{prop:near_at_pivot}). The coefficients are then compressed to a low rank, in a norm that models the error of the energy.

Section \ref{sec:results} compares the series truncated at $n=4$ with the diagonalization of the same model, for liquid water and for a bundle of carbon nanotubes. Apart from the truncation, the approximations change the energy by at most $0.05$ percent and the forces by $0.1$ to $0.6$ percent. The truncation itself costs $0.6$ and $2.0$ percent of the energy. Beyond $10^4$ atoms, one evaluation of the energy and the forces takes $1.1$ to $5.5$ $\mu$s per atom on one H100 80GB GPU, up to $786\,432$ atoms. Where the diagonalization fits on the same device, it is $200$ to $60\,000$ times slower, depending on its Brillouin-zone grid. In the last section, the long-range energy is added to a short-range ACE and fitted to the phosphorus data of Deringer, Caro and Cs\'anyi \cite{deringer2020}, whose energies and forces include MBD, and models truncated at the orders two, three and four are compared in molecular dynamics.

We do not claim to approximate any published variant of MBD. The polarizabilities are taken as given, the damping of the coupling does not depend on the elements, and the series is truncated. It converges if the eigenvalues of the coupling matrix, weighted by the polarizabilities, lie in $(-1,1)$, and dense, polarizable systems come close to the ends of this interval. What we approximate is the long-range many-body physics, to be combined with a short-range MLIP that learns the rest.

\section{Meat-and-potatoes: Reciprocal cluster expansion}
\label{sec:recip_density_trick}
We will be working within the standard setup of an atomic periodic cell. Let $\Lambda\subset \R^3$ be a Bravais lattice of a cell with volume $\Omega$, with $\Lambda^*=\{\bk : \bk \cdot \bL \in 2\pi\Z ,\forall \bL \in \Lambda\}$ its dual. The cell holds $N$ atoms at positions $\br_i$ with scalar weights $w_i$. We index the atoms of the crystal by pairs $a=(i,\bL)$ with $i\in\{1,\dots,N\}$ and $\bL\in\Lambda$, and write $\br_a=\br_i+\bL$ and $w_a=w_i$. Throughout, we use the Fourier convention $\hat{f}(\bk)=\int f(\br)e^{-\ii\bk\cdot\br}\,d\br$, applied in each argument for functions of several variables, with the integral taken over one cell when $f$ is $\Lambda$-periodic.
\subsection{(Ewald)$^\bn$}
\label{subsec:ewald_n}
Consider a weighted translation-invariant $n$-body energy functional
\begin{equation}
    \label{eq:n_body_energy_init}
    \boxed{E_n[\psi] = \sum_{a_1, \dots, a_n}\left(\prod_{m=1}^n w_{a_m}\right)\psi(\br_{a_1} - \br_{a_n}, \dots, \br_{a_{n-1}} - \br_{a_n})}
\end{equation}
where the \textit{pivot} $a_n=(i_n,\mathbf{0})$ runs over the cell and the other indices over all atoms of the crystal, with coincident indices included. Defining the structure factor,
\begin{equation}
    \label{eq:struc_factor}
    S(\bk)=\sum_{j=1}^N w_j e^{\ii \bk \cdot\br_j}
\end{equation}
Poisson summation \cite[Ch.~VII, Thm.~2.4 and Cor.~1.8]{stein_weiss} gives, for any continuous and integrable $\psi$ whose sum over images converges absolutely and uniformly on compact sets and whose transform is absolutely summable over $(\Lambda^*)^{n-1}$,
\begin{equation}
    \label{eq:n_body_energy_recip}
    E_n[\psi]=\frac{1}{\Omega^{n-1}}\sum_{\bk_1, \dots, \bk_{n-1}\in\Lambda^*}\hat{\psi}(\bk_1, \dots, \bk_{n-1})S\left(-\sum_{m=1}^{n-1}\bk_m\right)\prod_{m=1}^{n-1}S(\bk_m)
\end{equation}
Absolute convergence of both sides alone would not suffice \cite{katznelson_poisson}.

Writing the weighted periodic atomic density seen from atom $j$ as
\begin{equation}
    \label{eq:density_j_real}
    \rho_j(\br)=\sum_{i=1}^N w_i\sum_{\bL\in\Lambda}\delta(\br-\br_i + \br_j-\bL)
\end{equation}
induces a Fourier transform
\begin{equation}
    \label{eq:density_j_recip}
    \hat{\rho_j}(\bk)=S(-\bk)e^{\ii\bk\cdot\br_j}
\end{equation}
Substituting the density into Eq. \eqref{eq:n_body_energy_recip} gives
\begin{equation}
    \label{eq:n_body_energy_density}
    E_n[\psi]=\frac{1}{\Omega^{n-1}}\sum_{j=1}^N w_j\sum_{\bk_1, \dots, \bk_{n-1}}\hat{\psi}(\bk_1, \dots, \bk_{n-1})\prod_{m=1}^{n-1}\hat{\rho_j}(-\bk_m)
\end{equation}
\subsection{Density trick}
\label{subsec:density_trick}
The derivations above rhyme with the constructions in the Atomic Cluster Expansion (ACE) \cite{Drautz2019-ace, Dusson2022-ace}, where the \textit{pivot} $a_n$ takes place of the center of the star graph. Since our main consideration here is the $\textit{long-range}$ interaction, we weigh the density at atom $j$ with local atomic features $w_i$ and project it on a (yet-to-be-defined) basis in reciprocal space. That same cluster expansion formalism allows efficient evaluation of the energy functional given an appropriate decomposition. Consider a rank-$R$ canonical polyadic (CP) form
\begin{equation}
    \label{eq:cp_form}
    \hat{\psi_R}(\bk_1,\dots,\bk_{n-1})=\sum_{r=1}^R\prod_{m=1}^{n-1}\phi_m^{(r)}(\bk_m)
\end{equation}
with $\sum_{\bk}|\phi_m^{(r)}(\bk)|<\infty$ for all $r, m$. In Eq. \eqref{eq:n_body_energy_density}, the sums over $\bk_1,\dots,\bk_{n-1}$ then separate, and the energy of $\hat{\psi_R}$ is
\begin{equation}
    \label{eq:n_body_energy_decomp}
    E_n[\psi_R]=\frac{1}{\Omega^{n-1}}\sum_{j=1}^N w_j\sum_{r=1}^R\prod_{m=1}^{n-1}\Phi_m^{(r)}(\br_j), \hspace{0.8cm} \Phi_m^{(r)}(\br_j)=\sum_{\bk\in\Lambda^*}\phi_m^{(r)}(\bk)\hat{\rho_j}(-\bk)
\end{equation}
The only error of the method therefore comes from approximating the many-body kernel $\psi$ by a CP form, which is the subject of the following sections.

\section{Honey, would you pass me the basis?}
\label{sec:basis}
The illustrating example for our approach is MBD as conceptualized by Tkatchenko et al. \cite{mbd_theory1, mbd_theory2}, where we will be concerned with the sum below, derived from the ACFD theorem via random-phase approximation,
\begin{equation}
    \label{eq:mbd_sum}
    \frac{1}{2\pi}\int_{0}^\infty \Tr_\Omega\ln(I-\cA(\ii\omega)\calT) \, d\omega=-\frac{1}{2\pi}\int_{0}^\infty\sum_{n\geq 1}\frac{1}{n}\Tr_\Omega\left[(\cA(\ii\omega)\calT)^n\right] \, d\omega,
\end{equation}
which concerns atomistic interactions of oscillators with polarizabilities $\alpha_j(\ii\omega)$, coupled via $\cA=\diag(\alpha_j)$ with some (to be defined later) symmetric, traceless version of the dipole-dipole interaction tensor $T$, represented by the block matrix $\calT$ consisting of the blocks $T(\br_i+\bL-\br_j-\bL')$ over all atoms of the crystal. Here $\Tr_\Omega$ is the trace per cell, i.e.\ the sum of the traces of the diagonal blocks belonging to the $N$ atoms of one cell.

We stress that we do not claim to produce an efficient direct approximation to any published version or implementation of MBD such as MBD@rsSCS \cite{mbd1, mbd2}. First, we assume that the polarizabilities $\alpha_j(\ii\omega)$ are given: the short-range screening of MBD@rsSCS or other approaches like the Hirshfeld partitioning used in the Tkatchenko-Scheffler method \cite{ts} are not considered here. Second, we make certain changes in the short-range damping of the long-range dipole-dipole interaction tensor $T^{\text{lr}}$ actually used in MBD implementations - in particular, we neglect the pairwise element-dependence of the damping.

Our primary goal here is to produce an efficient approximation to the underlying \textit{physics} of long-range many-body dispersion, to be used with a short-range MLIP base that would learn the necessary corrections in the short-range damping. Existing MBD implementations evaluate the sum in Eq. $\eqref{eq:mbd_sum}$ via Hamiltonian diagonalization for coupled harmonic oscillators, and this is the only part of the original method that we will use as a reference for accuracy and timing comparisons. Hence, to prevent misconceptions about our methodology, we will refer to that reference as \textbf{pseudo-MBD} throughout the manuscript.

\subsection{Damped dipole coupling}
\label{subsec:damped_dipole_coupling}
\begin{definition}
    \label{def:damped_dipole_coupling}
    (Damped dipole coupling). Given a damping parameter $\eta > 0$, and the usual damped Coulomb potential
    \begin{align*}
        V_{\eta}(r)=\frac{\erf(\eta r)}{r}
    \end{align*}
    we define the traceless damped dipole-dipole interaction tensor as
    \begin{align*}
        \boxed{T_\eta(\br) = \left(\hess - \frac{1}{3}I\Delta\right)V_{\eta}(r)}
    \end{align*}
\end{definition}
The tensor can be re-evaluated as below,
\begin{align}
    \label{eq:dipole_tensor_radial_angular_form}
    T_\eta(\br)=D(\eta r)B(\br), \hspace{0.6cm} B(\br)=\frac{3\hat{\br}\hat{\br}^T-I}{r^3}, \hspace{0.6cm} D(x)=\erf(x)-\frac{2x}{\sqrt{\pi}}\left(1+\frac23 x^2\right)e^{-x^2}
\end{align}
which allows direct comparison with the original species-dependent tensor used by Ambrosetti et al. \cite{mbd_theory2}:
\begin{align}
\label{eq:dipole_original_mbd}
    T_{ij}^{\text{orig}}(\br) = f_{ij}(r)B(\br), \hspace{0.6cm} f_{ij}(r)=\frac{1}{1+\exp\left[-6(r/S_{ij}-1)\right]}, \hspace{0.6cm} S_{ij}=\beta(R_i+R_j)
\end{align}
where $R_i$ and $R_j$ are vdW radii and $\beta$ is a parameter fitted to an xc functional.
\begin{lemma}
    \label{lem:tensors_same_limit}
    Let $i, j$ denote any pair of atoms and $\eta > 0$ a damping parameter. As $r\to\infty$,
    \begin{align*}
        \norm{T_\eta(\br)-T_{ij}^{\text{orig}}(\br)}_2=O\left(r^{-3}e^{-6r/S_{ij}}\right)
    \end{align*}
\end{lemma}
\begin{proof}
    Since $||B(r)||_2=\frac{2}{r^3}$, it remains to show $D(\eta r)-f(r)=O\left(e^{-6r/S_{ij}}\right)$. Since $D([0,\infty))$ and $f(\R)$ lie in $[0, 1]$,
    \begin{align*}
        |D(\eta r)-f(r)|\leq \max\{1-f(r), 1-D(\eta r)\}
    \end{align*}
    Additionally,
    \begin{align*}
        0<1-f(r)=\frac{1}{1+\exp[6(r/S_{ij}-1)]}\leq e^6e^{-6r/S_{ij}}
    \end{align*}
    and, since $D(\infty)=1$,
    \begin{align*}
        0\leq 1-D(\eta r)=\frac{8}{3\sqrt{\pi}}\int_{\eta r}^{\infty} (t^3e^{-t^2/2})te^{-t^2/2} \, dt \leq \frac{8}{3\sqrt{\pi}}\left(\frac{3}{e}\right)^{\frac32}e^{-(\eta r)^2/2} < 2e^{-(\eta r)^2 / 2}
    \end{align*}
    For $r \geq 12/(\eta^2 S_{ij})$ we have $\eta^2 r^2 /2 \geq 6r/S_{ij}$ and
    \begin{align*}
        \norm{T_\eta(\br) - T_{ij}^{\text{orig}}(\br)}_2\leq \frac{2e^6}{r^3}e^{-6r/S_{ij}}
    \end{align*}
\end{proof}
In addition to exponential convergence for long-range $r$ shown above, an important introduced property is $T_\eta(\mathbf{0})=0$, which implicitly removes self-interaction, as opposed to manually enforced self-interaction removal used in original MBD \cite{mbd1, mbd2} during the construction of  the matrix $\calT$ of Eq. \eqref{eq:mbd_sum}.

\subsection{MBD as a sum of cycles}
\label{subsec:mbd_to_ewald_n}
Here we re-write the sum in Eq. \eqref{eq:mbd_sum} to bring it into the form of the $n$-body sum in Sec. \ref{subsec:ewald_n}, and show that the necessary convergence assumptions of Section \ref{sec:recip_density_trick} hold for the resulting kernel.
\begin{lemma}
    \label{lem:rings_converge}
    For every $n\geq 2$ and every atom $a_n$,
    \begin{align*}
        \sum_{a_1,\dots,a_{n-1}}\norm{T_\eta(\br_{a_n}-\br_{a_1})}_2\,\norm{T_\eta(\br_{a_1}-\br_{a_2})}_2\cdots\norm{T_\eta(\br_{a_{n-1}}-\br_{a_n})}_2<\infty
    \end{align*}
    where each of $a_1,\dots,a_{n-1}$ runs over all atoms of the crystal.
\end{lemma}
\begin{proof}
    By Eq. \eqref{eq:dipole_tensor_radial_angular_form}, $\norm{T_\eta(\br)}_2=2D(\eta r)/r^3$. Since $D(x)=\frac{8}{3\sqrt{\pi}}\int_0^x t^4e^{-t^2}\,dt\leq\min\{1,\frac{8}{15\sqrt{\pi}}x^5\}$,
    \begin{align*}
        \norm{T_\eta(\br)}_2\leq\min\left\{\frac{2}{r^{3}},\frac{16\eta^5}{15\sqrt{\pi}}r^2\right\}\leq C(1+r)^{-3}
    \end{align*}
    Let $K_{ab}=\norm{T_\eta(\br_a-\br_b)}_2$ and $s=\frac{n}{n-1}>1$. Fix an atom $a$ and let $\delta$ be the diameter of the cell. The lattice translates of the cell are disjoint, have volume $\Omega$ and hold $N$ atoms each, and those meeting the ball of radius $R$ around $\br_a$ lie in the ball of radius $R+\delta$. Hence
    \begin{align*}
        \#\{b : |\br_a-\br_b|\leq R\}\leq \frac{4\pi N}{3\Omega}(R+\delta)^3
    \end{align*}
    For $k\geq 0$, the shell $2^k\leq 1+|\br_a-\br_b|<2^{k+1}$ lies in the ball of radius $R=2^{k+1}$, so it holds at most $c\,2^{3k}$ atoms $b$ with $c=\frac{4\pi N}{3\Omega}(2+\delta)^3$, and on it $K_{ab}\leq C\,2^{-3k}$. Summing over the shells,
    \begin{align*}
        M^s:=\sup_a\sum_b K_{ab}^s\leq c\,C^s\sum_{k\geq 0}2^{3k}\,2^{-3sk}=\frac{c\,C^s}{1-2^{-3(s-1)}}<\infty
    \end{align*}
    Since $K$ is symmetric, Young's inequality \cite[Thm.~0.3.1]{sogge}, whose proof applies verbatim to sums, gives
    \begin{align*}
        \norm{Kf}_{\ell^q}\leq M\norm{f}_{\ell^p}, \hspace{0.6cm} \frac1q=\frac1p-\frac1n
    \end{align*}
    Applying this $n$ times to the unit vector $e_{a_n}$, with $\frac1p=1,\,1-\frac1n,\,\dots,\,\frac1n$,
    \begin{align*}
        \sum_{a_1,\dots,a_{n-1}}K_{a_na_1}K_{a_1a_2}\cdots K_{a_{n-1}a_n}=\left(K^ne_{a_n}\right)_{a_n}\leq\norm{K^ne_{a_n}}_{\ell^\infty}\leq M^n\norm{e_{a_n}}_{\ell^1}=M^n
    \end{align*}
\end{proof}
\begin{remark}
    \label{rem:rings_converge_variants}
    The proof of Lemma \ref{lem:rings_converge} uses only the bound $\norm{T_\eta(\br)}_2\leq C(1+r)^{-3}$ and the count of atoms in a ball. It therefore holds verbatim with the atoms of the crystal replaced by the points of the lattice $\Lambda$. It also holds with the sums replaced by integrals over $\R^3$: with $M^s=\int_{\R^3}\norm{T_\eta(\br)}_2^s\,d\br<\infty$, Young's inequality \cite[Thm.~0.3.1]{sogge} gives
    \begin{align*}
        \int\norm{T_\eta(\mathbf{u}_1)}_2\,\norm{T_\eta(\mathbf{u}_1-\mathbf{u}_2)}_2\cdots\norm{T_\eta(\mathbf{u}_{n-1})}_2\,d\mathbf{u}_1\cdots d\mathbf{u}_{n-1}\leq M^n
    \end{align*}
    so that the ring kernel $\psi_n$ of Eq. \eqref{eq:ring_kernel} is integrable.
\end{remark}
\begin{lemma}
    \label{lem:cycles_from_stars}
    Let the polarizabilities $\alpha_j$ be scalar, let $T=T_\eta$ and, for $n\geq 2$, define the \textit{ring kernel}
    \begin{equation}
        \label{eq:ring_kernel}
        \boxed{\psi_n(\mathbf{u}_1,\dots,\mathbf{u}_{n-1})=\Tr\left[T(\mathbf{u}_1)\,T(\mathbf{u}_1-\mathbf{u}_2)\cdots T(\mathbf{u}_{n-2}-\mathbf{u}_{n-1})\,T(\mathbf{u}_{n-1})\right]}
    \end{equation}
    Then, with the weights $w_i=\alpha_i$ in Eq. \eqref{eq:n_body_energy_init},
    \begin{equation}
        \label{eq:trace_is_ring_energy}
        \Tr_\Omega\left[(\cA\calT)^n\right]=E_n[\psi_n], \hspace{0.6cm} n\geq 2,
    \end{equation}
    and $\Tr_\Omega\left[\cA\calT\right]=0$. Consequently, the sum in Eq. \eqref{eq:mbd_sum} equals
    \begin{equation}
        \label{eq:mbd_sum_rings}
        -\frac{1}{2\pi}\int_{0}^\infty\sum_{n\geq 2}\frac{1}{n}E_n[\psi_n] \, d\omega, \hspace{0.6cm} w_i=\alpha_i(\ii\omega)
    \end{equation}
\end{lemma}
\begin{proof}
Each atom of the crystal is a pair $a=(i, \bL)$ with $i\in \{1, \dots, N\}$ and $\bL\in \Lambda$. Writing $\br_a=\br_i + \bL$ and $\alpha_a=\alpha_i$, the matrices $\cA$ and $\calT$ consist of $3\times 3$ blocks
\begin{align*}
    \cA_{ab}=\alpha_{a}\delta_{ab}I, \hspace{1cm} \calT_{ab}=T(\br_a-\br_b)
\end{align*}
with the product \begin{align*}
    (\cA\calT)_{ab}=\alpha_a T(\br_a-\br_b)
\end{align*}
and the trace per cell
\begin{align*}
    \Tr_{\Omega} M = \sum_{j=1}^N\Tr M_{(j, \mathbf{0}), (j, \mathbf{0})}
\end{align*}
For $n=1$ this gives $\Tr_\Omega\left[\cA\calT\right]=\sum_{j=1}^N\alpha_j\Tr T(\mathbf{0})=0$. For $n\geq 2$, the diagonal blocks of the $n$-th power are
\begin{align*}
    \left[(\cA\calT)^n\right]_{a_n a_n}&=\sum_{a_1, \dots, a_{n-1}}(\cA\calT)_{a_n a_1}(\cA\calT)_{a_1 a_2}\cdots(\cA\calT)_{a_{n-1} a_n}\\
    &=\sum_{a_1, \dots, a_{n-1}}\left(\prod_{m=1}^n\alpha_{a_m}\right)T(\br_{a_n}-\br_{a_1})\,T(\br_{a_1}-\br_{a_2})\cdots T(\br_{a_{n-1}}-\br_{a_n})
\end{align*}
where each of $a_1,\dots,a_{n-1}$ runs over all atoms of the crystal. The sums converge absolutely by Lemma \ref{lem:rings_converge}. Set $\mathbf{u}_m=\br_{a_m}-\br_{a_n}$ for $m=1,\dots,n-1$. Then $\br_{a_m}-\br_{a_{m+1}}=\mathbf{u}_m-\mathbf{u}_{m+1}$, the last factor is $T(\mathbf{u}_{n-1})$, and the first factor is $T(-\mathbf{u}_1)=T(\mathbf{u}_1)$ since $T$ is even. Taking the trace of the block,
\begin{align*}
    \Tr\left[(\cA\calT)^n\right]_{a_n a_n}=\sum_{a_1, \dots, a_{n-1}}\left(\prod_{m=1}^n\alpha_{a_m}\right)\psi_n(\br_{a_1}-\br_{a_n},\dots,\br_{a_{n-1}}-\br_{a_n})
\end{align*}
Summing over the pivots $a_n=(i_n,\mathbf{0})$, $i_n=1,\dots,N$, the left-hand side becomes $\Tr_\Omega\left[(\cA\calT)^n\right]$ and the right-hand side is Eq. \eqref{eq:n_body_energy_init} with $w_a=\alpha_a$ and $\psi=\psi_n$. Substituting into Eq. \eqref{eq:mbd_sum} gives Eq. \eqref{eq:mbd_sum_rings}.
\end{proof}
\begin{lemma}
    \label{lem:ring_kernel_recip}
    For every $n\geq 2$, the ring kernel of Eq. \eqref{eq:ring_kernel} with $T=T_\eta$ satisfies
    \begin{align*}
        \sum_{\bk_1,\dots,\bk_{n-1}\in\Lambda^*}\left|\hat{\psi_n}(\bk_1,\dots,\bk_{n-1})\right|<\infty
    \end{align*}
\end{lemma}
\begin{proof}
    A direct computation in spherical coordinates gives the absolutely convergent representation
    \begin{align*}
        V_\eta(r)=\frac{1}{(2\pi)^3}\int\frac{4\pi}{q^2}e^{-q^2/4\eta^2}e^{\ii\mathbf{q}\cdot\br}\,d\mathbf{q}
    \end{align*}
    Differentiating under the integral sign, Definition \ref{def:damped_dipole_coupling} gives, for every $\br$,
    \begin{align*}
        T_\eta(\br)=\frac{1}{(2\pi)^3}\int\hat{T_\eta}(\mathbf{q})e^{\ii\mathbf{q}\cdot\br}\,d\mathbf{q}, \hspace{0.6cm} \hat{T_\eta}(\mathbf{q})=-4\pi\left(\hat{\mathbf{q}}\hat{\mathbf{q}}^T-\frac13 I\right)e^{-q^2/4\eta^2}
    \end{align*}
    with $\norm{\hat{T_\eta}(\mathbf{q})}_2=\frac{8\pi}{3}e^{-q^2/4\eta^2}$. Setting $\mathbf{u}_0=\mathbf{u}_n=\mathbf{0}$ and using that $T_\eta$ is even, Eq. \eqref{eq:ring_kernel} reads $\psi_n=\Tr\left[\prod_{m=0}^{n-1}T_\eta(\mathbf{u}_m-\mathbf{u}_{m+1})\right]$. Inserting the formula above for each coupling,
    \begin{align*}
        \psi_n(\mathbf{u}_1,\dots,\mathbf{u}_{n-1})=\frac{1}{(2\pi)^{3n}}\int\Tr\left[\hat{T_\eta}(\mathbf{q}_0)\cdots\hat{T_\eta}(\mathbf{q}_{n-1})\right]e^{\ii\sum_{m=0}^{n-1}\mathbf{q}_m\cdot(\mathbf{u}_m-\mathbf{u}_{m+1})}\,d\mathbf{q}_0\cdots d\mathbf{q}_{n-1}
    \end{align*}
    where the integral converges absolutely. Since $\mathbf{u}_0=\mathbf{u}_n=\mathbf{0}$, the exponent rearranges to
    \begin{align*}
        \sum_{m=0}^{n-1}\mathbf{q}_m\cdot(\mathbf{u}_m-\mathbf{u}_{m+1})=\sum_{m=1}^{n-1}(\mathbf{q}_m-\mathbf{q}_{m-1})\cdot\mathbf{u}_m
    \end{align*}
    Substituting $\mathbf{q}_0=\mathbf{q}$ and $\mathbf{q}_m=\mathbf{q}+\mathbf{p}_m$, with $\mathbf{p}_0=\mathbf{0}$ and $\mathbf{p}_m=\bk_1+\dots+\bk_m$, so that $\mathbf{q}_m-\mathbf{q}_{m-1}=\bk_m$, and writing
    \begin{align*}
        F(\bk_1,\dots,\bk_{n-1})=\frac{1}{(2\pi)^3}\int\Tr\left[\hat{T_\eta}(\mathbf{q})\,\hat{T_\eta}(\mathbf{q}+\mathbf{p}_1)\cdots\hat{T_\eta}(\mathbf{q}+\mathbf{p}_{n-1})\right]d\mathbf{q}
    \end{align*}
    we obtain
    \begin{align*}
        \psi_n(\mathbf{u}_1,\dots,\mathbf{u}_{n-1})=\frac{1}{(2\pi)^{3(n-1)}}\int F(\bk_1,\dots,\bk_{n-1})\,e^{\ii\sum_{m=1}^{n-1}\bk_m\cdot\mathbf{u}_m}\,d\bk_1\cdots d\bk_{n-1}
    \end{align*}
    so $\psi_n$ is the inverse Fourier transform of $F$. Both are integrable ($\psi_n$ by Remark \ref{rem:rings_converge_variants}, $F$ by the bound that follows), and $F$ is continuous by dominated convergence, so the Fourier inversion theorem \cite[Thm.~8.26]{folland} gives $\hat{\psi_n}=F$ everywhere, that is,
    \begin{align*}
        \hat{\psi_n}(\bk_1,\dots,\bk_{n-1})=\frac{1}{(2\pi)^3}\int\Tr\left[\hat{T_\eta}(\mathbf{q})\,\hat{T_\eta}(\mathbf{q}+\mathbf{p}_1)\cdots\hat{T_\eta}(\mathbf{q}+\mathbf{p}_{n-1})\right]d\mathbf{q}
    \end{align*}
    Since $|\Tr A|\leq 3\norm{A}_2$, and with $\bar{\mathbf{p}}=\frac1n\sum_{m=0}^{n-1}\mathbf{p}_m$,
    \begin{align*}
        \left|\hat{\psi_n}(\bk_1,\dots,\bk_{n-1})\right|\leq\frac{3}{(2\pi)^3}\left(\frac{8\pi}{3}\right)^n\int e^{-\frac{1}{4\eta^2}\sum_{m=0}^{n-1}|\mathbf{q}+\mathbf{p}_m|^2}\,d\mathbf{q}=c_n\,e^{-\frac{1}{4\eta^2}\sum_{m=0}^{n-1}|\mathbf{p}_m-\bar{\mathbf{p}}|^2}
    \end{align*}
    where $c_n=\frac{3}{(2\pi)^3}\left(\frac{8\pi}{3}\right)^n\left(\frac{4\pi\eta^2}{n}\right)^{3/2}$. By Cauchy--Schwarz and $\mathbf{p}_0=\mathbf{0}$,
    \begin{align*}
        \sum_{m=0}^{n-1}|\mathbf{p}_m-\bar{\mathbf{p}}|^2=\sum_{m=1}^{n-1}|\mathbf{p}_m|^2-\frac1n\left|\sum_{m=1}^{n-1}\mathbf{p}_m\right|^2\geq\frac1n\sum_{m=1}^{n-1}|\mathbf{p}_m|^2
    \end{align*}
    The map $(\bk_1,\dots,\bk_{n-1})\mapsto(\mathbf{p}_1,\dots,\mathbf{p}_{n-1})$ is a bijection of $(\Lambda^*)^{n-1}$, hence
    \begin{align*}
        \sum_{\bk_1,\dots,\bk_{n-1}\in\Lambda^*}\left|\hat{\psi_n}(\bk_1,\dots,\bk_{n-1})\right|\leq c_n\left(\sum_{\mathbf{p}\in\Lambda^*}e^{-|\mathbf{p}|^2/4n\eta^2}\right)^{n-1}<\infty
    \end{align*}
\end{proof}
\begin{lemma}
    \label{lem:ring_poisson}
    For every $n\geq 2$ and all $\mathbf{x}_1,\dots,\mathbf{x}_{n-1}\in\R^3$, the ring kernel of Eq. \eqref{eq:ring_kernel} with $T=T_\eta$ satisfies
    \begin{align*}
        \sum_{\bL_1,\dots,\bL_{n-1}\in\Lambda}\psi_n(\mathbf{x}_1+\bL_1,\dots,\mathbf{x}_{n-1}+\bL_{n-1})=\frac{1}{\Omega^{n-1}}\sum_{\bk_1,\dots,\bk_{n-1}\in\Lambda^*}\hat{\psi_n}(\bk_1,\dots,\bk_{n-1})\,e^{\ii\sum_{m=1}^{n-1}\bk_m\cdot\mathbf{x}_m}
    \end{align*}
    with both sides absolutely convergent. In particular, Eq. \eqref{eq:n_body_energy_recip} holds for $\psi=\psi_n$.
\end{lemma}
\begin{proof}
    Let $\kappa(r)=C(1+r)^{-3}$ be the bound on $\norm{T_\eta(\br)}_2$ from the proof of Lemma \ref{lem:rings_converge}. For $|\mathbf{z}|\leq 2\rho$ we have $1+|\mathbf{v}|\leq(1+2\rho)(1+|\mathbf{v}+\mathbf{z}|)$, so
    \begin{align*}
        \kappa(|\mathbf{v}+\mathbf{z}|)\leq(1+2\rho)^3\kappa(|\mathbf{v}|)
    \end{align*}
    Hence, for all $|\mathbf{x}_m|\leq\rho$, using $|\Tr A|\leq 3\norm{A}_2$,
    \begin{align*}
        \left|\psi_n(\mathbf{x}_1+\bL_1,\dots,\mathbf{x}_{n-1}+\bL_{n-1})\right|\leq 3(1+2\rho)^{3n}\,\kappa(|\bL_1|)\,\kappa(|\bL_1-\bL_2|)\cdots\kappa(|\bL_{n-1}|)
    \end{align*}
    The right-hand side does not depend on the $\mathbf{x}_m$ and is summable over $\bL_1,\dots,\bL_{n-1}\in\Lambda$ by Remark \ref{rem:rings_converge_variants}. By the Weierstrass M-test, the sum
    \begin{align*}
        P(\mathbf{x}_1,\dots,\mathbf{x}_{n-1})=\sum_{\bL_1,\dots,\bL_{n-1}\in\Lambda}\psi_n(\mathbf{x}_1+\bL_1,\dots,\mathbf{x}_{n-1}+\bL_{n-1})
    \end{align*}
    converges absolutely and uniformly on compact sets, so $P$ is continuous and periodic. Integrating term by term over the cell, its Fourier coefficients are (cf.\ \cite[Ch.~VII, Thm.~2.4]{stein_weiss})
    \begin{align*}
        \frac{1}{\Omega^{n-1}}\int_{\text{cell}^{n-1}}P\,e^{-\ii\sum_m\bk_m\cdot\mathbf{x}_m}\,d\mathbf{x}_1\cdots d\mathbf{x}_{n-1}=\frac{1}{\Omega^{n-1}}\hat{\psi_n}(\bk_1,\dots,\bk_{n-1})
    \end{align*}
    These are absolutely summable by Lemma \ref{lem:ring_kernel_recip}, so $P$ agrees with its Fourier series almost everywhere \cite[Ch.~VII, Cor.~1.8]{stein_weiss}, after a linear change of variables taking $\Lambda$ to $\Z^3$, and hence everywhere, since both are continuous. Setting $\mathbf{x}_m=\br_{i_m}-\br_j$ and summing over the atoms of the cell with their weights gives Eq. \eqref{eq:n_body_energy_recip}.
\end{proof}

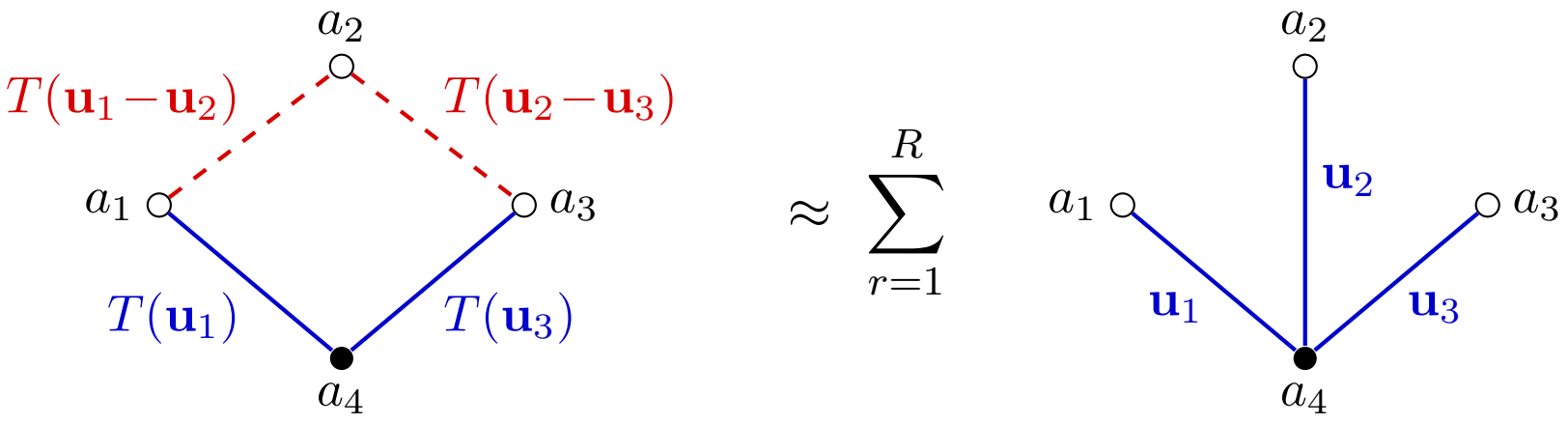
\begin{figure}[h]
\centering
\begin{tikzpicture}[scale=1.0,
  piv/.style={circle,fill=black,inner sep=1.6pt},
  atom/.style={circle,draw=black,fill=white,inner sep=1.6pt},
  leg/.style={blue!80!black,thick},
  pr/.style={red!85!black,thick,dashed}]
\begin{scope}
\node[piv] (p) at (0,0) {};
\node[atom] (a1) at (-1.25,1.05) {};
\node[atom] (a2) at (0,2.0) {};
\node[atom] (a3) at (1.25,1.05) {};
\draw[leg] (p)--(a1) node[midway,below left=-2pt] {\small $T(\bu_1)$};
\draw[leg] (p)--(a3) node[midway,below right=-2pt] {\small $T(\bu_3)$};
\draw[pr] (a1)--(a2) node[midway,above left=-2pt] {\small $T(\bu_1\!-\!\bu_2)$};
\draw[pr] (a2)--(a3) node[midway,above right=-2pt] {\small $T(\bu_2\!-\!\bu_3)$};
\node[below=1pt] at (p) {\small $a_4$};
\node[left=1pt] at (a1) {\small $a_1$};
\node[above=1pt] at (a2) {\small $a_2$};
\node[right=1pt] at (a3) {\small $a_3$};
\node at (0,-0.9) {\small (a) cycle $\psi_4$};
\end{scope}
\node at (3.6,1.0) {$\approx\ \displaystyle\sum_{r=1}^{R}$};
\begin{scope}[xshift=6.6cm]
\node[piv] (p) at (0,0) {};
\node[atom] (a1) at (-1.25,1.05) {};
\node[atom] (a2) at (0,2.0) {};
\node[atom] (a3) at (1.25,1.05) {};
\draw[leg] (p)--(a1) node[midway,below left=-2pt] {\small $\bu_1$};
\draw[leg] (p)--(a2) node[pos=0.62,right=-1pt] {\small $\bu_2$};
\draw[leg] (p)--(a3) node[midway,below right=-2pt] {\small $\bu_3$};
\node[below=1pt] at (p) {\small $a_4$};
\node[left=1pt] at (a1) {\small $a_1$};
\node[above=1pt] at (a2) {\small $a_2$};
\node[right=1pt] at (a3) {\small $a_3$};
\node at (0,-0.9) {\small (b) star, one term of the CP form};
\end{scope}
\end{tikzpicture}
\caption{The ring kernel of order $n=4$ seen from the pivot $a_4$ (filled), with $\bu_m=\br_{a_m}-\br_{a_4}$. Solid blue: factors that join the pivot to one other atom, which are functions of a single $\bu_m$. Dashed red: factors that join two non-pivot atoms, which are not. A star is a product of functions of one $\bu_m$ each, i.e.\ one term of the CP form of Eq. \eqref{eq:cp_form}, and is what the density trick evaluates.}
\label{fig:cycle_from_stars}
\end{figure}

What remains is a question about the kernel $\psi_n$ alone. Seen from the pivot, $\psi_n$ is a cycle (Figure \ref{fig:cycle_from_stars}); a term of a CP form, on the other hand, is a star: a product of one function per $\bu_m$, or equivalently per $\bk_m$. The rest of the manuscript is therefore concerned with approximating cycles by sums of stars, and with how many stars this takes.

\subsection{Expansion of the ring kernel}
\label{subsec:ring_kernel_expansion}
Let $V\subset L^2(\R^3)$ be a closed subspace of one-particle functions, and let $V^{\otimes(n-1)}\subset L^2(\R^{3(n-1)})$ be the closed span of the stars $\varphi_1(\bu_1)\cdots\varphi_{n-1}(\bu_{n-1})$ with $\varphi_m\in V$. Finite sums of such stars approximate $\psi_n$ in $L^2$ to any accuracy exactly when $\psi_n\in V^{\otimes(n-1)}$, and the following lemma reduces this to a condition on pairs of couplings.
\begin{lemma}
    \label{lem:leg_by_leg}
    Let $T=T_\eta$ and suppose that, for all centres $\ba,\ba'\in\R^3$ and all indices $i,j,k,l\in\{1,2,3\}$,
    \begin{equation}
        \label{eq:product_condition}
        \bu\mapsto T(\bu-\ba)_{ij}\,T(\bu-\ba')_{kl}\ \text{ lies in } V
    \end{equation}
    Then $\psi_n\in V^{\otimes(n-1)}$ for every $n\geq 2$.
\end{lemma}
\begin{proof}
    The kernel $\psi_n$ is bounded and, by Remark \ref{rem:rings_converge_variants}, integrable, so $\psi_n\in L^2(\R^{3(n-1)})$. Let $P$ be the orthogonal projection of $L^2(\R^3)$ onto $V$ and let $P_m$ denote $P$ acting on $\bu_m$. The $P_m$ commute and $P_1\cdots P_{n-1}$ is the orthogonal projection onto $V^{\otimes(n-1)}$, so
    \begin{align*}
        \psi_n\in V^{\otimes(n-1)}\iff P_m\psi_n=\psi_n \text{ for every } m
    \end{align*}
    and $P_m\psi_n=\psi_n$ holds if, for all values of the other variables, the function $\bu_m\mapsto\psi_n(\bu_1,\dots,\bu_{n-1})$ lies in $V$. To verify this, write $\bu_0=\bu_n=\mathbf{0}$ for the position of the pivot, so that all $n$ couplings in Eq. \eqref{eq:ring_kernel} take the form $T(\bu_{m'}-\bu_{m'+1})$. Since $T$ is even and the trace is cyclic,
    \begin{align*}
        \psi_n=\Tr\left[\prod_{m'=0}^{n-1}T(\bu_{m'}-\bu_{m'+1})\right]=\Tr\left[T(\bu_m-\bu_{m-1})\,T(\bu_m-\bu_{m+1})\,M_m\right]
    \end{align*}
    where $M_m$ is the product of the remaining $n-2$ couplings, which do not involve $\bu_m$. Hence
    \begin{align*}
        \psi_n=\sum_{i,j,k=1}^{3}T(\bu_m-\bu_{m-1})_{ij}\,T(\bu_m-\bu_{m+1})_{jk}\,(M_m)_{ki}
    \end{align*}
    which, as a function of $\bu_m$, is a combination of $27$ functions of the form \eqref{eq:product_condition} with $\ba=\bu_{m-1}$ and $\ba'=\bu_{m+1}$.
\end{proof}
It therefore suffices to construct a space $V$ satisfying \eqref{eq:product_condition}. We do so in two steps:
\begin{enumerate}[label=(S\arabic*)]
    \item expand every entry $\bu\mapsto T(\bu-\ba)_{ij}$ of a shifted coupling in a family of one-particle functions;
    \item show that a product of two functions of that family is again a sum of functions of the family.
\end{enumerate}
The Fourier transform maps stars to stars and preserves $L^2$ limits, so each step may be carried out in real or in reciprocal space. We begin with (S1) in reciprocal space, where a shift is a phase.
A coupling that does not touch the pivot is centred at some $\ba\neq\mathbf{0}$. As in the proof of Lemma \ref{lem:ring_kernel_recip}, with $\so=1/(\sqrt{2}\eta)$, its Fourier transform is
\begin{equation}
    \label{eq:shifted_coupling}
    \bu\mapsto T_\eta(\bu-\ba)\quad\longleftrightarrow\quad\hat{T_\eta}(\bk)\,e^{-\ii\bk\cdot\ba}, \hspace{0.6cm} \hat{T_\eta}(\bk)=-4\pi\left(\hat{\bk}\hat{\bk}^T-\frac13 I\right)e^{-\so^2k^2/2}
\end{equation}
\begin{theorem}[Shifted coupling expansion]
    \label{thm:shift}
        Let $Y_\ell^m$ be real spherical harmonics, orthonormal on the unit sphere, $\sY_\ell^m(\mathbf{x})=|\mathbf{x}|^\ell\,Y_\ell^m(\hat{\mathbf{x}})$ the corresponding real solid harmonics, $b_{\ell p}=\frac{(-1)^p}{2^p\,p!\,(2\ell+2p+1)!!}$ the Taylor coefficients of the spherical Bessel function $j_\ell$, and
    \begin{align*}
        H_{\ell mp}(\ba)=\left(\hess-\frac13 I\Delta\right)\left[|\ba|^{2p}\sY_\ell^m(\ba)\right]
    \end{align*}
    Then, for all $\ba\in\R^3$ and all $\bk\neq\mathbf{0}$, the Fourier transform of the shifted coupling $\bu\mapsto T_\eta(\bu-\ba)$ is
    \begin{equation}
        \label{eq:shift}
        \boxed{\hat{T_\eta}(\bk)\,e^{-\ii\bk\cdot\ba}=(4\pi)^2\sum_{\ell=0}^{\infty}\sum_{m=-\ell}^{\ell}\sum_{p=0}^{\infty}b_{\ell p}\,H_{\ell mp}(\ba)\,(-\ii)^\ell\,\sY_\ell^m(\bk)\,k^{2p-2}\,e^{-\so^2k^2/2}}
    \end{equation}
\end{theorem}
\begin{proof}
    Inserting $j_\ell(z)=\sum_{p\geq 0}b_{\ell p}\,z^{\ell+2p}$ into the plane-wave expansion
    \begin{align*}
        e^{-\ii\bk\cdot\ba}=4\pi\sum_{\ell,m}(-\ii)^\ell j_\ell(k|\ba|)\,Y_\ell^m(\hat{\bk})\,Y_\ell^m(\hat{\ba})
    \end{align*}
    and distributing the powers of $k$ and $|\ba|$,
    \begin{equation}
        \label{eq:plane_wave_solid}
        e^{-\ii\bk\cdot\ba}=4\pi\sum_{\ell,m,p}(-\ii)^\ell\,b_{\ell p}\left[|\ba|^{2p}\sY_\ell^m(\ba)\right]\left[k^{2p}\sY_\ell^m(\bk)\right]
    \end{equation}
    Every term with $\ell+2p=N$ is a homogeneous polynomial of degree $N$ in $\ba$, so together these terms form the homogeneous part of degree $N$ of $e^{-\ii\bk\cdot\ba}$, which is $(-\ii\bk\cdot\ba)^N/N!$. Hence Eq. \eqref{eq:plane_wave_solid} is the Taylor series of the entire function $\ba\mapsto e^{-\ii\bk\cdot\ba}$, sorted by harmonic component, and it may be differentiated term by term. Since $\nabla_{\ba}e^{-\ii\bk\cdot\ba}=-\ii\bk\,e^{-\ii\bk\cdot\ba}$,
    \begin{align*}
        \hat{T_\eta}(\bk)\,e^{-\ii\bk\cdot\ba}&=-\frac{4\pi}{k^2}e^{-\so^2k^2/2}\left(\bk\bk^T-\frac13k^2I\right)e^{-\ii\bk\cdot\ba}\\
        &=\frac{4\pi}{k^2}e^{-\so^2k^2/2}\left(\nabla_{\ba}\nabla_{\ba}^T-\frac13I\Delta_{\ba}\right)e^{-\ii\bk\cdot\ba}
    \end{align*}
    Applying the operator to Eq. \eqref{eq:plane_wave_solid} term by term gives Eq. \eqref{eq:shift}. The series converges absolutely because $b_{\ell p}$ decays factorially in $\ell+2p$, whereas $\norm{H_{\ell mp}(\ba)}_2$ and $|\sY_\ell^m(\bk)|\,k^{2p-2}$ are bounded by a polynomial in $\ell+2p$ times $|\ba|^{\ell+2p-2}$ and $k^{\ell+2p-2}$ respectively.
\end{proof}
Each term of Eq. \eqref{eq:shift} is a matrix depending only on the centre $\ba$, multiplied by the transform of a function of $\bu$ centred at the pivot. These functions are built from the following family.
\begin{definition}[Rungs]
    \label{def:rungs}
    For a width $s>0$, an order $p\geq 0$ and $\ell\geq 0$, $|m|\leq\ell$, the \textit{rung} $\raw_{sp\ell m}$ is the function with Fourier transform
    \begin{align*}
        \boxed{\hat{\raw}_{sp\ell m}(\bk)=(-\ii)^\ell\,\sY_\ell^m(\bk)\,k^{2p}\,e^{-s^2k^2/2}}
    \end{align*}
    In real space, $\raw_{sp\ell m}(\bu)=(-\Delta)^p\left[\sY_\ell^m(\bu/s^2)\,\gau{s}(\bu)\right]$ with $\gau{s}(\bu)=(2\pi s^2)^{-3/2}e^{-u^2/2s^2}$: a Gaussian of width $s$ times a polynomial.
\end{definition}
\begin{lemma}
    \label{lem:entries_in_rungs}
    For every $\ba\in\R^3$, the series in Eq. \eqref{eq:shift}, with its terms grouped by $N=\ell+2p$, converges absolutely in $L^2(\R^3)$. In real space, with the same grouping,
    \begin{equation}
        \label{eq:shift_rungs}
        \begin{aligned}
        T_\eta(\bu-\ba)=\;&(4\pi)^2\sum_{\ell\geq 2}\sum_{m}b_{\ell 0}\,H_{\ell m0}(\ba)\int_{\so}^{\infty}\raw_{s,0,\ell,m}(\bu)\,s\,ds\\
        &+(4\pi)^2\sum_{\ell\geq 0}\sum_{m}\sum_{p\geq 1}b_{\ell p}\,H_{\ell mp}(\ba)\,\raw_{\so,p-1,\ell,m}(\bu)
        \end{aligned}
    \end{equation}
    In particular, every entry of $\bu\mapsto T_\eta(\bu-\ba)$ lies in the closed span of the rungs of widths $s\geq\so$.
\end{lemma}
\begin{proof}
    The terms of Eq. \eqref{eq:shift} with $\ell+2p\leq 1$ vanish, since then $H_{\ell mp}=0$. For $N\geq 2$ let $F_N(\bk)$ be the sum of the terms with $\ell+2p=N$. By the proof of Theorem \ref{thm:shift}, these arise from the term $(-\ii\bk\cdot\ba)^N/N!$ of the Taylor series of the plane wave, so
    \begin{align*}
        F_N(\bk)=\frac{4\pi}{k^2}e^{-\so^2k^2/2}\left(\nabla_{\ba}\nabla_{\ba}^T-\frac13I\Delta_{\ba}\right)\frac{(-\ii\bk\cdot\ba)^N}{N!}=\hat{T_\eta}(\bk)\,\frac{(-\ii\bk\cdot\ba)^{N-2}}{(N-2)!}
    \end{align*}
    Since $\norm{\hat{T_\eta}(\bk)}_2=\frac{8\pi}{3}e^{-\so^2k^2/2}$ and $|\bk\cdot\ba|\leq k|\ba|$, with $M=N-2$,
    \begin{align*}
        \norm{F_N}_{L^2}^2\leq\left(\frac{8\pi}{3}\right)^2\frac{|\ba|^{2M}}{(M!)^2}\int k^{2M}e^{-\so^2k^2}\,d\bk=\left(\frac{8\pi}{3}\right)^2\frac{2\pi\,\Gamma(M+\frac32)}{\so^{2M+3}}\,\frac{|\ba|^{2M}}{(M!)^2}
    \end{align*}
    As $\Gamma(M+\frac32)\leq(M+1)!$,
    \begin{align*}
        \sum_{N\geq 2}\norm{F_N}_{L^2}\leq\frac{8\pi\sqrt{2\pi}}{3\,\so^{3/2}}\sum_{M\geq 0}\sqrt{\frac{M+1}{M!}}\left(\frac{|\ba|}{\so}\right)^{M}<\infty
    \end{align*}
    so $\sum_NF_N$ converges absolutely in $L^2$, and its sum is $\hat{T_\eta}(\bk)\,e^{-\ii\bk\cdot\ba}$. Each $F_N$ is a finite combination of the functions $(-\ii)^\ell\sY_\ell^m(\bk)\,k^{2p-2}e^{-\so^2k^2/2}$ with $\ell+2p=N$. For $p\geq 1$ this function is $\hat{\raw}_{\so,p-1,\ell,m}$. For $p=0$, so that $\ell=N\geq 2$,
    \begin{align*}
        (-\ii)^\ell\sY_\ell^m(\bk)\,k^{-2}e^{-\so^2k^2/2}=\int_{\so}^{\infty}\hat{\raw}_{s,0,\ell,m}(\bk)\,s\,ds
    \end{align*}
    where the integral converges in $L^2$, since $\norm{\hat{\raw}_{s,0,\ell,m}}_{L^2}=\left(\frac12\Gamma(\ell+\frac32)\right)^{1/2}s^{-\ell-3/2}$ and $\int_{\so}^{\infty}s^{-\ell-1/2}\,ds<\infty$. Hence every entry of $\hat{T_\eta}(\bk)\,e^{-\ii\bk\cdot\ba}$ lies in the closed span of the $\hat{\raw}_{sp\ell m}$ with $s\geq\so$. By Eq. \eqref{eq:shifted_coupling} and Plancherel's theorem \cite[Thm.~8.29]{folland}, the inverse Fourier transform carries the expansion and this conclusion to real space.
\end{proof}
This completes (S1).
For (S2) we return to real space, where a product of two Gaussians is again a Gaussian.
\begin{lemma}
    \label{lem:rung_products}
    The product of two rungs $\raw_{sp\ell m}$ and $\raw_{s'p'\ell'm'}$ is a finite combination of rungs of width $\sigma$, where
    \begin{align*}
        \frac{1}{\sigma^2}=\frac{1}{s^2}+\frac{1}{s'^2}
    \end{align*}
    In particular, $\sigma\geq\so/\sqrt{2}$ whenever $s,s'\geq\so$.
\end{lemma}
\begin{proof}
    By Definition \ref{def:rungs}, each rung is a polynomial times a Gaussian, so
    \begin{align*}
        \raw_{sp\ell m}(\bu)\,\raw_{s'p'\ell'm'}(\bu)=g(\bu)\,e^{-u^2/2s^2}\,g'(\bu)\,e^{-u^2/2s'^2}=g(\bu)\,g'(\bu)\,e^{-u^2/2\sigma^2}
    \end{align*}
    with polynomials $g$ and $g'$. It remains to show that every polynomial times $e^{-u^2/2\sigma^2}$ is a finite combination of rungs of width $\sigma$. For a polynomial $g$, differentiating the transform of the Gaussian under the integral sign,
    \begin{align*}
        \int g(\bu)\,e^{-u^2/2\sigma^2}e^{-\ii\bk\cdot\bu}\,d\bu=g(\ii\nabla_{\bk})\left[(2\pi\sigma^2)^{3/2}e^{-\sigma^2k^2/2}\right]=\tilde{g}(\bk)\,e^{-\sigma^2k^2/2}
    \end{align*}
    with a polynomial $\tilde{g}$. Every polynomial in $\bk$ is a finite combination of the functions $k^{2p}\sY_\ell^m(\bk)$ \cite[Ch.~IV, Thm.~2.1]{stein_weiss}, so the right-hand side is a finite combination of the $\hat{\raw}_{\sigma p\ell m}$.
\end{proof}
From now on, let $V$ be the closed span in $L^2(\R^3)$ of the rungs $\raw_{sp\ell m}$ of all widths $s\geq\so/\sqrt{2}$.
\begin{theorem}[Ring kernel expansion]
    \label{thm:ring_kernel_span}
    The space $V$ satisfies \eqref{eq:product_condition}, and therefore $\psi_n\in V^{\otimes(n-1)}$ for every $n\geq 2$. Equivalently, $\psi_n$ is the $L^2$ limit of finite sums
    \begin{align*}
        \sum_{r=1}^{R}c_r\,\varphi_1^{(r)}(\bu_1)\cdots\varphi_{n-1}^{(r)}(\bu_{n-1})
    \end{align*}
    in which every $\varphi_m^{(r)}$ is a rung of width at least $\so/\sqrt{2}$.
\end{theorem}
\begin{proof}
    Let $f=T_\eta(\cdot-\ba)_{ij}$ and $h=T_\eta(\cdot-\ba')_{kl}$. By Lemma \ref{lem:entries_in_rungs}, for every $\varepsilon>0$ there are finite combinations $f_\varepsilon$ and $h_\varepsilon$ of rungs of widths $s\geq\so$ with
    \begin{align*}
        \norm{f-f_\varepsilon}_{L^2}<\varepsilon, \hspace{0.6cm} \norm{h-h_\varepsilon}_{L^2}<\varepsilon
    \end{align*}
    Let $\raw$ be a rung of width $s\geq\so$. Then $\raw h_\varepsilon\in V$ by Lemma \ref{lem:rung_products}, and rungs are bounded, so
    \begin{align*}
        \norm{\raw h-\raw h_\varepsilon}_{L^2}\leq\norm{\raw}_{L^\infty}\norm{h-h_\varepsilon}_{L^2}<\norm{\raw}_{L^\infty}\,\varepsilon
    \end{align*}
    Since $V$ is closed, $\raw h\in V$, and hence $f_\varepsilon h\in V$. By the proof of Lemma \ref{lem:rings_converge}, $|h|\leq\norm{T_\eta}_2\leq C$, so
    \begin{align*}
        \norm{fh-f_\varepsilon h}_{L^2}\leq C\norm{f-f_\varepsilon}_{L^2}<C\varepsilon
    \end{align*}
    and $fh\in V$, which is \eqref{eq:product_condition}. Lemma \ref{lem:leg_by_leg} then gives $\psi_n\in V^{\otimes(n-1)}$.
\end{proof}
This completes (S2). In reciprocal space, the theorem states that $\hat{\psi_n}$ is the $L^2$ limit of CP forms as in Eq. \eqref{eq:cp_form}, with factors $\phi_m^{(r)}=\hat{\raw}_{sp\ell m}$.

\section{An exercise in self-flagellation: Finite basis errors}
\label{approximation}
This section fixes a finite basis and locates the error it makes. The bounds trace the error to couplings whose centres lie far from the pivot. Resolving such a coupling takes an angular cutoff proportional to its distance (Lemma \ref{lem:angular}), and the centres beyond the reach of the cutoff are left to the decay of the kernel (Theorem \ref{thm:near_far}). The radial part of the basis, a ladder of Gaussian widths, costs little by comparison. We end with a guide for choosing the parameters, and with the reason for the pivot assignment of Section \ref{sec:projection}.

\subsection{The finite basis}
\label{subsec:finite_basis}
A rung with $p\geq 1$ is a derivative of a rung with $p=0$ with respect to the width. Indeed, $k^2e^{-s^2k^2/2}=-s^{-1}\partial_s\,e^{-s^2k^2/2}$, so
\begin{align*}
    \hat{\raw}_{sp\ell m}=\left(-\frac{1}{s}\frac{\partial}{\partial s}\right)^{p}\hat{\raw}_{s,0,\ell,m}
\end{align*}
The finite basis keeps the rungs with $p=0$ on a geometric ladder of widths, and their derivatives only at the first width.
\begin{definition}[Finite basis]
    \label{def:finite_basis}
    Let $q>1$, $\Ns\geq 1$, $\lmax\geq 0$ and $\Pmax\geq 0$. The \textit{ladder} is the set of widths
    \begin{align*}
        s_i=\smin\,q^{i}, \hspace{0.6cm} i=0,\dots,\Ns-1, \hspace{0.6cm} \smin=\frac{\so}{\sqrt{2}}, \hspace{0.6cm} \smax=s_{\Ns-1}
    \end{align*}
    The \textit{finite basis} consists of the \textit{ladder rungs} $\raw_{s_i,0,\ell,m}$, $0\leq i\leq\Ns-1$, and the \textit{derivative rungs} $\raw_{\smin,p,\ell,m}$, $1\leq p\leq\Pmax$, for all $\ell\leq\lmax$ and $|m|\leq\ell$. We write $\mathcal{W}$ for its span, which has dimension $(\Ns+\Pmax)(\lmax+1)^2$, $Q$ for the orthogonal projection of $L^2(\R^3)$ onto $\mathcal{W}$, and $Q_m$ for $Q$ acting on $\bu_m$. The \textit{projected kernel} is
    \begin{align*}
        \tilde{\psi}_n=Q_1\cdots Q_{n-1}\,\psi_n
    \end{align*}
\end{definition}
The first width $\smin$ is the smallest width in Theorem \ref{thm:ring_kernel_span}. As in the proof of Lemma \ref{lem:leg_by_leg}, $Q_1\cdots Q_{n-1}$ is the orthogonal projection onto $\mathcal{W}^{\otimes(n-1)}$, so the projected kernel is the best approximation of $\psi_n$ in the $L^2$ norm by sums of stars of rungs of the finite basis. By the same proof, as a function of $\bu_m$ the kernel is a combination of products of two couplings, centred at $\bu_{m-1}$ and $\bu_{m+1}$. The basis is centred at the pivot, so its error depends on how far these centres are from the pivot (Figure \ref{fig:far_centres}).
\begin{figure}[h]
\centering
\begin{tikzpicture}[scale=1.0,
  piv/.style={circle,fill=black,inner sep=1.6pt},
  atom/.style={circle,draw=black,fill=white,inner sep=1.6pt},
  leg/.style={blue!80!black,thick},
  pr/.style={red!85!black,thick,dashed},
  core/.style={fill=red!85!black,fill opacity=0.13,draw=none},
  ray/.style={black!55,thin},
  far/.style={black!45,dashed}]
\begin{scope}
\coordinate (p) at (0,0);
\coordinate (a1) at (150:0.62);
\coordinate (a2) at (90:0.95);
\coordinate (a3) at (30:0.62);
\fill[core] (a1) circle (0.8);
\fill[core] (a3) circle (0.8);
\draw[far] (p) circle (1.5);
\draw[ray] (p)--(-135:1.5) node[pos=0.6,above left=-2.5pt,black] {\small $a_0$};
\draw[leg] (p)--(a1);
\draw[leg] (p)--(a3);
\draw[pr] (a1)--(a2);
\draw[pr] (a2)--(a3);
\node[piv] at (p) {};
\node[atom] at (a1) {};
\node[atom] at (a2) {};
\node[atom] at (a3) {};
\node[below=1pt] at (p) {\small $a_4$};
\node[left=1pt] at (a1) {\small $a_1$};
\node[above=1pt] at (a2) {\small $a_2$};
\node[right=1pt] at (a3) {\small $a_3$};
\node at (0,-2.15) {\small (a) both centres within $a_0$};
\end{scope}
\begin{scope}[xshift=3.9cm]
\coordinate (p) at (0,0);
\coordinate (a1) at (0:2.8);
\coordinate (a2) at (2.568,0.575);
\coordinate (a3) at (118:0.62);
\fill[core] (a3) circle (0.8);
\fill[core] (a1) circle (0.8);
\draw[ray] (p)--(16.60:2.683);
\draw[ray] (p)--(-16.60:2.683);
\draw[ray] (-16.60:1.78) arc (-16.60:16.60:1.78);
\draw[far] (p) circle (1.5);
\draw[ray] (p)--(-135:1.5) node[pos=0.6,above left=-2.5pt,black] {\small $a_0$};
\draw[leg] (p)--(a1) node[pos=0.33,below=-1pt,black] {\small $|\ba|$};
\draw[leg] (p)--(a3);
\draw[pr] (a1)--(a2);
\draw[pr] (a2)--(a3);
\node[piv] at (p) {};
\node[atom] at (a1) {};
\node[atom] at (a2) {};
\node[atom] at (a3) {};
\node[below=1pt] at (p) {\small $a_4$};
\node[right=1pt] at (a1) {\small $a_1$};
\node[above=1pt] at (a2) {\small $a_2$};
\node[left=1pt] at (a3) {\small $a_3$};
\node[anchor=west] at (1.25,-1.28) {\small angle $\propto 1/(\eta|\ba|)$};
\draw[ray] (1.95,-1.08)--(-9:1.81);
\node at (1.1,-2.15) {\small (b) one centre beyond $a_0$};
\end{scope}
\begin{scope}[xshift=9.5cm]
\coordinate (p) at (0,0);
\coordinate (a1) at (12:2.75);
\coordinate (a3) at (-12:2.75);
\coordinate (a2) at (0:3.35);
\fill[core] (a1) circle (0.8);
\fill[core] (a3) circle (0.8);
\draw[ray] (p)--(28.91:2.631);
\draw[ray] (p)--(-28.91:2.631);
\draw[ray] (-28.91:1.78) arc (-28.91:28.91:1.78);
\draw[far] (p) circle (1.5);
\draw[ray] (p)--(-135:1.5) node[pos=0.6,above left=-2.5pt,black] {\small $a_0$};
\draw[leg] (p)--(a1);
\draw[leg] (p)--(a3);
\draw[pr] (a1)--(a2);
\draw[pr] (a2)--(a3);
\node[piv] at (p) {};
\node[atom] at (a1) {};
\node[atom] at (a2) {};
\node[atom] at (a3) {};
\node[below=1pt] at (p) {\small $a_4$};
\node[above=1pt] at (a1) {\small $a_1$};
\node[right=1pt] at (a2) {\small $a_2$};
\node[below=1pt] at (a3) {\small $a_3$};
\node at (1.1,-2.15) {\small (c) both centres beyond $a_0$};
\end{scope}
\end{tikzpicture}
\caption{The ring of Figure \ref{fig:cycle_from_stars} in three arrangements, with the same conventions. As a function of the position of $a_2$, the kernel is a product of the two dashed couplings, which are centred at $a_1$ and $a_3$; the shaded discs of radius $2/\eta$ around these centres hold more than half of the squared $L^2$ norm of each coupling. Dashed circle: the points at the distance $a_0$ of Theorem \ref{thm:near_far} from the pivot. (a) Both centres are near the pivot, the discs surround it, and low angular momenta resolve the product. (b), (c) A centre at a distance $|\ba|$ beyond $a_0$: from the pivot, where the basis is centred, its disc is seen under an angle proportional to $1/(\eta|\ba|)$, and resolving it takes angular momenta that grow in proportion to $\eta|\ba|$ (Lemma \ref{lem:angular}).}
\label{fig:far_centres}
\end{figure}
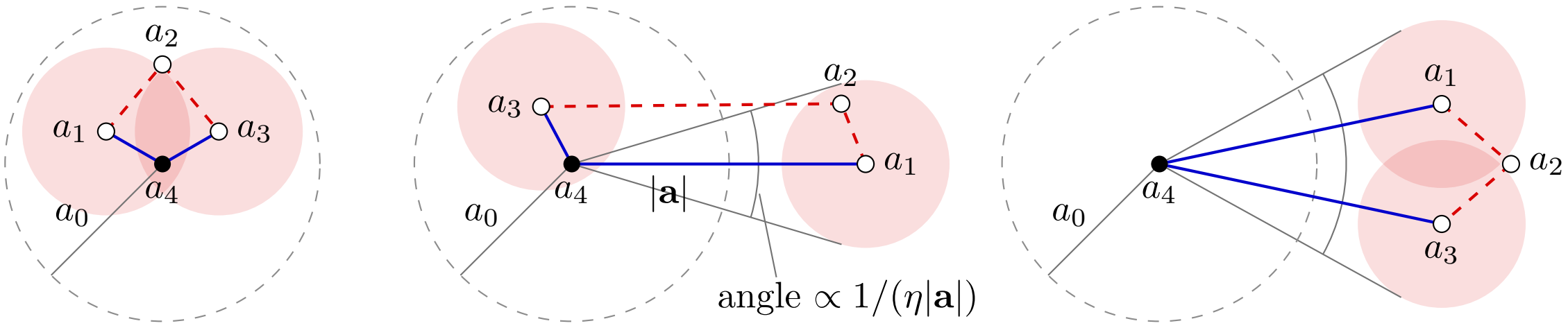
\begin{theorem}[Near and far centres]
    \label{thm:near_far}
    For $a_0>0$ let
    \begin{align*}
        \delta(a_0)=\sup\left\{\operatorname{dist}_{L^2}\left(T_\eta(\cdot-\ba)_{ij}\,T_\eta(\cdot-\ba')_{kl},\,\mathcal{W}\right)\ :\ |\ba|,|\ba'|\leq a_0,\ \ i,j,k,l\in\{1,2,3\}\right\}
    \end{align*}
    and let $\tau^2=\int\norm{T_\eta(\br)}_2^2\,d\br$. Then, for every $n\geq 2$ and every $a_0>0$,
    \begin{equation}
        \label{eq:near_far}
        \boxed{\norm{\psi_n-\tilde{\psi}_n}_{L^2}\leq(n-1)\left[9\sqrt{3}\,\tau^{n-2}\,\delta(a_0)+C_n\,a_0^{-9/2}\right]}
    \end{equation}
    where the constant $C_n$ depends only on $n$ and $\eta$.
\end{theorem}
\begin{proof}
    The $Q_m$ are orthogonal projections, so
    \begin{align*}
        \norm{\psi_n-\tilde{\psi}_n}_{L^2}=\norm{\sum_{m=1}^{n-1}Q_1\cdots Q_{m-1}\,(I-Q_m)\,\psi_n}_{L^2}\leq\sum_{m=1}^{n-1}\norm{(I-Q_m)\psi_n}_{L^2}
    \end{align*}
    and it suffices to bound $\norm{(I-Q_m)\psi_n}_{L^2}$ by the bracket in Eq. \eqref{eq:near_far}, for every $m$. Let $d_m$ be the distance in $L^2(\R^3)$ of the function $\bu_m\mapsto\psi_n(\bu_1,\dots,\bu_{n-1})$ from $\mathcal{W}$, for fixed values of the other variables. Since $Q_m$ acts on $\bu_m$ only,
    \begin{align*}
        \norm{(I-Q_m)\psi_n}_{L^2}^2=\int d_m^2\,\prod_{m'\neq m}d\bu_{m'}
    \end{align*} As in the proof of Lemma \ref{lem:leg_by_leg}, with $T=T_\eta$ and $\bu_0=\bu_n=\mathbf{0}$,
    \begin{align*}
        \psi_n=\sum_{i,j,k=1}^{3}T(\bu_m-\bu_{m-1})_{ij}\,T(\bu_m-\bu_{m+1})_{jk}\,(M_m)_{ki}
    \end{align*}
    where $M_m$ is the product of the $n-2$ couplings that do not involve $\bu_m$. If $|\bu_{m-1}|\leq a_0$ and $|\bu_{m+1}|\leq a_0$, each of the $27$ functions of $\bu_m$ on the right is within $\delta(a_0)$ of $\mathcal{W}$, so
    \begin{align*}
        d_m\leq\delta(a_0)\sum_{i,j,k=1}^{3}\left|(M_m)_{ki}\right|\leq 9\sqrt{3}\,\delta(a_0)\,\norm{M_m}_2
    \end{align*}
    Otherwise, $d_m$ is at most the $L^2$ norm of $\psi_n$ in $\bu_m$. With $F_m$ the set where $|\bu_{m-1}|>a_0$ or $|\bu_{m+1}|>a_0$, integrating $d_m^2$ over the other variables gives
    \begin{align*}
        \norm{(I-Q_m)\psi_n}_{L^2}^2\leq 243\,\delta(a_0)^2\int\norm{M_m}_2^2\,\prod_{m'\neq m}d\bu_{m'}+\int_{F_m}|\psi_n|^2\,d\bu_1\cdots d\bu_{n-1}
    \end{align*}
    In the first integral,
    \begin{align*}
        \norm{M_m}_2\leq\prod_{m'\neq m-1,\,m}\norm{T(\bu_{m'}-\bu_{m'+1})}_2
    \end{align*}
    and integrating over $\bu_{m+1},\dots,\bu_{n-1}$ and then over $\bu_{m-1},\dots,\bu_1$, in this order, gives $\tau^{2(n-2)}$.

    For the second integral, let $\kappa(r)=C(1+r)^{-3}$ be the bound on $\norm{T_\eta(\br)}_2$ from the proof of Lemma \ref{lem:rings_converge}, let $g(\bu)=\kappa(|\bu|)^2$, and let $g^{*j}$ be the convolution of $j$ copies of $g$. Then $|\psi_n|^2\leq 9\prod_{m'=0}^{n-1}g(\bu_{m'}-\bu_{m'+1})$, and on $F_m$ we have $|\bu_j|>a_0$ for $j=m-1$ or $j=m+1$, where $1\leq j\leq n-1$. Integrating over all variables except $\bu_j$,
    \begin{align*}
        \int_{|\bu_j|>a_0}|\psi_n|^2\,d\bu_1\cdots d\bu_{n-1}\leq 9\int_{|\bu|>a_0}g^{*j}(\bu)\,g^{*(n-j)}(\bu)\,d\bu
    \end{align*}
    There are constants $c_j$ with $g^{*j}(\bu)\leq c_j(1+|\bu|)^{-6}$. This holds for $j=1$, and since $|\mathbf{v}|\geq|\bu|/2$ or $|\bu-\mathbf{v}|\geq|\bu|/2$ for every $\mathbf{v}$, and $(1+r/2)^{-6}\leq 2^6(1+r)^{-6}$,
    \begin{align*}
        g^{*(j+1)}(\bu)=\int g^{*j}(\mathbf{v})\,g(\bu-\mathbf{v})\,d\mathbf{v}\leq 2^6(1+|\bu|)^{-6}\left(c_j\norm{g}_{L^1}+C^2\norm{g}_{L^1}^{j}\right)
    \end{align*}
    Hence the integral of $|\psi_n|^2$ over $|\bu_j|>a_0$ is at most $9\,c_jc_{n-j}\int_{|\bu|>a_0}|\bu|^{-12}\,d\bu=4\pi\,c_jc_{n-j}\,a_0^{-9}$. Summing over the at most two values of $j$ and using $\sqrt{x^2+y^2}\leq x+y$ gives the claim, with $C_n^2=8\pi\max_jc_jc_{n-j}$.
\end{proof}
The first term in Eq. \eqref{eq:near_far} is the error of the basis for couplings centred within $a_0$ of the pivot. The second term does not depend on $\mathcal{W}$: beyond $a_0$, the bound uses only the decay of the kernel.

\subsection{The error of one variable}
\label{subsec:one_variable_error}
It remains to bound $\delta(a_0)$. For $L\geq 0$ let $P_{\leq L}$ be the orthogonal projection of $L^2(\R^3)$ onto the functions of angular momentum at most $L$, that is, onto the closed span of the products of a radial function with $Y_\ell^m(\hat{\bu})$, $\ell\leq L$, and let $P_{>L}=I-P_{\leq L}$. Every function in $\mathcal{W}$ has angular momentum at most $\lmax$, so for every $F\in L^2(\R^3)$
\begin{equation}
    \label{eq:angular_radial}
    \operatorname{dist}_{L^2}\left(F,\mathcal{W}\right)^2=\norm{P_{>\lmax}F}_{L^2}^2+\operatorname{dist}_{L^2}\left(P_{\leq\lmax}F,\mathcal{W}\right)^2
\end{equation}
We call the two terms the \textit{angular} and the \textit{radial} error. The first is set by $\lmax$ alone and the second by the ladder. We bound the first in the next lemma, which is proved in Appendix \ref{app:approximation_proofs}, and evaluate the second numerically.
\begin{lemma}[Angular error]
    \label{lem:angular}
    For $L\geq 2$ let $\theta_L:[0,\infty)\to[0,1]$ be the function given by Eq. \eqref{eq:theta}. Then $\theta_L(0)=0$, $\theta_L(t)\to 1$ as $t\to\infty$, and
    \begin{align*}
        \theta_L(t)^2\leq\frac{3\,t^{2L-2}}{(2L-3)!!} \hspace{0.3cm} \text{for } t^2\leq L, \hspace{1.2cm} \theta_L(t)^2\leq 6\cdot 4^{-L}+2\,e^{-(L/8t)^2} \hspace{0.3cm} \text{for } t>0
    \end{align*}
    \begin{enumerate}[label=(\roman*)]
        \item Every entry $f=T_\eta(\cdot-\ba)_{ij}$ of a shifted coupling satisfies $\norm{P_{>L}f}_{L^2}\leq\tau\,\theta_L(\eta|\ba|)$.
        \item Every product of two entries $f=T_\eta(\cdot-\ba)_{ij}$ and $h=T_\eta(\cdot-\ba')_{kl}$ satisfies
        \begin{align*}
            \norm{P_{>2L}(fh)}_{L^2}\leq c_\infty\tau\left[\theta_L(\eta|\ba|)+\theta_L(\eta|\ba'|)\right], \hspace{0.6cm} c_\infty=\frac{4}{3\sqrt{2\pi}\,\so^3}
        \end{align*}
    \end{enumerate}
\end{lemma}
Every entry of a coupling has $L^2$ norm at most $\tau$, so (i) bounds the angular error of one coupling by the fraction $\theta_L(\eta|\ba|)$ of its size. This fraction depends only on $L$ and on the distance of the centre from the pivot in units of $1/\eta$, Table \ref{tab:angular} shows the values for the theoretical bound on the fraction.
\begin{table}[h]
\centering
\small
\renewcommand{\arraystretch}{1.12}
\begin{tabular}{@{}lcccccc@{}}
\toprule
 & $L=2$ & $L=4$ & $L=6$ & $L=8$ & $L=12$ & $L=16$\\
\midrule
$\eta|\ba|=0.5$ & $46$ & $2.9$ & $0.091$ & $0.0019$ & $<10^{-6}$ & $<10^{-6}$\\
$\eta|\ba|=1$ & $75$ & $17$ & $2.1$ & $0.17$ & $0.00053$ & $<10^{-6}$\\
$\eta|\ba|=2$ & $94$ & $57$ & $23$ & $6.8$ & $0.30$ & $0.0068$\\
$\eta|\ba|=4$ & $98$ & $87$ & $67$ & $47$ & $16$ & $3.5$\\
\bottomrule
\end{tabular}
\caption{The bound $\theta_L(\eta|\ba|)$ of Lemma \ref{lem:angular}(i) on the angular error of one shifted coupling, relative to $\tau$, in percent.}
\label{tab:angular}
\end{table}

The two bounds on $\theta_L$ illustrate the results in the table. By the first, the error for a fixed centre decays faster than exponentially in $L$. By the second, for every tolerance $0<\varepsilon<1$,
\begin{equation}
    \label{eq:degree_for_tolerance}
    \theta_L(t)\leq\varepsilon \hspace{0.6cm} \text{whenever} \hspace{0.6cm} L\geq 8\,t\,\sqrt{\ln(4/\varepsilon^2)} \hspace{0.3cm} \text{and} \hspace{0.3cm} 4^L\geq 12/\varepsilon^2
\end{equation}
since each of the two terms of the bound is then at most $\varepsilon^2/2$. For a given tolerance, a degree proportional to the distance $t=\eta|\ba|$ of the centre therefore suffices. The constant is not sharp: for $\varepsilon=0.01$ the condition asks for $L$ to be at least about $26\,\eta|\ba|$, whereas in Table \ref{tab:angular} the bound is already below one percent at $L=8$ for $\eta|\ba|=1$. Without such growth the bound is of no use: in the table it exceeds $15$ percent wherever $L\leq 3\,\eta|\ba|$, and since $\theta_L(t)\to 1$, a fixed $L$ gives no information about distant centres.

A product of two entries has $L^2$ norm at most $c_\infty\tau$, and (ii) bounds its angular error at degree $2L$ by $c_\infty\tau$ times the sum of the two fractions at degree $L$. With Eq. \eqref{eq:angular_radial} and $L=\lfloor\lmax/2\rfloor$ this gives, for $\lmax\geq 4$,
\begin{equation}
    \label{eq:budget}
    \delta(a_0)\leq 2c_\infty\tau\sup_{|\ba|\leq a_0}\theta_{\lfloor\lmax/2\rfloor}(\eta|\ba|)+\delta_{\mathrm{rad}}(a_0)
\end{equation}
Here the first term bounds the angular error of every product in $\delta(a_0)$, and $\delta_{\mathrm{rad}}(a_0)$ is the largest of their radial errors,
\begin{align*}
    \delta_{\mathrm{rad}}(a_0)=\sup\left\{\operatorname{dist}_{L^2}\left(P_{\leq\lmax}\left[T_\eta(\cdot-\ba)_{ij}\,T_\eta(\cdot-\ba')_{kl}\right],\,\mathcal{W}\right)\,:\,|\ba|,|\ba'|\leq a_0,\ i,j,k,l\in\{1,2,3\}\right\}
\end{align*}
We do not bound $\delta_{\mathrm{rad}}(a_0)$, and evaluate it numerically instead. A bound would have to go through the series of Eq. \eqref{eq:shift_rungs}, our only description of a coupling in terms of rungs, and the terms of this series largely cancel each other: the norms of its terms $F_N$ from the proof of Lemma \ref{lem:entries_in_rungs} add up to $4.5$ times the norm of the coupling for a centre at distance $1/\eta$ from the pivot, to $93$ times at $2/\eta$ and to $1.4\times 10^{4}$ times at $3/\eta$, a factor that grows like $e^{\eta^2|\ba|^2}$. An estimate made term by term is too large by this factor, and useless for all but the nearest centres.

The radial error can, however, be computed. For fixed centres it is the residual of a least-squares problem in each angular channel, and since $\mathcal{W}$ is invariant under rotations, the supremum over all pairs of centres in a ball and all products of entries reduces to a search over three numbers: the distances $|\ba|$ and $|\ba'|$ and the angle between the centres. Appendix \ref{app:radial_test} describes the computation. Table \ref{tab:radial} lists the largest radial error relative to the norm of the product,
\begin{align*}
    \rho_{\mathrm{rad}}(a_0)=\sup\left\{\frac{\operatorname{dist}_{L^2}\left(P_{\leq\lmax}F,\,\mathcal{W}\right)}{\norm{F}_{L^2}}\ :\ F=T_\eta(\cdot-\ba)_{ij}\,T_\eta(\cdot-\ba')_{kl},\ \ |\ba|,|\ba'|\leq a_0\right\}
\end{align*}
For comparison, the last two rows of the table list the largest angular error of the same products in the same units, that is, the supremum of $\norm{P_{>\lmax}F}_{L^2}/\norm{F}_{L^2}$ over the same set. This is the angular error of Eq. \eqref{eq:angular_radial} itself, obtained from the components of the products in the spherical harmonics with $\ell\leq\lmax$ (Appendix \ref{app:radial_test}), and not the bound of Lemma \ref{lem:angular}.
\begin{table}[h]
\centering
\small
\renewcommand{\arraystretch}{1.12}
\begin{tabular}{@{}lcccc@{}}
\toprule
 & $a_0=0.5/\eta$ & $a_0=1/\eta$ & $a_0=2/\eta$ & condition number\\
\midrule
$q=1.25$, $\Ns=13$, $\Pmax=3$ & $0.0085$ & $0.089$ & $2.0$ & $2.1\times 10^{9}$\\
\midrule
$\Pmax=2$ & $0.029$ & $0.26$ & $3.4$ & $1.2\times 10^{8}$\\
$\Pmax=1$ & $0.14$ & $0.79$ & $5.7$ & $3.0\times 10^{7}$\\
$\Pmax=0$ & $0.75$ & $2.2$ & $9.5$ & $1.9\times 10^{7}$\\
\midrule
$q=1.20$, $\Ns=16$ & $0.0011$ & $0.016$ & $0.69$ & $1.0\times 10^{11}$\\
$q=1.30$, $\Ns=11$ & $0.036$ & $0.25$ & $3.9$ & $1.3\times 10^{8}$\\
$q=1.44$, $\Ns=8$ & $0.33$ & $1.3$ & $11$ & $1.3\times 10^{6}$\\
\midrule
$\Ns=9$ & $0.032$ & $0.10$ & $2.1$ & $1.4\times 10^{9}$\\
$\Ns=11$ & $0.0087$ & $0.091$ & $2.0$ & $1.8\times 10^{9}$\\
$\Ns=15$ & $0.0085$ & $0.088$ & $2.0$ & $2.2\times 10^{9}$\\
\midrule
angular error, $\lmax=8$ & $0.78$ & $12$ & $51$ & \\
angular error, $\lmax=4$ & $58$ & $75$ & $94$ & \\
\bottomrule
\end{tabular}
\caption{The largest radial error $\rho_{\mathrm{rad}}(a_0)$ of a product of two couplings with both centres within $a_0$ of the pivot, in percent of the $L^2$ norm of the product, for $\lmax=8$. First row: the parameters we use. Other rows: one parameter changed; with the ratio, $\Ns$ is changed as well, to keep $\smax$ near $7/\eta$. Last column: the condition number of the Gram matrix of the normalised basis functions with $\ell=0$, for which it is largest. Last two rows: the largest angular error $\norm{P_{>\lmax}F}_{L^2}/\norm{F}_{L^2}$ of the same products, computed in the same way and not taken from the bound of Lemma \ref{lem:angular}.}
\label{tab:radial}
\end{table}

For the parameters of the first row, the radial error is at most $0.089$ percent for centres within $1/\eta$ of the pivot, and $2.0$ percent within $2/\eta$. The maximum is attained when both couplings are centred at the same point at distance $a_0$: the error grows when a centre moves away from the pivot along the direction of the other, and falls when the two centres move apart. In Eq. \eqref{eq:budget} itself, $\delta_{\mathrm{rad}}(a_0)$ is $3.2\times 10^{-6}$, $4.0\times 10^{-5}$ and $8.9\times 10^{-4}$ times $c_\infty\tau$ for the three values of $a_0$. Like the angular error, the radial error is therefore largest for distant centres, but it stays more than an order of magnitude below the angular error of the same products, which the last two rows of the table list.

\FloatBarrier

\subsection{Choice of the parameters}
\label{subsec:parameters}
Lemma \ref{lem:angular} and Table \ref{tab:radial} assign each parameter of Definition \ref{def:finite_basis} to one source of error.
\begin{enumerate}[label=(\alph*)]
    \item \textit{First width and derivative rungs.} By Lemma \ref{lem:rung_products}, products of two couplings contain all widths down to $\so/\sqrt{2}$, which fixes $\smin$. By the same lemma, the product of two rungs of width $\so$, of which the second line of Eq. \eqref{eq:shift_rungs} consists, is a polynomial times the Gaussian of width $\smin$. The derivative rungs are functions of this form. For centres within $1/\eta$, each of them lowers the radial error by a factor of about three to five ($2.8$ to $5.2$).
    \item \textit{Ratio.} A smaller ratio lowers the radial error, by a factor of more than five from $q=1.25$ to $q=1.2$ for centres within $1/\eta$. It also raises the condition number of the Gram matrix of the basis functions from $2.1\times 10^{9}$ to $1.0\times 10^{11}$. With $q=1.44$ the radial error exceeds one percent at $a_0=1/\eta$.
    \item \textit{Last width.} Once $\smax$ exceeds a few damping lengths, the radial error no longer depends on it: between $\Ns=11$ and $\Ns=15$, that is, between $\smax=4.7/\eta$ and $11/\eta$, it changes by less than four percent of its value. With $\Ns=9$, where $\smax=3/\eta$, it is four times larger for the nearest centres.
    \item \textit{Angular cutoff.} By Eq. \eqref{eq:degree_for_tolerance}, the bound on the angular error of a coupling centred at $\ba$ is at most $\varepsilon\tau$ once $L\geq 8\,\eta|\ba|\sqrt{\ln(4/\varepsilon^2)}$ and $4^L\geq 12/\varepsilon^2$, and for a fixed centre it decays faster than exponentially in $L$. Table \ref{tab:angular} shows that this is the most demanding requirement: for a centre at distance $1/\eta$ the bound is still $2.1$ percent at $L=6$. In Eq. \eqref{eq:budget} the degree is $L=\lfloor\lmax/2\rfloor$ and the centres range over the ball of radius $a_0$, so its first term is at most $2c_\infty\tau\,\varepsilon$ once
    \begin{align*}
        \lfloor\lmax/2\rfloor\geq 8\,\eta a_0\sqrt{\ln(4/\varepsilon^2)} \hspace{0.6cm} \text{and} \hspace{0.6cm} 4^{\lfloor\lmax/2\rfloor}\geq 12/\varepsilon^2
    \end{align*}
    For a given tolerance it therefore suffices to let the angular cutoff grow in proportion to $\eta a_0$.
\end{enumerate}
The distance $a_0$ is not a parameter of the basis, and in Eq. \eqref{eq:near_far} it may be chosen freely. By (d), for a given tolerance $\varepsilon$ the first term of Eq. \eqref{eq:budget} stays below $2c_\infty\tau\,\varepsilon$ for all $a_0$ up to
\begin{align*}
    a_0=\frac{\lfloor\lmax/2\rfloor}{8\,\eta\,\sqrt{\ln(4/\varepsilon^2)}}
\end{align*}
With this choice the second term of Eq. \eqref{eq:near_far}, $C_n\,a_0^{-9/2}$, is proportional to $\lfloor\lmax/2\rfloor^{-9/2}$. A larger $a_0$ lowers the second term but gives up the first: in Table \ref{tab:angular}, $\theta_L(\eta a_0)$ exceeds $15$ percent as soon as $\eta a_0\geq L/3$. The bound of Theorem \ref{thm:near_far} therefore decays only algebraically in $\lmax$, like $\lmax^{-9/2}$, whatever the other parameters. Reducing the contribution of far centres is the purpose of the pivot assignment in Section \ref{sec:projection}.

\section{Instructions to the projectionists}
\label{sec:projection}
The projected kernel $\tilde{\psi}_n$ of Definition \ref{def:finite_basis} is a finite sum of stars, so Eq. \eqref{eq:n_body_energy_decomp} evaluates its energy. We make this practical in three steps:
\begin{enumerate}[label=(P\arabic*)]
    \item compute the coefficients of the kernel in an orthonormal basis of $\mathcal{W}$, as integrals over free space;
    \item evaluate every ring from a pivot that has the short couplings of the ring next to it;
    \item compress the coefficients to a CP form of low rank.
\end{enumerate}
Step (P2) changes the kernel that is projected, but not its energy. It addresses the couplings centred far from the pivot, to which Section \ref{approximation} traced the error of the finite basis.

\subsection{Projection in free space}
\label{subsec:free_space}
By Definition \ref{def:rungs} and Plancherel's theorem, rungs with different $(\ell,m)$ are orthogonal, and for every $m$
\begin{equation}
    \label{eq:rung_gram}
    \begin{aligned}
    \left\langle\raw_{sp\ell m},\raw_{s'p'\ell m}\right\rangle_{L^2}&=\frac{1}{(2\pi)^3}\int_0^\infty k^{2\ell+2p+2p'}e^{-(s^2+s'^2)k^2/2}\,k^2\,dk\\
    &=\frac{\Gamma\left(\ell+p+p'+\frac32\right)}{16\pi^3}\left(\frac{2}{s^2+s'^2}\right)^{\ell+p+p'+\frac32}
    \end{aligned}
\end{equation}
Let $\Nrad=\Ns+\Pmax$ be the number of rungs of the finite basis with given $(\ell,m)$, and let $b=(s,p)$ run over them, that is, over the ladder rungs $(s_i,0)$, $0\leq i\leq\Ns-1$, and the derivative rungs $(\smin,p)$, $1\leq p\leq\Pmax$. For every $\ell\leq\lmax$, Eq. \eqref{eq:rung_gram} is their Gram matrix, and we choose a matrix $X^{(\ell)}$ for which the functions
\begin{equation}
    \label{eq:onb}
    \varphi_{\beta\ell\mu}=\sum_{b}X^{(\ell)}_{\beta b}\,\raw_{b\ell\mu}, \hspace{0.6cm} 1\leq\beta\leq\Nrad, \hspace{0.3cm} |\mu|\leq\ell
\end{equation}
are orthonormal. They form an orthonormal basis of $\mathcal{W}$. We write $\mu$ for the index of the harmonic, since $m$ numbers the variables, and $\nu=(\beta,\ell,\mu)$ for the index of a basis function. There are $N_{\mathcal{W}}=\Nrad(\lmax+1)^2$ basis functions.

The products of $n-1$ basis functions, one for every variable, are an orthonormal basis of $\mathcal{W}^{\otimes(n-1)}$, onto which $Q_1\cdots Q_{n-1}$ projects, so the projected kernel is
\begin{equation}
    \label{eq:projected_kernel_basis}
    \tilde{\psi}_n(\bu_1,\dots,\bu_{n-1})=\sum_{\bnu}c_{\bnu}\prod_{m=1}^{n-1}\varphi_{\nu_m}(\bu_m), \hspace{0.6cm} \bnu=(\nu_1,\dots,\nu_{n-1})
\end{equation}
with the coefficients
\begin{equation}
    \label{eq:coefficients}
    c_{\bnu}=\int\psi_n(\bu_1,\dots,\bu_{n-1})\prod_{m=1}^{n-1}\varphi_{\nu_m}(\bu_m)\,d\bu_1\cdots d\bu_{n-1}
\end{equation}
This is a sum of $N_{\mathcal{W}}^{n-1}$ stars, and in reciprocal space a CP form as in Eq. \eqref{eq:cp_form} with the factors $\hat{\varphi}_{\nu_m}$. Eq. \eqref{eq:n_body_energy_decomp} therefore gives
\begin{equation}
    \label{eq:energy_coefficients}
    E_n[\tilde{\psi}_n]=\sum_{j=1}^Nw_j\sum_{\bnu}c_{\bnu}\prod_{m=1}^{n-1}A_{\nu_m}(\br_j), \hspace{0.6cm} A_\nu(\br_j)=\frac{1}{\Omega}\sum_{\bk\in\Lambda^*}\hat{\varphi}_\nu(\bk)\,\hat{\rho_j}(-\bk)
\end{equation}
By Eq. \eqref{eq:density_j_recip} and Poisson summation,
\begin{align*}
    A_\nu(\br_j)=\sum_{i=1}^Nw_i\sum_{\bL\in\Lambda}\varphi_\nu(\br_i-\br_j+\bL)
\end{align*}
that is, $A_\nu(\br_j)$ is the integral of $\varphi_\nu$ against the density $\rho_j$ of Eq. \eqref{eq:density_j_real}. The $A_\nu$ are the counterpart of the atomic base of ACE \cite{Drautz2019-ace, Dusson2022-ace}, with the neighbours within a cutoff replaced by all atoms of the crystal.

The cell and the atoms enter Eq. \eqref{eq:energy_coefficients} only through the $A_\nu$. The coefficients are integrals of the kernel over free space, so they are computed once and serve every cell. They also serve every $\eta$. Indeed, $T_\eta(\br)=\eta^3\,T_1(\eta\br)$ and the widths of the ladder are multiples of $1/\eta$, so with a superscript for the value of $\eta$
\begin{align*}
    \psi_n^{(\eta)}=\eta^{3n}\,\psi_n^{(1)}(\eta\,\cdot\,), \hspace{0.6cm} \varphi_\nu^{(\eta)}=\eta^{3/2}\,\varphi_\nu^{(1)}(\eta\,\cdot\,), \hspace{0.6cm} c_{\bnu}^{(\eta)}=\eta^{3(n+1)/2}\,c_{\bnu}^{(1)}
\end{align*}

We compute the coefficients one variable at a time. Let $T=T_\eta$. For indices $\nu_1,\dots,\nu_m$, $m\geq 1$, define the matrix-valued function
\begin{equation}
    \label{eq:chain}
    Z_{\nu_1\cdots\nu_m}(\bu)=\int T(\bu_1)\,T(\bu_1-\bu_2)\cdots T(\bu_{m-1}-\bu_m)\,T(\bu_m-\bu)\prod_{m'=1}^{m}\varphi_{\nu_{m'}}(\bu_{m'})\,d\bu_{m'}
\end{equation}
and let $Z_{\emptyset}(\bu)=T(\bu)$ for the empty list. The couplings in the integrand follow the chain that leads from the pivot through $\bu_1,\dots,\bu_m$ to $\bu$, and the indices are listed in the order of the chain. Integrating over $\bu_1,\dots,\bu_{m-1}$ first,
\begin{align*}
    Z_{\nu_1\cdots\nu_m}(\bu)=\int\varphi_{\nu_m}(\bu_m)\left[\int T(\bu_1)\cdots T(\bu_{m-1}-\bu_m)\prod_{m'<m}\varphi_{\nu_{m'}}(\bu_{m'})\,d\bu_{m'}\right]T(\bu_m-\bu)\,d\bu_m
\end{align*}
The bracket is $Z_{\nu_1\cdots\nu_{m-1}}(\bu_m)$, which gives the recursion
\begin{equation}
    \label{eq:chain_recursion}
    Z_{\nu_1\cdots\nu_m}(\bu)=\int\varphi_{\nu_m}(\bu')\,Z_{\nu_1\cdots\nu_{m-1}}(\bu')\,T(\bu'-\bu)\,d\bu'
\end{equation}
\begin{lemma}[One variable at a time]
    \label{lem:one_variable}
    For every $n\geq 2$, every $\bnu$ and every $1\leq m\leq n-1$,
    \begin{equation}
        \label{eq:coefficients_one_variable}
        c_{\bnu}=\int\varphi_{\nu_m}(\bu)\,\Tr\left[Z_{\nu_1\cdots\nu_{m-1}}(\bu)\,Z_{\nu_{n-1}\cdots\nu_{m+1}}(\bu)^T\right]d\bu
    \end{equation}
    Here the second factor is the chain on the other side of the ring, from the pivot through $\bu_{n-1},\bu_{n-2},\dots,\bu_{m+1}$, so its indices are listed in decreasing order. In particular, for $n=3$ and $n=4$,
    \begin{align*}
        c_{\nu_1\nu_2}=\int\varphi_{\nu_2}(\bu)\,\Tr\left[Z_{\nu_1}(\bu)\,T(\bu)\right]d\bu, \hspace{0.6cm} c_{\nu_1\nu_2\nu_3}=\int\varphi_{\nu_2}(\bu)\,\Tr\left[Z_{\nu_1}(\bu)\,Z_{\nu_3}(\bu)^T\right]d\bu
    \end{align*}
\end{lemma}
\begin{proof}
    We split the ring at $\bu_m$. In Eq. \eqref{eq:ring_kernel}, write $\psi_n=\Tr\left[M\,M'\right]$ with
    \begin{align*}
        M=T(\bu_1)\,T(\bu_1-\bu_2)\cdots T(\bu_{m-1}-\bu_m), \hspace{0.6cm} M'=T(\bu_m-\bu_{m+1})\cdots T(\bu_{n-2}-\bu_{n-1})\,T(\bu_{n-1})
    \end{align*}
    The matrix $M$ is the product of the couplings in Eq. \eqref{eq:chain} for the indices $\nu_1,\dots,\nu_{m-1}$ and $\bu=\bu_m$, so
    \begin{align*}
        \int M\prod_{m'<m}\varphi_{\nu_{m'}}(\bu_{m'})\,d\bu_{m'}=Z_{\nu_1\cdots\nu_{m-1}}(\bu_m)
    \end{align*}
    The coupling is symmetric and even, so
    \begin{align*}
        M'^{\,T}=T(\bu_{n-1})\,T(\bu_{n-1}-\bu_{n-2})\cdots T(\bu_{m+1}-\bu_m)
    \end{align*}
    This is the product of the couplings in Eq. \eqref{eq:chain} for the indices $\nu_{n-1},\nu_{n-2},\dots,\nu_{m+1}$, with the variables $\bu_{n-1},\bu_{n-2},\dots,\bu_{m+1}$ in place of $\bu_1,\bu_2,\dots$ and with $\bu=\bu_m$, so
    \begin{align*}
        \int M'^{\,T}\prod_{m'>m}\varphi_{\nu_{m'}}(\bu_{m'})\,d\bu_{m'}=Z_{\nu_{n-1}\cdots\nu_{m+1}}(\bu_m)
    \end{align*}
    The matrix $M$ does not contain $\bu_{m+1},\dots,\bu_{n-1}$, and $M'$ does not contain $\bu_1,\dots,\bu_{m-1}$. Integrating over these variables first in Eq. \eqref{eq:coefficients} therefore gives
    \begin{align*}
        c_{\bnu}&=\int\Tr\left[M\,M'\right]\prod_{m'=1}^{n-1}\varphi_{\nu_{m'}}(\bu_{m'})\,d\bu_{m'}\\
        &=\int\varphi_{\nu_m}(\bu_m)\,\Tr\left[\left(\int M\prod_{m'<m}\varphi_{\nu_{m'}}(\bu_{m'})\,d\bu_{m'}\right)\left(\int M'\prod_{m'>m}\varphi_{\nu_{m'}}(\bu_{m'})\,d\bu_{m'}\right)\right]d\bu_m\\
        &=\int\varphi_{\nu_m}(\bu_m)\,\Tr\left[Z_{\nu_1\cdots\nu_{m-1}}(\bu_m)\,Z_{\nu_{n-1}\cdots\nu_{m+1}}(\bu_m)^T\right]d\bu_m
    \end{align*}
    which is Eq. \eqref{eq:coefficients_one_variable}. The order of integration is free, because $\norm{T(\br)}_2\leq C$ by the proof of Lemma \ref{lem:rings_converge} and the basis functions are integrable, so that the integral in Eq. \eqref{eq:coefficients} converges absolutely.
\end{proof}
In reciprocal space the recursion is a product. Since $T$ is even, Eq. \eqref{eq:chain_recursion} is a convolution,
\begin{align*}
    Z_{\nu_1\cdots\nu_m}=F*T, \hspace{0.6cm} \hat{Z}_{\nu_1\cdots\nu_m}=\hat{F}\,\hat{T}, \hspace{0.6cm} F=\varphi_{\nu_m}\,Z_{\nu_1\cdots\nu_{m-1}}
\end{align*}
All functions here are radial functions times spherical harmonics. By Eqs. \eqref{eq:dipole_tensor_radial_angular_form}, \eqref{eq:shifted_coupling} and \eqref{eq:onb},
\begin{align*}
    T(\br)=t(r)\,S(\hat{\br}), \hspace{0.6cm} \hat{T}(\bk)=\hat{t}(k)\,S(\hat{\bk}), \hspace{0.6cm} \varphi_{\beta\ell\mu}(\bu)=R_{\beta\ell}(u)\,Y_\ell^\mu(\hat{\bu})
\end{align*}
with radial functions $R_{\beta\ell}$ and
\begin{align*}
    S(\hat{\br})=3\hat{\br}\hat{\br}^T-I, \hspace{0.6cm} t(r)=\frac{D(\eta r)}{r^3}, \hspace{0.6cm} \hat{t}(k)=-\frac{4\pi}{3}\,e^{-\so^2k^2/2}
\end{align*}
Three rules reduce every step to integrals over a radius. The entries of $S$ are spherical harmonics of degree $2$, so
\begin{equation}
    \label{eq:rule_product}
    Y_\ell^\mu(\hat{\bu})\,S_{ij}(\hat{\bu})=\sum_{J}\sum_{M=-J}^{J}a^{\ell\mu,ij}_{JM}\,Y_J^M(\hat{\bu}), \hspace{0.6cm} a^{\ell\mu,ij}_{JM}=\int_{\bbS^2}Y_\ell^\mu\,S_{ij}\,Y_J^M
\end{equation}
where $J$ runs over the nonnegative numbers among $\ell-2$, $\ell$ and $\ell+2$. By the plane-wave expansion in the proof of Theorem \ref{thm:shift}, a radial function $g$ times a harmonic has the Fourier transform
\begin{equation}
    \label{eq:rule_forward}
    g(u)\,Y_J^M(\hat{\bu})\quad\longleftrightarrow\quad 4\pi(-\ii)^J\left[\int_0^\infty g(u)\,j_J(ku)\,u^2\,du\right]Y_J^M(\hat{\bk})
\end{equation}
and a radial function $G$ times a harmonic is the Fourier transform of
\begin{equation}
    \label{eq:rule_backward}
    \frac{\ii^J}{2\pi^2}\left[\int_0^\infty G(k)\,j_J(ku)\,k^2\,dk\right]Y_J^M(\hat{\bu})\quad\longleftrightarrow\quad G(k)\,Y_J^M(\hat{\bk})
\end{equation}
For the first function of the recursion, with $\nu=(\beta,\ell,\mu)$, we have $F=\varphi_\nu\,T$. Applying Eq. \eqref{eq:rule_product} to $F$, then Eq. \eqref{eq:rule_forward}, then Eq. \eqref{eq:rule_product} to $\hat{F}\,\hat{T}$, and then Eq. \eqref{eq:rule_backward} gives
\begin{equation}
    \label{eq:first_chain}
    Z_\nu(\bu)_{il}=\sum_{J,J'}\sum_{M'=-J'}^{J'}\left[\sum_{M=-J}^{J}\sum_{j=1}^{3}a^{\ell\mu,ij}_{JM}\,a^{JM,jl}_{J'M'}\right]z_{JJ'}(u)\,Y_{J'}^{M'}(\hat{\bu})
\end{equation}
with the radial functions
\begin{align*}
    z_{JJ'}(u)=\frac{2}{\pi}\,\ii^{J'-J}\int_0^\infty\hat{t}(k)\left[\int_0^\infty R_{\beta\ell}(r)\,t(r)\,j_J(kr)\,r^2\,dr\right]j_{J'}(ku)\,k^2\,dk
\end{align*}
Here $J$ is as in Eq. \eqref{eq:rule_product}, $J'$ runs over the nonnegative numbers among $J-2$, $J$ and $J+2$, and $\ii^{J'-J}=\pm 1$. The further functions follow in the same way. Finally, with $\nu_m=(\beta_m,\ell_m,\mu_m)$, Eq. \eqref{eq:coefficients_one_variable} reads
\begin{align*}
    \boxed{c_{\bnu}=\int_0^\infty R_{\beta_m\ell_m}(u)\left[\int_{\bbS^2}Y_{\ell_m}^{\mu_m}(\hat{\bu})\,\Tr\left[Z_{\nu_1\cdots\nu_{m-1}}(u\hat{\bu})\,Z_{\nu_{n-1}\cdots\nu_{m+1}}(u\hat{\bu})^T\right]d\hat{\bu}\right]u^2\,du}
\end{align*}
The integral over the sphere is a finite sum of integrals of three spherical harmonics. These are integrals of polynomials, like the coefficients in Eq. \eqref{eq:rule_product}, and a product rule with Gauss--Legendre nodes in $\cos\theta$ and equally spaced azimuths evaluates them exactly. The integrals over the radii $r$, $k$ and $u$ have smooth integrands that decay like Gaussians, and we evaluate them by Gauss--Legendre quadrature on intervals.

\subsection{Pivot assignment}
\label{subsec:pivot_assignment}
The energy does not prescribe the pivot. A ring is a closed walk through $n$ atoms, the trace in Eq. \eqref{eq:ring_kernel} is cyclic and $E_n$ sums over all tuples of atoms, so every ring may be evaluated from any of its atoms. We evaluate it from an atom that has the short couplings of the ring next to it. Which couplings are short is decided by a smooth switch, which splits every coupling into two parts.
\begin{definition}[Near and far parts]
    \label{def:near_far}
    Let $r_c=2/\eta$ and $w_c=1/\eta$. The \textit{switch} is the function
    \begin{equation}
        \label{eq:switch}
        \cut(r)=\frac{\operatorname{erfc}\left(\frac{r-r_c}{w_c}\right)\operatorname{erfc}\left(\frac{-r-r_c}{w_c}\right)}{\operatorname{erfc}\left(-\frac{r_c}{w_c}\right)^{2}}
    \end{equation}
    and the \textit{near part} and the \textit{far part} of the coupling are
    \begin{align*}
        T^{<}(\br)=\cut(r)\,T_\eta(\br), \hspace{0.6cm} T^{>}(\br)=\left(1-\cut(r)\right)T_\eta(\br)
    \end{align*}
\end{definition}
The near part is the coupling within the disc of radius $2/\eta$ of Figure \ref{fig:far_centres}, cut off smoothly, and the far part is the rest.
\begin{lemma}[The switch]
    \label{lem:switch}
    The switch is smooth and even, $\cut(0)=1$, $0<\cut(r)\leq 1$, and
    \begin{equation}
        \label{eq:switch_tail}
        \cut(r)\leq e^{-(r-r_c)^2/w_c^2} \hspace{0.6cm} \text{for } r\geq r_c
    \end{equation}
    The parts $T^{<}$ and $T^{>}$ are smooth, symmetric and even, and their spectral norms are at most $\norm{T_\eta(\br)}_2$ at every $\br$.
\end{lemma}

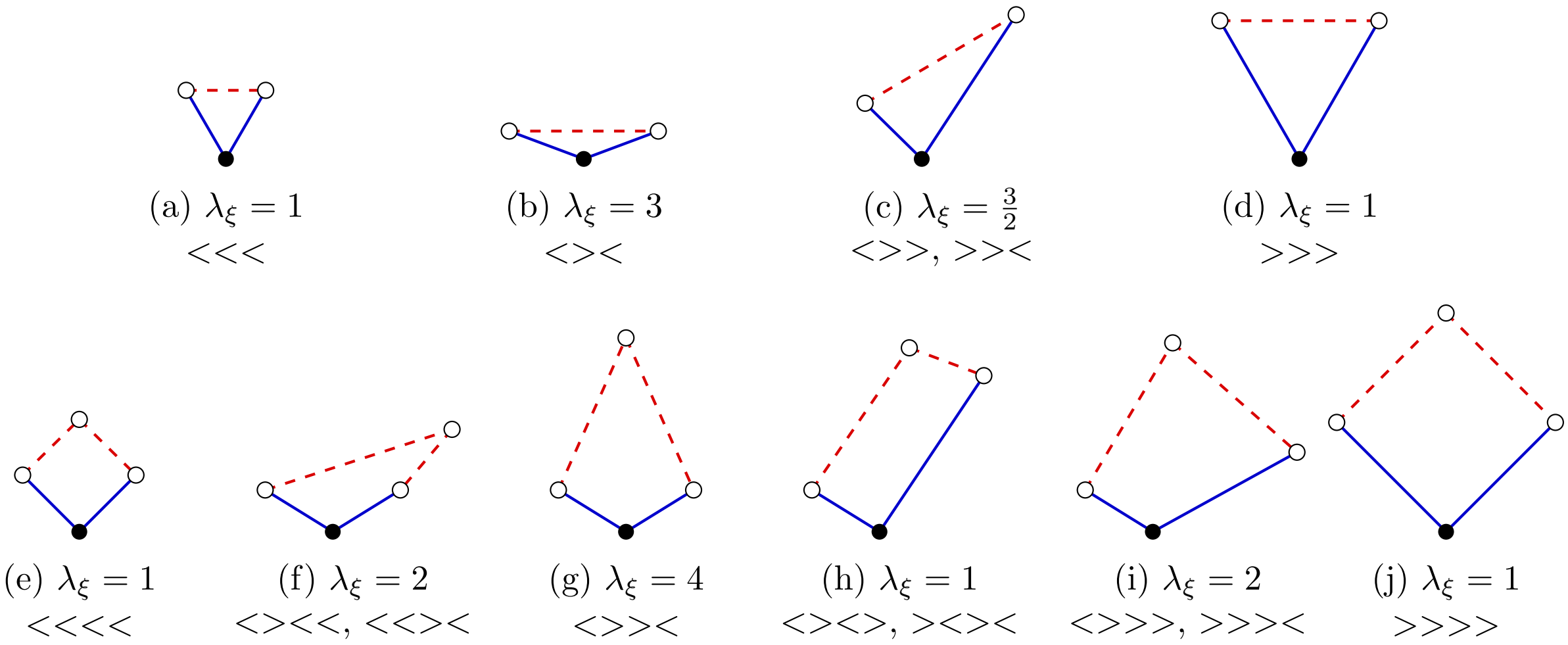
\begin{figure}[ht]
\centering
\begin{tikzpicture}[scale=1.0,
  piv/.style={circle,fill=black,inner sep=1.6pt},
  atom/.style={circle,draw=black,fill=white,inner sep=1.6pt},
  leg/.style={blue!80!black,thick},
  pr/.style={red!85!black,thick,dashed}]
\begin{scope}[xshift=2.575cm]
\coordinate (p) at (0,0); \coordinate (a1) at (-0.4,0.69); \coordinate (a2) at (0.4,0.69);
\draw[leg] (p)--(a1); \draw[leg] (p)--(a2); \draw[pr] (a1)--(a2);
\node[piv] at (p) {}; \node[atom] at (a1) {}; \node[atom] at (a2) {};
\node at (0.0,-0.5) {\small (a) $\lambda_\xi=1$};
\node at (0.0,-0.95) {\small ${<}{<}{<}$};
\end{scope}
\begin{scope}[xshift=6.175cm]
\coordinate (p) at (0,0); \coordinate (a1) at (-0.75,0.28); \coordinate (a2) at (0.75,0.28);
\draw[leg] (p)--(a1); \draw[leg] (p)--(a2); \draw[pr] (a1)--(a2);
\node[piv] at (p) {}; \node[atom] at (a1) {}; \node[atom] at (a2) {};
\node at (0.0,-0.5) {\small (b) $\lambda_\xi=3$};
\node at (0.0,-0.95) {\small ${<}{>}{<}$};
\end{scope}
\begin{scope}[xshift=9.575cm]
\coordinate (p) at (0,0); \coordinate (a1) at (-0.57,0.56); \coordinate (a2) at (0.95,1.45);
\draw[leg] (p)--(a1); \draw[leg] (p)--(a2); \draw[pr] (a1)--(a2);
\node[piv] at (p) {}; \node[atom] at (a1) {}; \node[atom] at (a2) {};
\node at (0.2,-0.5) {\small (c) $\lambda_\xi=\frac32$};
\node at (0.2,-0.95) {\small ${<}{>}{>}$, ${>}{>}{<}$};
\end{scope}
\begin{scope}[xshift=13.375cm]
\coordinate (p) at (0,0); \coordinate (a1) at (-0.8,1.39); \coordinate (a2) at (0.8,1.39);
\draw[leg] (p)--(a1); \draw[leg] (p)--(a2); \draw[pr] (a1)--(a2);
\node[piv] at (p) {}; \node[atom] at (a1) {}; \node[atom] at (a2) {};
\node at (0.0,-0.5) {\small (d) $\lambda_\xi=1$};
\node at (0.0,-0.95) {\small ${>}{>}{>}$};
\end{scope}
\begin{scope}[yshift=-3.75cm]
\begin{scope}[xshift=1.1cm]
\coordinate (p) at (0,0); \coordinate (a1) at (-0.57,0.57); \coordinate (a2) at (0,1.13); \coordinate (a3) at (0.57,0.57);
\draw[leg] (p)--(a1); \draw[leg] (p)--(a3); \draw[pr] (a1)--(a2); \draw[pr] (a2)--(a3);
\node[piv] at (p) {}; \node[atom] at (a1) {}; \node[atom] at (a2) {}; \node[atom] at (a3) {};
\node at (0.0,-0.5) {\small (e) $\lambda_\xi=1$};
\node at (0.0,-0.95) {\small ${<}{<}{<}{<}$};
\end{scope}
\begin{scope}[xshift=3.65cm]
\coordinate (p) at (0,0); \coordinate (a1) at (-0.68,0.42); \coordinate (a2) at (1.2,1.03); \coordinate (a3) at (0.68,0.42);
\draw[leg] (p)--(a1); \draw[leg] (p)--(a3); \draw[pr] (a1)--(a2); \draw[pr] (a2)--(a3);
\node[piv] at (p) {}; \node[atom] at (a1) {}; \node[atom] at (a2) {}; \node[atom] at (a3) {};
\node at (0.2,-0.5) {\small (f) $\lambda_\xi=2$};
\node at (0.2,-0.95) {\small ${<}{>}{<}{<}$, ${<}{<}{>}{<}$};
\end{scope}
\begin{scope}[xshift=6.6cm]
\coordinate (p) at (0,0); \coordinate (a1) at (-0.68,0.42); \coordinate (a2) at (0,1.95); \coordinate (a3) at (0.68,0.42);
\draw[leg] (p)--(a1); \draw[leg] (p)--(a3); \draw[pr] (a1)--(a2); \draw[pr] (a2)--(a3);
\node[piv] at (p) {}; \node[atom] at (a1) {}; \node[atom] at (a2) {}; \node[atom] at (a3) {};
\node at (0.0,-0.5) {\small (g) $\lambda_\xi=4$};
\node at (0.0,-0.95) {\small ${<}{>}{>}{<}$};
\end{scope}
\begin{scope}[xshift=9.15cm]
\coordinate (p) at (0,0); \coordinate (a1) at (-0.68,0.42); \coordinate (a2) at (0.3,1.85); \coordinate (a3) at (1.05,1.57);
\draw[leg] (p)--(a1); \draw[leg] (p)--(a3); \draw[pr] (a1)--(a2); \draw[pr] (a2)--(a3);
\node[piv] at (p) {}; \node[atom] at (a1) {}; \node[atom] at (a2) {}; \node[atom] at (a3) {};
\node at (0.2,-0.5) {\small (h) $\lambda_\xi=1$};
\node at (0.2,-0.95) {\small ${<}{>}{<}{>}$, ${>}{<}{>}{<}$};
\end{scope}
\begin{scope}[xshift=11.9cm]
\coordinate (p) at (0,0); \coordinate (a1) at (-0.68,0.42); \coordinate (a2) at (0.2,1.9); \coordinate (a3) at (1.45,0.8);
\draw[leg] (p)--(a1); \draw[leg] (p)--(a3); \draw[pr] (a1)--(a2); \draw[pr] (a2)--(a3);
\node[piv] at (p) {}; \node[atom] at (a1) {}; \node[atom] at (a2) {}; \node[atom] at (a3) {};
\node at (0.35,-0.5) {\small (i) $\lambda_\xi=2$};
\node at (0.35,-0.95) {\small ${<}{>}{>}{>}$, ${>}{>}{>}{<}$};
\end{scope}
\begin{scope}[xshift=14.85cm]
\coordinate (p) at (0,0); \coordinate (a1) at (-1.1,1.1); \coordinate (a2) at (0,2.2); \coordinate (a3) at (1.1,1.1);
\draw[leg] (p)--(a1); \draw[leg] (p)--(a3); \draw[pr] (a1)--(a2); \draw[pr] (a2)--(a3);
\node[piv] at (p) {}; \node[atom] at (a1) {}; \node[atom] at (a2) {}; \node[atom] at (a3) {};
\node at (0.0,-0.5) {\small (j) $\lambda_\xi=1$};
\node at (0.0,-0.95) {\small ${>}{>}{>}{>}$};
\end{scope}
\end{scope}
\end{tikzpicture}
\caption{The classes of patterns for $n=3$ (top) and $n=4$ (bottom), with the conventions of Figure \ref{fig:cycle_from_stars}. Short couplings stand for near parts and long couplings for far parts. Below each ring: the kept patterns of its class, with the weight $\lambda_\xi$ of each. The ring is drawn for the first of them, read from the pivot through the atom on its left, and the second pattern (when present) is its mirror image.}
\label{fig:patterns}
\end{figure}

As in the proof of Lemma \ref{lem:leg_by_leg}, write $\bu_0=\bu_n=\mathbf{0}$ for the position of the pivot, so that the couplings of the ring are $T(\bu_m-\bu_{m+1})$, $0\leq m\leq n-1$, and the couplings $0$ and $n-1$ are those at the pivot. A \textit{pattern} $\xi=(\xi_0,\dots,\xi_{n-1})\in\{<,>\}^n$ selects the near or the far part of every coupling,
\begin{equation}
    \label{eq:pattern_kernel}
    \psi_n^\xi(\bu_1,\dots,\bu_{n-1})=\Tr\left[\prod_{m=0}^{n-1}T^{\xi_m}(\bu_m-\bu_{m+1})\right], \hspace{0.6cm} \psi_n=\sum_{\xi}\psi_n^\xi
\end{equation}
The \textit{cyclic shift} of a pattern is $\operatorname{sh}\xi=(\xi_{n-1},\xi_0,\dots,\xi_{n-2})$, and a \textit{class} is the set of all cyclic shifts of one pattern.
\begin{lemma}[Cyclic shifts]
    \label{lem:cyclic_shift}
    For every pattern $\xi$,
    \begin{align*}
        E_n\left[\psi_n^{\operatorname{sh}\xi}\right]=E_n\left[\psi_n^{\xi}\right]
    \end{align*}
    Consequently, for any numbers $\lambda_\xi$ whose sum over every class $C$ is the number $|C|$ of its patterns,
    \begin{equation}
        \label{eq:pattern_weights}
        E_n\Big[\sum_\xi\lambda_\xi\,\psi_n^\xi\Big]=E_n\left[\psi_n\right]
    \end{equation}
\end{lemma}
A cyclic shift of the pattern moves the pivot to the next atom of the ring, so the weights $\lambda_\xi$ decide from which of its atoms a ring is evaluated. A \textit{chain} of a pattern is a maximal run of near couplings that follow each other around the ring.
\begin{definition}[Pivot assignment]
    \label{def:kept}
    A pattern is \textit{kept} if no pattern of its class has more near couplings at the pivot. The kept patterns of a class $C$ share the weight $|C|$ equally,
    \begin{align*}
        \lambda_\xi=\frac{|C|}{\#\{\text{kept patterns of } C\}} \hspace{0.3cm} \text{if } \xi\in C \text{ is kept}, \hspace{0.9cm} \lambda_\xi=0 \hspace{0.3cm} \text{otherwise}
    \end{align*}
    and the \textit{assigned kernel} is $\psi_n^{\lambda}=\sum_\xi\lambda_\xi\,\psi_n^\xi$.
\end{definition}
By Lemma \ref{lem:cyclic_shift}, $E_n[\psi_n^\lambda]=E_n[\psi_n]$. Figure \ref{fig:patterns} shows the classes and their kept patterns for $n=3$ and $n=4$.

The assignment is aimed at the near parts, the parts of the couplings within the discs of Figure \ref{fig:far_centres}, which the finite basis resolves only where they are centred near the pivot. The centres of a coupling are its two ends, since $T(\bu_m-\bu_{m+1})$ is centred at $\bu_{m+1}$ as a function of $\bu_m$, and at $\bu_m$ as a function of $\bu_{m+1}$. Where a coupling is centred beyond $a_0$, Theorem \ref{thm:near_far} relies on the decay of the kernel alone, that is, on the bound
\begin{equation}
    \label{eq:kernel_decay}
    \left|\psi_n(\bu_1,\dots,\bu_{n-1})\right|\leq 3\prod_{m=0}^{n-1}\norm{T_\eta(\bu_m-\bu_{m+1})}_2
\end{equation}
which gives the term $C_n\,a_0^{-9/2}$ of Eq. \eqref{eq:near_far}. In a kept pattern with one chain, the pivot lies on the chain (Figure \ref{fig:patterns}), so a near coupling is centred far from the pivot only where a near coupling is long. The switch then adds a Gaussian factor to both bounds.
\FloatBarrier
\begin{proposition}[Near couplings stay at the pivot]
    \label{prop:near_at_pivot}
        Let $\xi$ be a kept pattern whose near couplings form one chain of $n_<\geq 1$ couplings, and let $\bu_j$, $1\leq j\leq n-1$, be an end of a near coupling, that is, $\xi_{j-1}={<}$ or $\xi_j={<}$. Then, wherever $|\bu_j|\geq n_<r_c$,
    \begin{equation}
        \label{eq:near_factor}
        \left|\psi_n^\xi(\bu_1,\dots,\bu_{n-1})\right|\leq\exp\left(-\frac{(|\bu_j|/n_<-r_c)^2}{w_c^2}\right)\cdot 3\prod_{m=0}^{n-1}\norm{T_\eta(\bu_m-\bu_{m+1})}_2
    \end{equation}
    Consequently, for every $a_0\geq n_<r_c$ and with the constant $C_n$ of Theorem \ref{thm:near_far},
    \begin{equation}
        \label{eq:near_far_tuples}
        \boxed{\left(\int_{|\bu_j|>a_0}\left|\psi_n^\xi\right|^2d\bu_1\cdots d\bu_{n-1}\right)^{1/2}\leq\exp\left(-\frac{(a_0/n_<-r_c)^2}{w_c^2}\right)\cdot C_n\,a_0^{-9/2}}
    \end{equation}
\end{proposition}
\begin{proof}
    Let $r_m=|\bu_m-\bu_{m+1}|$ be the length of the coupling $m$, and let $a=|\bu_j|\geq n_<r_c$. By Definition \ref{def:near_far} and Lemma \ref{lem:switch},
    \begin{align*}
        \norm{T^{<}(\br)}_2=\cut(r)\,\norm{T_\eta(\br)}_2, \hspace{0.6cm} \norm{T^{>}(\br)}_2\leq\norm{T_\eta(\br)}_2, \hspace{0.6cm} \cut(r)\leq 1
    \end{align*}
    Since $|\Tr A|\leq 3\norm{A}_2$, every near coupling $m^*$ therefore satisfies
    \begin{align*}
        \left|\psi_n^\xi\right|\leq 3\prod_{m=0}^{n-1}\norm{T^{\xi_m}(\bu_m-\bu_{m+1})}_2\leq 3\,\cut(r_{m^*})\prod_{m=0}^{n-1}\norm{T_\eta(\bu_m-\bu_{m+1})}_2
    \end{align*}
    Since $a/n_<\geq r_c$, Eq. \eqref{eq:switch_tail} gives
    \begin{align*}
        \cut(r_{m^*})\leq\exp\left(-\frac{(r_{m^*}-r_c)^2}{w_c^2}\right)\leq\exp\left(-\frac{(a/n_<-r_c)^2}{w_c^2}\right) \hspace{0.6cm} \text{if } r_{m^*}\geq\frac{a}{n_<}
    \end{align*}
    It remains to find a near coupling of length at least $a/n_<$. Since $n_<\geq 1$, some cyclic shift of $\xi$ has a near coupling at the pivot. Since $\xi$ is kept, it has one as well, that is,
    \begin{align*}
        \xi_0={<} \hspace{0.6cm} \text{or} \hspace{0.6cm} \xi_{n-1}={<}
    \end{align*}
    The chain contains a coupling at the pivot $\bu_0=\bu_n=\mathbf{0}$ and a coupling with the end $\bu_j$, and its couplings follow each other around the ring. Hence it contains all of the couplings $0,\dots,j-1$ or all of the couplings $j,\dots,n-1$, and by the triangle inequality
    \begin{align*}
        a=|\bu_j|\leq\sum_{m=0}^{j-1}r_m \hspace{0.6cm} \text{or} \hspace{0.6cm} a=|\bu_j|\leq\sum_{m=j}^{n-1}r_m
    \end{align*}
    Either sum consists of the lengths of at most $n_<$ near couplings, so one of them is at least $a/n_<$.     This proves Eq. \eqref{eq:near_factor}. For Eq. \eqref{eq:near_far_tuples}, let $a_0\geq n_<r_c$ and let $\Psi_n$ be the right-hand side of Eq. \eqref{eq:kernel_decay}. Where $|\bu_j|>a_0$ we have $|\bu_j|/n_<-r_c>a_0/n_<-r_c\geq 0$, so Eq. \eqref{eq:near_factor} gives
    \begin{align*}
        \left|\psi_n^\xi\right|\leq\exp\left(-\frac{(|\bu_j|/n_<-r_c)^2}{w_c^2}\right)\Psi_n\leq\exp\left(-\frac{(a_0/n_<-r_c)^2}{w_c^2}\right)\Psi_n
    \end{align*}
    Squaring and integrating over the tuples with $|\bu_j|>a_0$,
    \begin{align*}
        \int_{|\bu_j|>a_0}\left|\psi_n^\xi\right|^2d\bu_1\cdots d\bu_{n-1}\leq\exp\left(-\frac{2(a_0/n_<-r_c)^2}{w_c^2}\right)\int_{|\bu_j|>a_0}\Psi_n^2\,d\bu_1\cdots d\bu_{n-1}
    \end{align*}
    The last integral is bounded in the proof of Theorem \ref{thm:near_far}. With the function $g$ and the constants $c_j$ and $C_n$ of that proof, $\Psi_n^2\leq 9\prod_{m=0}^{n-1}g(\bu_m-\bu_{m+1})$ and
    \begin{align*}
        \int_{|\bu_j|>a_0}\Psi_n^2\,d\bu_1\cdots d\bu_{n-1}\leq 9\int_{|\bu|>a_0}g^{*j}(\bu)\,g^{*(n-j)}(\bu)\,d\bu\leq 4\pi\,c_jc_{n-j}\,a_0^{-9}\leq\frac12\,C_n^2\,a_0^{-9}
    \end{align*}
    Taking square roots gives Eq. \eqref{eq:near_far_tuples}.
\end{proof}

We project the assigned kernel in place of $\psi_n$,
\begin{equation}
    \label{eq:assigned_projected}
    \tilde{\psi}_n^\lambda=Q_1\cdots Q_{n-1}\,\psi_n^\lambda, \hspace{0.6cm} c_{\bnu}=\sum_\xi\lambda_\xi\,c_{\bnu}^\xi
\end{equation}
where $c_{\bnu}^\xi$ are the coefficients of $\psi_n^\xi$, given by Lemma \ref{lem:one_variable} with $T^{\xi_m}$ in place of $T$ for the coupling $m$. Eqs. \eqref{eq:projected_kernel_basis} and \eqref{eq:energy_coefficients} hold for $\tilde{\psi}_n^\lambda$ with these coefficients, and so does the scaling in $\eta$, since $r_c$ and $w_c$ are multiples of $1/\eta$.

\subsection{Compression}
\label{subsec:compression}
The assigned kernel is invariant under rotations and reflections of all variables at once,
\begin{align*}
    \psi_n^{\lambda}(O\bu_1,\dots,O\bu_{n-1})=\psi_n^{\lambda}(\bu_1,\dots,\bu_{n-1}) \hspace{0.6cm} \text{for every orthogonal matrix } O
\end{align*}
since $T^{\xi_m}(O\br)=O\,T^{\xi_m}(\br)\,O^T$ and the trace is invariant under conjugation. The basis function $\varphi_{\beta\ell\mu}$ is a radial function times $Y_\ell^\mu$, and the coefficients are integrals over free space. For fixed $\beta_1,\dots,\beta_{n-1}$ and $\ell_1,\dots,\ell_{n-1}$ they are therefore an invariant tensor in the indices $\mu_1,\dots,\mu_{n-1}$. Nonzero invariant tensors exist only if $\ell_1+\dots+\ell_{n-1}$ is even, and they are spanned by finitely many orthonormal tensors $C^{\sigma}$, the generalised Clebsch--Gordan coefficients of ACE \cite{Drautz2019-ace, Dusson2022-ace}. We call $\sigma$ an \textit{invariant channel}, write $\ell^\sigma_1,\dots,\ell^\sigma_{n-1}$ for its degrees, and obtain
\begin{equation}
    \label{eq:channels}
    c_{\bnu}=\sum_{\sigma}c^{\sigma}_{\beta_1\cdots\beta_{n-1}}\,C^{\sigma}_{\mu_1\cdots\mu_{n-1}}
\end{equation}
where the sum is over the channels with the degrees $\ell_1,\dots,\ell_{n-1}$ of $\bnu$. For $n=3$ there is one channel for every $\ell\leq\lmax$, with $\ell_1=\ell_2=\ell$ and $C^\sigma_{\mu_1\mu_2}=\delta_{\mu_1\mu_2}/\sqrt{2\ell+1}$. For $n=4$ there is one channel for every triple of degrees with an even sum that satisfies the triangle inequality.

In every channel we approximate the coefficients by a CP form of rank $R_\sigma$ in the radial indices,
\begin{equation}
    \label{eq:sacp}
    c^{\sigma}_{\beta_1\cdots\beta_{n-1}}\approx\sum_{r=1}^{R_\sigma}\prod_{m=1}^{n-1}U^{\sigma,m}_{\beta_mr}
\end{equation}
The tensor-reduced ACE \cite{Darby2023-trace} compresses the species and radial indices of an ACE model in the same manner, by a symmetric CP form that leaves the coupling tensors intact. Here the factors $U^{\sigma,m}$ differ between the variables and between the channels, and they are fitted to a given kernel. With Eq. \eqref{eq:channels}, Eq. \eqref{eq:energy_coefficients} becomes
\begin{equation}
    \label{eq:compressed_energy}
    E_n[\tilde{\psi}_n^\lambda]\approx\sum_{j=1}^Nw_j\sum_\sigma\sum_{r=1}^{R_\sigma}\sum_{\mu_1,\dots,\mu_{n-1}}C^\sigma_{\mu_1\cdots\mu_{n-1}}\prod_{m=1}^{n-1}B^{\sigma,m}_{r\mu_m}(\br_j)
\end{equation}
with
\begin{align*}
    B^{\sigma,m}_{r\mu}(\br_j)=\sum_{\beta=1}^{\Nrad}U^{\sigma,m}_{\beta r}\,A_{\beta\ell^\sigma_m\mu}(\br_j)
\end{align*}
Every term is again a star. There are $\sum_\sigma R_\sigma N_\sigma$ of them per atom, where $N_\sigma$ is the number of nonzero entries of $C^\sigma$, against $N_{\mathcal{W}}^{n-1}$ in Eq. \eqref{eq:energy_coefficients}. The compression acts on the radial indices only, so the contribution of every channel remains invariant under rotations.

It remains to choose the factors $U^{\sigma,m}$. We fit them by least squares, in a norm that measures the error of the energy rather than the error of the kernel. Let $\delta c^\sigma$ be the difference of the two sides of Eq. \eqref{eq:sacp}, and let $\delta c_{\bnu}$, $\delta\psi$ and $\delta E_n$ be the resulting errors of the coefficients, of the kernel and of the energy. The basis functions and the tensors $C^\sigma$ are orthonormal, so
\begin{align*}
    \norm{\delta\psi}_{L^2}^2=\sum_{\bnu}\delta c_{\bnu}^2=\sum_\sigma\norm{\delta c^\sigma}_F^2
\end{align*}
For the energy, let $n=3$ and write $\ell$ for the channel with the degrees $\ell_1=\ell_2=\ell$. Eqs. \eqref{eq:energy_coefficients} and \eqref{eq:channels} give
\begin{align*}
    \delta E_3=\sum_{j=1}^Nw_j\sum_{\ell=0}^{\lmax}\frac{1}{\sqrt{2\ell+1}}\sum_{|\mu|\leq\ell}A_{\ell\mu}(\br_j)^T\,\delta c^\ell\,A_{\ell\mu}(\br_j), \hspace{0.6cm} A_{\ell\mu}(\br_j)=\left(A_{\beta\ell\mu}(\br_j)\right)_{\beta=1}^{\Nrad}
\end{align*}
The vectors $A_{\ell\mu}(\br_j)$ depend on the cell and the atoms, whereas the factors are to be computed once, like the coefficients. We therefore model the vectors on the two sides of $\delta c^\ell$, which belong to the two variables, as independent random vectors $A$ and $A'$ with the same second moments $G_\ell=\mathbb{E}\left[AA^T\right]$. The mean square of the form is then
\begin{align*}
    \mathbb{E}\left[\left(A^T\,\delta c^\ell\,A'\right)^2\right]=\mathbb{E}\left[A^T\,\delta c^\ell\,G_\ell\,(\delta c^\ell)^TA\right]=\Tr\left[G_\ell\,\delta c^\ell\,G_\ell\,(\delta c^\ell)^T\right]=\norm{G_\ell^{1/2}\,\delta c^\ell\,G_\ell^{1/2}}_F^2
\end{align*}
This is the norm in which we fit. For $G_\ell=I$ it is the Frobenius norm.

For general $n$ the channel $\sigma$ enters the energy through forms in $n-1$ vectors, one for every variable. With independent vectors and the second moments $G_{\ell^\sigma_m}$ for the variable $\bu_m$, the mean square of such a form is $\norm{\delta\hat{c}^\sigma}_F^2$ with
\begin{align*}
    \delta\hat{c}^\sigma_{\beta_1\cdots\beta_{n-1}}=\sum_{\beta'_1,\dots,\beta'_{n-1}}\,\prod_{m=1}^{n-1}\left(G_{\ell^\sigma_m}^{1/2}\right)_{\beta_m\beta'_m}\delta c^\sigma_{\beta'_1\cdots\beta'_{n-1}}
\end{align*}
which is $G_\ell^{1/2}\,\delta c^\ell\,G_\ell^{1/2}$ for $n=3$. Here $\delta\hat{c}^\sigma$ is the error of a CP form with the factors $G_{\ell^\sigma_m}^{1/2}U^{\sigma,m}$, so at every order we fit a CP form in the Frobenius norm. For $n=3$ the fit is explicit. The CP form is the matrix $U^{\ell,1}(U^{\ell,2})^T$, and
\begin{align*}
    G_\ell^{1/2}\,\delta c^\ell\,G_\ell^{1/2}=G_\ell^{1/2}\,c^\ell\,G_\ell^{1/2}-\left(G_\ell^{1/2}U^{\ell,1}\right)\left(G_\ell^{1/2}U^{\ell,2}\right)^T
\end{align*}
where the last term runs over all matrices of rank at most $R_\ell$. The closest of them to $G_\ell^{1/2}c^\ell G_\ell^{1/2}$ in the Frobenius norm is its singular value decomposition truncated at the rank $R_\ell$, which we denote by $[\,\cdot\,]_{R_\ell}$. Hence
\begin{align*}
    U^{\ell,1}\left(U^{\ell,2}\right)^T=G_\ell^{-1/2}\left[G_\ell^{1/2}\,c^\ell\,G_\ell^{1/2}\right]_{R_\ell}G_\ell^{-1/2}
\end{align*}
For $n\geq 4$ the fit is not explicit, and we compute it by alternating least squares followed by Gauss--Newton iterations.

For $G_\ell$ we use a model of an atom below a flat surface. Let the pivot be at the origin, at the depth $d$ below the surface of the half-space $z<d$, in which the other atoms have unit weight and form a Poisson point process of density $\bar{\rho}$. With $\varphi=\left(\varphi_{\beta\ell 0}\right)_\beta$, the vector $A=\sum_i\varphi(\br_i)$ of these atoms has, by Campbell's theorem, the mean and the covariance
\begin{align*}
    \mathbb{E}[A]=\bar{\rho}\,v^{(\ell)}(d), \hspace{0.6cm} \operatorname{Cov}[A]=\bar{\rho}\int_{z<d}\varphi(\bu)\,\varphi(\bu)^T\,d\bu\preceq\bar{\rho}\,I, \hspace{0.6cm} v^{(\ell)}(d)=\int_{z<d}\varphi(\bu)\,d\bu
\end{align*}
where the bound holds because the basis functions are orthonormal. Hence
\begin{align*}
    \frac{1}{\bar{\rho}}\,\mathbb{E}\left[AA^T\right]=\frac{1}{\bar{\rho}}\left(\operatorname{Cov}[A]+\mathbb{E}[A]\,\mathbb{E}[A]^T\right)\preceq I+\bar{\rho}\,v^{(\ell)}(d)\,v^{(\ell)}(d)^T
\end{align*}
We average the right-hand side over the depths $\eta d=0,0.25,\dots,10$, written $\langle\,\cdot\,\rangle_d$. A pivot of unit weight adds the vector $\varphi(\mathbf{0})$ to $A$, which vanishes for $\ell>0$, and for it we add a third term,
\begin{equation}
    \label{eq:metric}
    G_\ell=I+\bar{\rho}\,\Big\langle v^{(\ell)}(d)\,v^{(\ell)}(d)^T\Big\rangle_d+\frac{\delta_{\ell 0}}{\bar{\rho}}\,\varphi(\mathbf{0})\,\varphi(\mathbf{0})^T
\end{equation}
For $\ell>0$ the mean vanishes in the bulk, $d\to\infty$, but not below a surface. We use the density $\bar{\rho}=\eta^3$, for which $G_\ell$ does not depend on $\eta$. Nothing in $G_\ell$ is fitted.

\section{A plea for existence: Numerical results}
\label{sec:results}
We evaluate the energy of Section \ref{sec:projection} on two periodic systems and compare it with pseudo-MBD, first in accuracy and then in cost. In this section, no short-range model is deployed, and the relative contributions of each body-order are not fitted or re-weighted.

\subsection{The spectre considerations}
\label{subsec:two_energies}
Taking all atoms to have the same frequency $\omega_0$,
\begin{align*}
    \alpha_j(\ii\omega)=\frac{\alpha_j\,\omega_0^2}{\omega_0^2+\omega^2}
\end{align*}
The energy $E_n$ is homogeneous of degree $n$ in the weights, so the integral over $\omega$ in Eq. \eqref{eq:mbd_sum_rings} is explicit,
\begin{equation}
    \label{eq:ring_terms}
    E=\sum_{n\geq 2}E^{(n)}, \hspace{0.6cm} E^{(n)}=-\frac{\omega_0\,\kappa_n}{2\pi n}\,E_n[\psi_n], \hspace{0.6cm} \kappa_n=\int_0^\infty\frac{dx}{(1+x^2)^n}=\frac{\sqrt{\pi}\,\Gamma\left(n-\frac12\right)}{2\,\Gamma(n)}
\end{equation}
with the static weights $w_i=\alpha_i$. The kernel $\psi_2(\bu)=\Tr\left[T_\eta(\bu)^2\right]$ has one variable, and Eq. \eqref{eq:n_body_energy_recip} evaluates it without a decomposition,
\begin{align*}
    E_2[\psi_2]=\frac{1}{\Omega}\sum_{\bk\in\Lambda^*}\hat{\psi_2}(\bk)\,|S(\bk)|^2
\end{align*}
For $n=3$ and $n=4$ we use Eq. \eqref{eq:compressed_energy} with the basis of the first row of Table \ref{tab:radial}, for which $\Nrad=16$, with $\lmax$ from $4$ to $8$ and with the ranks $R_\sigma=16$. For $n=3$ this is the full rank, and for $n=4$ the channel with the degrees $(0,0,0)$ has the rank $32$. The sums over $\Lambda^*$, in $E_2$ and in the $A_\nu$ of Eq. \eqref{eq:energy_coefficients}, are computed on meshes with fast Fourier transforms, as in the smooth particle-mesh Ewald method \cite{spme}. There is one mesh per width of the ladder, of spacing $\max\{\smin/3,\,s/c\}$ for the width $s$, with $c=5,4,4,3,3$ for $\lmax=4,\dots,8$. Forces are the gradient of this energy, and all numbers are computed in double precision.

For the reference, let $\calT(\mathbf{q})$ be the $3N\times 3N$ matrix with the blocks $\sum_{\bL\in\Lambda}T_\eta(\br_i-\br_j+\bL)\,e^{-\ii\mathbf{q}\cdot\bL}$, and $\mu_p(\mathbf{q})$ the eigenvalues of $\cA^{1/2}\calT(\mathbf{q})\cA^{1/2}$ at the static polarizabilities. Pseudo-MBD evaluates Eq. \eqref{eq:mbd_sum} through these eigenvalues,
\begin{equation}
    \label{eq:pseudo_mbd}
    E_{\mathrm{ref}}=\frac{\omega_0}{2}\,\Big\langle\sum_{p=1}^{3N}\left(\sqrt{1-\mu_p(\mathbf{q})}-1\right)\Big\rangle_{\mathbf{q}}, \hspace{0.6cm} E^{(n)}_{\mathrm{ref}}=-\frac{\omega_0\,\kappa_n}{2\pi n}\,\Big\langle\sum_{p=1}^{3N}\mu_p(\mathbf{q})^n\Big\rangle_{\mathbf{q}}
\end{equation}
where $\langle\,\cdot\,\rangle_{\mathbf{q}}$ is the average over the Brillouin zone, which we replace by a uniform grid shifted away from $\mathbf{q}=\mathbf{0}$. By Lemma \ref{lem:cycles_from_stars}, the $E^{(n)}_{\mathrm{ref}}$ are the terms of Eq. \eqref{eq:ring_terms} without approximation. The \textit{spectral interval} is the smallest interval that contains all $\mu_p(\mathbf{q})$ of the grid. The energy $E_{\mathrm{ref}}$ exists if it lies below $1$, and the series $\sum_nE^{(n)}_{\mathrm{ref}}$ converges to $E_{\mathrm{ref}}$ if it lies in $(-1,1)$, and diverges if it extends beyond $[-1,1]$.

We use $1/\eta=2.5$ \angstrom, $\omega_0=0.43$ Ha, and the polarizabilities $4.5$, $5.3$ and $8.6$ bohr$^3$ for H, O and C.

\subsection{Accuracy}
\label{subsec:accuracy}
\begin{figure}[h]
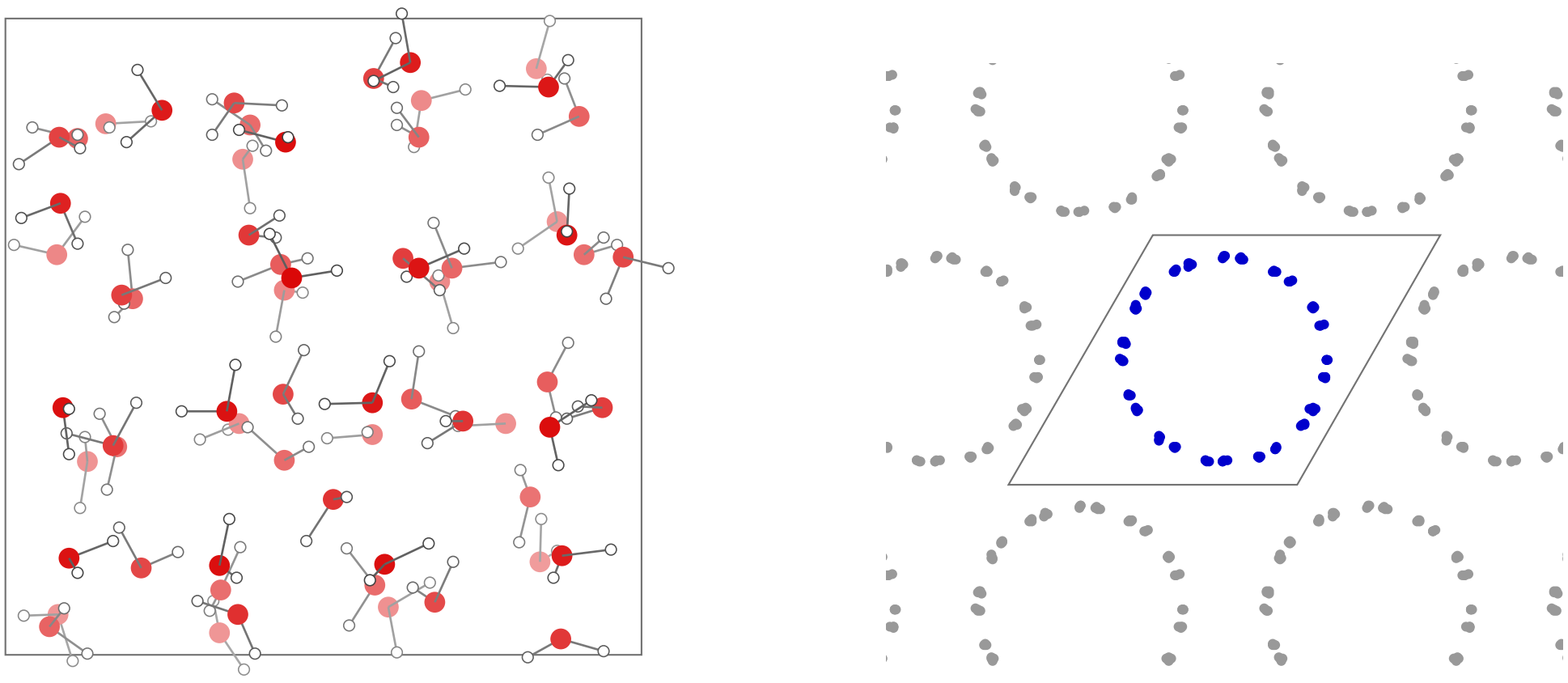

\centering

\caption{The two cells, seen along one cell vector. (a) Water: oxygen atoms filled, hydrogen atoms open, darker atoms nearer to the viewer; the square is the cell. (b) The bundle seen along the tube axis, with the atoms of one cell in blue, their periodic images in grey and the cell outlined. Each dot is a column of four atoms.}
\label{fig:systems}
\end{figure}

The first system is liquid water: $64$ rigid TIP3P molecules \cite{tip3p} in a cube of edge $12.42$ \angstrom, the last frame of $1$ ps of Langevin dynamics at $300$ K, with $N=192$. The second is a hexagonal bundle of armchair $(6,6)$ carbon nanotubes: one tube and four of its periods per cell, the walls of neighbouring tubes $3.35$ \angstrom\ apart, every coordinate displaced by a normal random number of standard deviation $0.05$ \angstrom, with $N=96$. Figure \ref{fig:systems} shows both cells. Their spectral intervals are
\begin{align*}
    [-0.60,\,0.30] \hspace{0.3cm} \text{(water)}, \hspace{1.2cm} [-0.96,\,0.51] \hspace{0.3cm} \text{(bundle)}
\end{align*}
With $\bar{\rho}=N/\Omega$ and the mean polarizability $\bar{\alpha}$, the ends are near the eigenvalues of $\bar{\rho}\,\bar{\alpha}\,\hat{T_\eta}(\bk)$ at $\bk\to\mathbf{0}$,
\begin{align*}
    -\frac{8\pi}{3}\,\bar{\rho}\,\bar{\alpha} \hspace{0.6cm} \text{and} \hspace{0.6cm} \frac{4\pi}{3}\,\bar{\rho}\,\bar{\alpha}
\end{align*}
which are $-0.59$ and $0.30$ for water, and $-0.91$ and $0.46$ for the bundle. A dense and polarizable system is therefore close to the limit of convergence of the series, and the bundle is the hard case.

We split the error of the energy into the truncation of the series and the error of everything else,
\begin{equation}
    \label{eq:error_split}
    E-E_{\mathrm{ref}}=T+D, \hspace{0.6cm} T=\sum_{n=2}^{4}E^{(n)}_{\mathrm{ref}}-E_{\mathrm{ref}}, \hspace{0.6cm} D=\sum_{n=2}^{4}D_n, \hspace{0.6cm} D_n=E^{(n)}-E^{(n)}_{\mathrm{ref}}
\end{equation}
The truncation $T$ is a property of the series, the same for any method that stops at $n=4$. The \textit{decomposition error} $D$ holds the approximations of Sections \ref{approximation} and \ref{sec:projection}, and the error of the meshes. For the forces, $\Delta F$, $\Delta F_T$ and $\Delta F_D$ are the root mean squares over all components of the gradients of $E-E_{\mathrm{ref}}$, of $T$ and of $D$, relative to the root mean square of the reference forces.

The reference is computed on a grid of $16\times16\times16$ points. From $12$ to $16$ points per direction its energy changes by $3.6\times10^{-7}$ percent for water and by $3.5\times10^{-4}$ percent for the bundle. Per atom,
\begin{align*}
    \text{water:}& & E_{\mathrm{ref}}&=-14.78, & E^{(2)}_{\mathrm{ref}}&=-15.65, & E^{(3)}_{\mathrm{ref}}&=1.27, & E^{(4)}_{\mathrm{ref}}&=-0.48 \hspace{0.3cm} \text{meV}\\
    \text{bundle:}& & E_{\mathrm{ref}}&=-39.48, & E^{(2)}_{\mathrm{ref}}&=-41.61, & E^{(3)}_{\mathrm{ref}}&=4.87, & E^{(4)}_{\mathrm{ref}}&=-3.51 \hspace{0.3cm} \text{meV}
\end{align*}
and the root mean square of the reference forces is $0.46$ and $2.5$ meV/\angstrom. Table \ref{tab:errors} lists the errors.
\begin{table}[h]
\centering
\small
\renewcommand{\arraystretch}{1.12}
\begin{tabular}{@{}lccccccc@{}}
\toprule
$\lmax$ & $D_2$ & $D_3$ & $D_4$ & $D$ & $E-E_{\mathrm{ref}}$ & $\Delta F_D$ & $\Delta F$\\
\midrule
\multicolumn{8}{@{}l}{water, $T=-0.577$, $\Delta F_T=1.3$}\\
$4$ & $-1.3\times10^{-7}$ & $-0.00062$ & $0.0076$ & $0.0070$ & $-0.570$ & $0.56$ & $1.3$\\
$5$ & $-1.3\times10^{-7}$ & $0.00092$ & $-0.00061$ & $0.00031$ & $-0.577$ & $0.62$ & $1.5$\\
$6$ & $-1.3\times10^{-7}$ & $0.0023$ & $-0.0036$ & $-0.0013$ & $-0.578$ & $0.51$ & $1.5$\\
$7$ & $-1.3\times10^{-7}$ & $0.0027$ & $-0.0041$ & $-0.0014$ & $-0.578$ & $0.34$ & $1.4$\\
$8$ & $-1.3\times10^{-7}$ & $0.0025$ & $-0.0039$ & $-0.0014$ & $-0.578$ & $0.20$ & $1.4$\\
\midrule
\multicolumn{8}{@{}l}{bundle, $T=-1.97$, $\Delta F_T=2.1$}\\
$4$ & $-0.00028$ & $-0.014$ & $0.065$ & $0.051$ & $-1.92$ & $0.61$ & $1.8$\\
$5$ & $-0.00028$ & $-0.021$ & $0.023$ & $0.0017$ & $-1.97$ & $0.49$ & $1.8$\\
$6$ & $-0.00028$ & $-0.016$ & $0.0060$ & $-0.010$ & $-1.98$ & $0.46$ & $1.7$\\
$7$ & $-0.00028$ & $-0.011$ & $-0.00047$ & $-0.011$ & $-1.98$ & $0.31$ & $1.8$\\
$8$ & $-0.00028$ & $-0.0046$ & $-0.00035$ & $-0.0052$ & $-1.98$ & $0.12$ & $2.0$\\
\bottomrule
\end{tabular}
\caption{Errors against pseudo-MBD (diagonalization) for the series truncated at $n=4$, in percent: energies relative to $|E_{\mathrm{ref}}|$, forces relative to the root mean square of the reference forces. The notation is that of Eq. \eqref{eq:error_split}. The pair term $D_2$ is exact up to its mesh and does not depend on $\lmax$.}
\label{tab:errors}
\end{table}

The error of the energy is almost entirely the truncation: $T$ is $-0.58$ percent for water and $-2.0$ percent for the bundle, whose spectrum reaches $-0.96$. The decomposition adds $0.007$ percent for water and $0.05$ percent for the bundle at $\lmax=4$, and $-0.0014$ and $-0.005$ percent at $\lmax=8$. In most rows $D_3$ and $D_4$ differ in sign and partly cancel. The small $D$ of the rows $\lmax=5$ is such a cancellation, and not a smaller error of either order. For water, $D_3$ and $D_4$ stay near $0.0025$ and $-0.004$ percent from $\lmax=6$ on.

The forces show the angular cutoff more clearly. Their decomposition error $\Delta F_D$ falls from $0.56$ to $0.20$ percent for water and from $0.61$ to $0.12$ percent for the bundle. The total error $\Delta F$ stays between $1.3$ and $2.0$ percent, at the level of the truncation $\Delta F_T$.

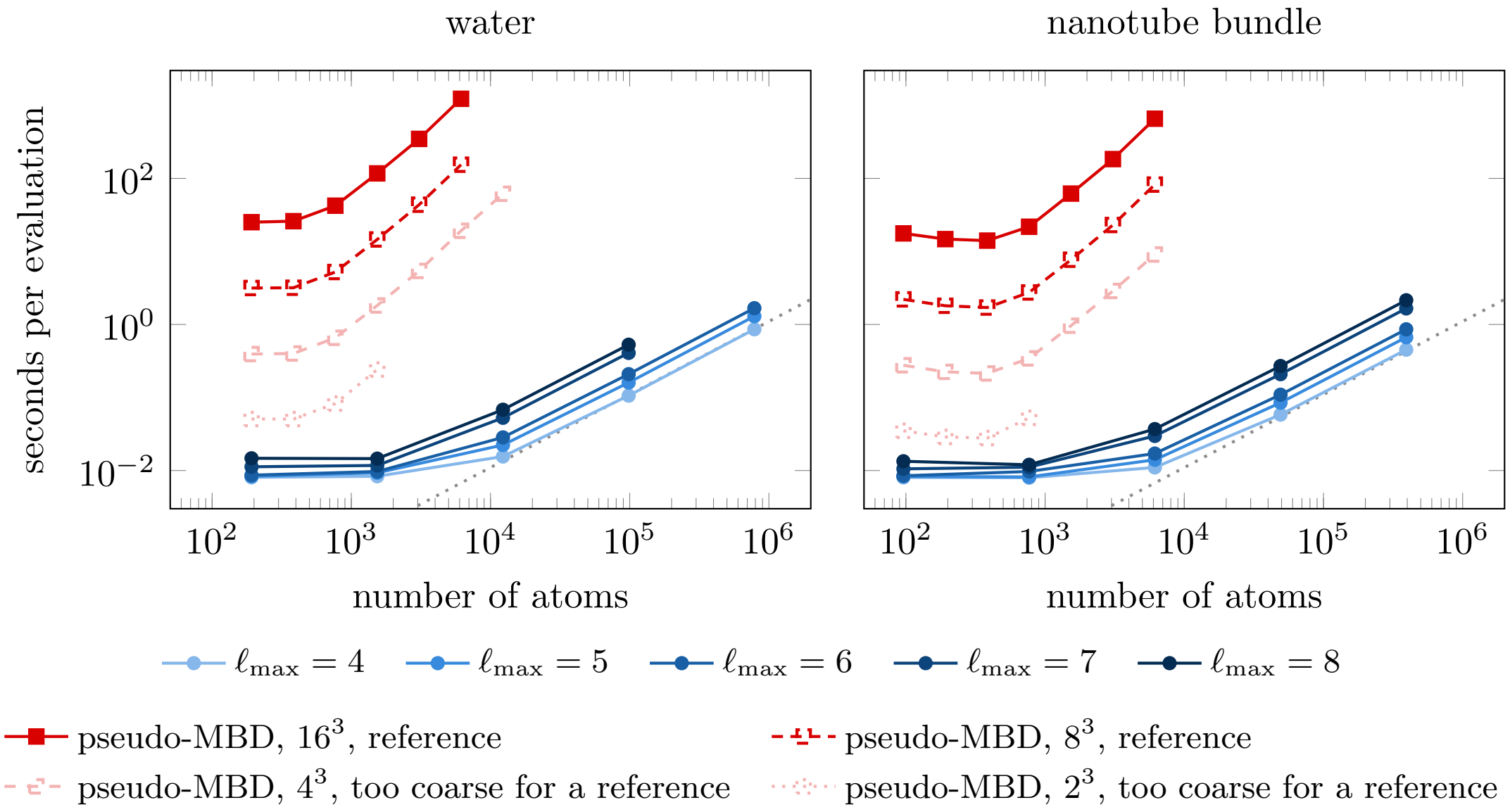
\begin{figure}[!tp]
\centering
\begin{tikzpicture}
\begin{groupplot}[
    group style={group size=2 by 1, horizontal sep=0.5cm, yticklabels at=edge left},
    width=7.6cm, height=5.7cm,
    xmode=log, ymode=log,
    xmin=50, xmax=2000000, ymin=0.003, ymax=3000,
    xlabel={number of atoms},
    tick label style={font=\small}, label style={font=\small}, title style={font=\small},
    legend style={font=\footnotesize, draw=none, fill=none, /tikz/every even column/.append style={column sep=0.3cm}},
    every axis plot/.append style={line width=0.8pt, mark size=1.5pt}]
\nextgroupplot[title={water}, ylabel={seconds per evaluation}, legend columns=2, legend to name=mbdlegend, legend cell align=left]
\addplot[black!45, dotted, forget plot, domain=3000:2000000, samples=2] {1.1e-6*x};
\addplot[forget plot, color={rgb,255:red,133;green,183;blue,235}, mark=*] coordinates {(192,0.008071) (1536,0.008346) (12288,0.01555) (98304,0.106) (786432,0.8588)}; 
\addplot[forget plot, color={rgb,255:red,55;green,138;blue,221}, mark=*] coordinates {(192,0.008339) (1536,0.009305) (12288,0.02237) (98304,0.1601) (786432,1.295)}; 
\addplot[forget plot, color={rgb,255:red,24;green,95;blue,165}, mark=*] coordinates {(192,0.008639) (1536,0.009704) (12288,0.02843) (98304,0.2088) (786432,1.672)}; 
\addplot[forget plot, color={rgb,255:red,12;green,68;blue,124}, mark=*] coordinates {(192,0.01125) (1536,0.01174) (12288,0.0527) (98304,0.4074)}; 
\addplot[forget plot, color={rgb,255:red,4;green,44;blue,83}, mark=*] coordinates {(192,0.01471) (1536,0.01456) (12288,0.06803) (98304,0.5287)}; 
\addplot[red!85!black, mark=square*, mark size=1.8pt] coordinates {(192,25.14) (384,25.95) (768,42.3) (1536,117.1) (3072,347.4) (6144,1230)};
\addlegendentry{pseudo-MBD, $16^3$, reference}
\addplot[red!85!black, mark=square, mark size=1.8pt, densely dashed] coordinates {(192,3.154) (384,3.182) (768,5.227) (1536,14.59) (3072,43.65) (6144,154)}; 
\addlegendentry{pseudo-MBD, $8^3$, reference}
\addplot[red!85!black!30, mark=square, mark size=1.8pt, dashed] coordinates {(192,0.3932) (384,0.4004) (768,0.6567) (1536,1.819) (3072,5.408) (6144,19.18) (12288,61.6)}; 
\addlegendentry{pseudo-MBD, $4^3$, too coarse for a reference}
\addplot[red!85!black!30, mark=square, mark size=1.8pt, dotted] coordinates {(192,0.0507) (384,0.05064) (768,0.08255) (1536,0.2413)}; 
\addlegendentry{pseudo-MBD, $2^3$, too coarse for a reference}
\nextgroupplot[title={nanotube bundle}, legend columns=-1, legend to name=timinglegend]
\addplot[black!45, dotted, forget plot, domain=3000:2000000, samples=2] {1.1e-6*x};
\addplot[color={rgb,255:red,133;green,183;blue,235}, mark=*] coordinates {(96,0.008044) (768,0.007966) (6144,0.01102) (49152,0.05827) (393216,0.4511)}; 
\addlegendentry{$\lmax=4$}
\addplot[color={rgb,255:red,55;green,138;blue,221}, mark=*] coordinates {(96,0.00831) (768,0.008179) (6144,0.01403) (49152,0.08487) (393216,0.6679)}; 
\addlegendentry{$\lmax=5$}
\addplot[color={rgb,255:red,24;green,95;blue,165}, mark=*] coordinates {(96,0.008474) (768,0.009703) (6144,0.01708) (49152,0.1092) (393216,0.8589)}; 
\addlegendentry{$\lmax=6$}
\addplot[color={rgb,255:red,12;green,68;blue,124}, mark=*] coordinates {(96,0.01054) (768,0.01111) (6144,0.02975) (49152,0.2085) (393216,1.657)}; 
\addlegendentry{$\lmax=7$}
\addplot[color={rgb,255:red,4;green,44;blue,83}, mark=*] coordinates {(96,0.01339) (768,0.01199) (6144,0.03695) (49152,0.2697) (393216,2.146)}; 
\addlegendentry{$\lmax=8$}
\addplot[forget plot, red!85!black, mark=square*, mark size=1.8pt] coordinates {(96,17.65) (192,14.75) (384,14.06) (768,21.78) (1536,61.93) (3072,183.8) (6144,656.4)};
\addplot[forget plot, red!85!black, mark=square, mark size=1.8pt, densely dashed] coordinates {(96,2.206) (192,1.803) (384,1.705) (768,2.744) (1536,7.698) (3072,23.02) (6144,82.27)}; 
\addplot[forget plot, red!85!black!30, mark=square, mark size=1.8pt, dashed] coordinates {(96,0.2761) (192,0.2244) (384,0.2135) (768,0.3432) (1536,0.9615) (3072,2.876) (6144,9.079)}; 
\addplot[forget plot, red!85!black!30, mark=square, mark size=1.8pt, dotted] coordinates {(96,0.03502) (192,0.02884) (384,0.02785) (768,0.05263)}; 
\end{groupplot}
\end{tikzpicture}

\smallskip
\ref{timinglegend}

\vspace{2pt}
\ref{mbdlegend}
\caption{Time of one evaluation of the energy and the forces on one NVIDIA H100 GPU against the number of atoms, for supercells of the water cell (left) and of the nanotube bundle (right). Blue: the series truncated at $n=4$ for $\lmax=4,\dots,8$, the minimum of three calls after one warm-up call. Red: pseudo-MBD (diagonalization), one call, on the grids of $16$ points per direction (solid) and $8$ points (densely dashed) for the unit cell, and of the same density of points for the supercells; only these two are references. Pale red: pseudo-MBD on $4$ points (dashed) and $2$ points (dotted), for their cost only: their force errors, up to $0.32$ and $2.3$ percent (Table \ref{tab:kgrids}), are as large as the errors of the series in Table \ref{tab:errors}. Dotted grey: $1.1$ $\mu$s per atom. For water with $786\,432$ atoms, $\lmax=7$ and $8$ exceed the memory of the device.}
\label{fig:timing}
\end{figure}

The grid of the reference matters for the comparison of the cost. Table \ref{tab:kgrids} lists the times and the errors of pseudo-MBD on coarser grids. A grid can serve as a reference only if its own error is well below the errors of Table \ref{tab:errors}, and the forces decide this. On $4$ points per direction the force error of the bundle is $0.32$ percent, as large as the decomposition errors $\Delta F_D$ that the reference is to measure, and on $2$ points it is $1.2$ and $2.3$ percent. The grid of $8$ points, with $0.0013$ and $0.039$ percent, is the coarsest that qualifies. We therefore compare with pseudo-MBD on $16$ and on $8$ points only, and show the coarser grids in Figure \ref{fig:timing} for their cost alone.

\begin{table}[!tp]
\centering
\small
\renewcommand{\arraystretch}{0.95}
\begin{tabular}{@{}cccccc@{}}
\toprule
grid & $k$-points & time (s) & energy (percent) & energy (meV/atom) & forces (percent)\\
\midrule
\multicolumn{6}{@{}l}{water}\\
$1$ & $1$ & $0.0150$ & $0.070$ & $0.010$ & $28$\\
$2$ & $4$ & $0.0507$ & $0.0043$ & $0.00064$ & $1.2$\\
$4$ & $32$ & $0.393$ & $0.00012$ & $1.8\times10^{-5}$ & $0.042$\\
$8$ & $256$ & $3.15$ & $3.5\times10^{-6}$ & $5.2\times10^{-7}$ & $0.0013$\\
$12$ & $864$ & $10.6$ & $3.6\times10^{-7}$ & $5.3\times10^{-8}$ & $0.00013$\\
$16$ & $2048$ & $25.1$ & -- & -- & --\\
\midrule
\multicolumn{6}{@{}l}{bundle}\\
$1$ & $1$ & $0.00787$ & $3.7$ & $1.4$ & $44$\\
$2$ & $4$ & $0.0350$ & $0.24$ & $0.095$ & $2.3$\\
$4$ & $32$ & $0.276$ & $0.019$ & $0.0074$ & $0.32$\\
$8$ & $256$ & $2.21$ & $0.0018$ & $0.00072$ & $0.039$\\
$12$ & $864$ & $7.45$ & $0.00035$ & $0.00014$ & $0.0078$\\
$16$ & $2048$ & $17.6$ & -- & -- & --\\
\bottomrule
\end{tabular}
\caption{Pseudo-MBD of the two cells on coarser grids, against the grid of $16$ points per direction. Grid: the number of points per direction. $k$-points: after time reversal. Time: one evaluation of the energy and the forces. Errors: of the energy, relative to $|E_{\mathrm{ref}}|$ and per atom, and of the forces, relative to the root mean square of the reference forces. The supercells have the same errors at the same density of points. Only the grids of at least $8$ points have force errors well below those of Table \ref{tab:errors}.}
\label{tab:kgrids}
\end{table}

\subsection{Cost}
\label{subsec:cost}
We repeat each cell $m$ times in every direction, $m=1,2,4,8,16$, up to $786\,432$ atoms for water and $393\,216$ atoms for the bundle. The supercells are exact copies, so this tests the cost and the consistency of the implementation, and not new configurations: the errors of Table \ref{tab:errors} are the same at every size, to all digits shown. Pseudo-MBD treats a supercell as a general cell of $m^3N$ atoms, on the grid of $16/m$ points per direction, which has the same density of points. For pseudo-MBD, Figure \ref{fig:timing} also includes supercells with $2$, $4$, $16$ and $32$ copies of the cell, which are not repeated equally in every direction, on grids of the same density of points. It runs for $m\leq 2$, and for the bundle also for $m=4$, with a peak of $37$ GiB. For water with $m=4$ it would take about $150$ GiB, and the device has $79$ GiB; with a single point, which is the density of the grid of $4$ points per direction, it runs with $61$ GiB.

Figure \ref{fig:timing} shows the time of one evaluation. For the two cells it is $8$ to $15$ ms. Beyond $10^4$ atoms it is proportional to the number of atoms. At the largest size that fits on the device, for $\lmax=4,\dots,8$,
\begin{align*}
    \text{water:}& & &1.1, & &1.6, & &2.1, & &4.1, & &5.4 \hspace{0.3cm} \mu\text{s per atom}\\
    \text{bundle:}& & &1.1, & &1.7, & &2.2, & &4.2, & &5.5 \hspace{0.3cm} \mu\text{s per atom}
\end{align*}
Pseudo-MBD takes $25$ s for the water cell and $117$ s for its supercell of $1\,536$ atoms, and $18$ s and $22$ s for the bundle with $96$ and $768$ atoms, which is $1\,300$ to $14\,000$ times the time of the series. For the bundle with $6\,144$ atoms it takes $656$ s, which is $18\,000$ to $60\,000$ times. The factor depends on the grid of the reference: on $8\times8\times8$ points the two cells take $3.2$ s and $2.2$ s, a factor of $200$ to $400$, and their energy differs from that of the finer grid by $3.5\times10^{-6}$ percent for water and by $1.8\times10^{-3}$ percent for the bundle.

At these sizes the memory is proportional to the number of atoms as well. At the largest size the series takes $30$ to $51$ GiB for water with $\lmax\leq 6$, and $20$ to $43$ GiB for the bundle with $\lmax\leq 8$.

\FloatBarrier
\section{Dualectic: Phosphorus simulations}
\label{sec:dualectic_ace}
In this section the long-range energy becomes part of an MLIP. We add it to a short-range ACE, train the two together on the phosphorus data of Deringer, Caro and Cs\'anyi \cite{deringer2020}, and run molecular dynamics with the result. We compare four models that differ in the long-range part: none, and the ring terms up to the order $n_{\max}=2$, $3$ and $4$.

\subsection{Model architecture}
\label{subsec:architecture}
The energy of the model is a sum of site energies and of weighted ring terms,
\begin{equation}
    \label{eq:model_energy}
    \boxed{E=\sum_{j=1}^{N}\varepsilon_j+\sum_{n=2}^{n_{\max}}c_n\,E^{(n)}}
\end{equation}
Here $E^{(n)}$ is the term of Eq. \eqref{eq:ring_terms} with the weights $w_j=\alpha_j$. The parts of the model and its training are as follows.
\begin{enumerate}[label=(\alph*)]
    \item \textit{Short-range part.} A one-layer ACE \cite{Drautz2019-ace, Dusson2022-ace} with the cutoff $\rcut=5.5$ \angstrom\ and the angular cutoff $\lmax^{\mathrm{SR}}=3$ gives the site energies $\varepsilon_j$ and the polarizabilities $\alpha_j$. Its atomic base is the counterpart of the $A_\nu$ of Eq. \eqref{eq:energy_coefficients},
    \begin{align*}
        A^{\mathrm{SR}}_{k\ell\mu}(\br_j)=\sum_{a\,:\,0<|\mathbf{d}_a|<\rcut}R_{k\ell}(|\mathbf{d}_a|)\,Y_\ell^\mu(\hat{\mathbf{d}}_a), \hspace{0.6cm} \mathbf{d}_a=\br_a-\br_j, \hspace{0.6cm} 1\leq k\leq 16, \hspace{0.3cm} \ell\leq\lmax^{\mathrm{SR}}
    \end{align*}
    where $a$ runs over the atoms of the crystal. The radial functions $R_{k\ell}$ are learned combinations of the functions $\sin(n\pi r/\rcut)/r$, $n=1,\dots,8$, times a polynomial that vanishes smoothly at $\rcut$ \cite{dimenet}. From the base we form invariants of the correlation orders one to four: the entries with $\ell=0$, and the contractions of Eq. \eqref{eq:compressed_energy} with two, three and four factors, one for every channel $\sigma$ and every $r\leq 16$, with learned factors $U^{\sigma,m}$ as in the tensor-reduced ACE \cite{Darby2023-trace}. Two linear functions of the invariants give $\varepsilon_j$ and $\ln\alpha_j$, so the polarizability of an atom is positive and depends on its neighbours within the cutoff.
    \item \textit{Long-range part.} The ring terms are evaluated as in Section \ref{subsec:two_energies}, with the angular cutoff $\lmax^{\mathrm{LR}}=5$. Forces and stresses are derivatives of $E$, and include the dependence of the ring terms on the positions through the $\alpha_j$. Besides the parameters of the ACE, the model learns $\eta$, $\omega_0$ and the order weights $c_n$.
    \item \textit{Order weights.} For $c_n=1$ the second sum of Eq. \eqref{eq:model_energy} is the truncated series of Section \ref{sec:results}. The weights are there because of the limit of convergence of Section \ref{subsec:two_energies}. For an atom of black phosphorus, the short-range screening of MBD@rsSCS \cite{mbd_theory2} gives a polarizability of about $21$ bohr$^3$, and with this value the spectral interval of black phosphorus is about $[-1.4,\,0.7]$. The series diverges, and its first terms do not approximate pseudo-MBD: with $c_n=1$ the terms up to $n=4$ are wrong by up to $22$ percent on a set of $186$ interaction energies, forces and strain derivatives of $179$ phosphorus structures: crystals, sheets, ribbons, molecules and liquids. We therefore fit the first terms instead of summing the series. Least squares on this set leaves largest errors of $25$, $12$ and $2.4$ percent for $n_{\max}=2$, $3$ and $4$. Training starts from the fitted weights and keeps every $c_n$ within $10$ percent of them.
    \item \textit{Training.} The data \cite{deringer2020} are $4\,798$ cells with energies and forces from PBE with MBD, all but $35$ small clusters also with stresses. We hold out $5$ percent of them for validation, and test on a separate set of $1\,601$ cells. The loss is a weighted sum of the mean squared errors of the energies per atom, of the force components and of the stress components, with the weights $1000$, $100$ and $10$ in units of eV and \angstrom. The frames are weighted by group, following the regularisation of the fit of \cite{deringer2020}, and in proportion to their number of atoms. The loss is minimised with Adam \cite{adam}. First the ACE is trained alone, for about $190$ epochs, the first $150$ of them with the weights $1$, $100$ and $1$. The four models continue from it for $30$ epochs each: the ACE alone, which we call the \textit{short-range model}, and the models with $n_{\max}=2$, $3$ and $4$. The latter are three separately trained models, and not truncations of one.
\end{enumerate}
\begin{table}[!ht]
\centering
\small
\renewcommand{\arraystretch}{1.12}
\begin{tabular}{@{}lcccccc@{}}
\toprule
 & $c_2$ & $c_3$ & $c_4$ & $\omega_0$ (Ha) & $1/\eta$ (\angstrom) & $\alpha_j$ (bohr$^3$)\\
\midrule
start & & & & $0.43$ & $2.5$ & $21$\\
$n_{\max}=2$ & $0.844\to0.805$ & & & $0.417$ & $2.60$ & $19.7$\\
$n_{\max}=3$ & $1.031\to0.983$ & $0.605\to0.652$ & & $0.419$ & $2.59$ & $20.0$\\
$n_{\max}=4$ & $1.023\to0.979$ & $1.107\to1.189$ & $0.700\to0.638$ & $0.415$ & $2.61$ & $19.4$\\
\bottomrule
\end{tabular}
\caption{Long-range parameters. Order weights: the fit to pseudo-MBD $\to$ the value after training. $\omega_0$ and $1/\eta$: after training, with the common starting values in the first row. $\alpha_j$: after training, the mean over the crystalline cells among the validation cells and $600$ cells of the training set.}
\label{tab:longrange_parameters}

\bigskip
\begin{tabular}{@{}lcccc@{}}
\toprule
 & short range & $n_{\max}=2$ & $n_{\max}=3$ & $n_{\max}=4$\\
\midrule
\multicolumn{5}{@{}l}{errors on the test set: energy (meV/atom) / forces (meV/\angstrom)}\\
crystals ($239$ cells) & $2.9$ / $27$ & $2.4$ / $28$ & $2.4$ / $28$ & $2.6$ / $28$\\
two-dimensional structures ($309$) & $6.0$ / $51$ & $4.0$ / $51$ & $4.0$ / $51$ & $4.4$ / $51$\\
molecular liquid, $248$ atoms ($22$) & $14.8$ / $100$ & $10.1$ / $100$ & $10.1$ / $100$ & $10.9$ / $101$\\
molecular liquid, $40$ to $120$ atoms ($100$) & $39.8$ / $274$ & $37.2$ / $275$ & $37.5$ / $275$ & $40.7$ / $278$\\
network liquid ($41$) & $25.0$ / $348$ & $31.8$ / $357$ & $31.8$ / $357$ & $31.4$ / $358$\\
all groups ($1\,595$) & $192$ / $328$ & $192$ / $325$ & $192$ / $325$ & $203$ / $326$\\
\bottomrule
\end{tabular}
\caption{The four models on the test set of \cite{deringer2020}. Errors are root mean squares over the cells of a group, whose number is given in parentheses; six cells of the test set also occur in the training data and are left out. The last row also contains the groups not shown: $337$ high-pressure crystals, which do not occur in the training data and have energy errors of about $400$ meV/atom, and $547$ cells from random structure searches.}
\label{tab:fits}
\end{table}

Table \ref{tab:longrange_parameters} lists the long-range parameters. They stay near their starting values, and the learned polarizabilities depend only weakly on the environment: in these crystalline cells, $98$ percent of the values lie within $0.6$ bohr$^3$ of the mean.

Table \ref{tab:fits} lists the errors on the test set. None of these numbers separates the orders. The models with $n_{\max}=2$ and $3$ agree to within $0.3$ meV/atom in every row of the table, and the model with $n_{\max}=4$ is not more accurate than they are.

\subsection{Ribbon box and slot}
\label{subsec:ribbon_slot}
Two simulations do separate the orders. In both, a piece of black phosphorus chooses between neighbours in its own plane and neighbours across the stacking gap. The pieces start farther apart than the cutoff of the ACE, so the long-range energy alone decides the direction.
\begin{enumerate}[label=(\alph*)]
    \item \textit{Ribbon box} (Figure \ref{fig:ribbon_box}). The cell holds one ribbon of a single layer, six cells wide and $160$ periods of its zigzag direction long, that is, $3\,840$ atoms, and is periodic in all three directions. The ribbon thus has images beside it, across a gap of $6.63$ \angstrom\ between the edges, and above it, across a gap of $9.5$ \angstrom\ between the faces. The volume of the cell is fixed and its shape $s=\ln(L_y/L_z)$ moves with the atoms, where $L_y$ and $L_z$ are the lengths of the cell across the ribbon and along the stacking direction. If the gap between the edges closes, the ribbons join into sheets, and if the gap between the faces closes, they pile into stacks. The rigid rotation of the ribbon about its axis is held. A run ends when one of the gaps falls below $5$ \angstrom.
    \item \textit{Slot} (Figure \ref{fig:slot}). The cell is periodic along $x$ and $y$ and has vacuum along $z$. Along $z$ the pair term is evaluated in free space, with its kernel truncated across the vacuum \cite{martyna1999, rozzi2006}, and the terms of orders three and four in a periodic cell with about $95$ \angstrom\ of vacuum. A flake of $94$ atoms lies in one plane with a larger piece of $138$ atoms, the wall. On one side of the flake the wall and its periodic image along $y$ leave a slot, with $6.0$ \angstrom\ between the atoms of the flake and of the wall. On the other side two sheets of $400$ atoms each, which span the cell along $y$, lie above and below the plane, at a gap of $11.28$ \angstrom\ from the flake. The flake starts half in the slot and half between the sheets and slides along $x$: its centre of mass is held in $y$ and $z$, its rigid rotations are held, and the wall and the sheets are fixed. A run ends when the flake has moved by $10$ \angstrom.
\end{enumerate}
\begin{figure}[h]
\centering
\includegraphics[width=\textwidth]{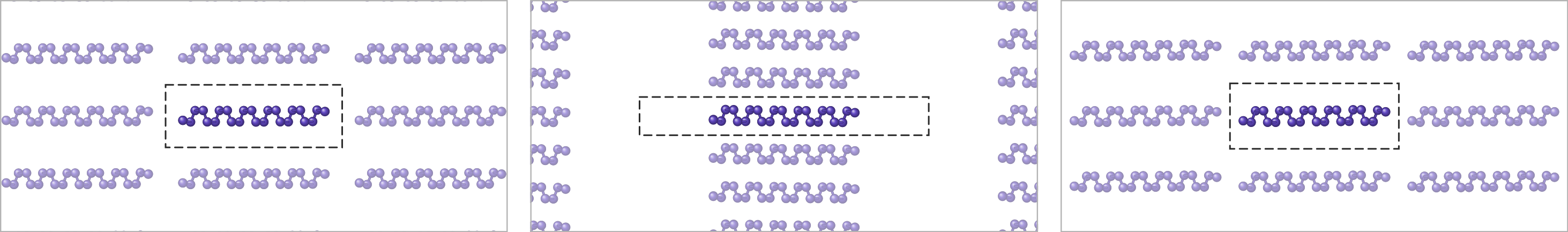}

\smallskip
{\small\makebox[0.3238\textwidth]{start}\hfill\makebox[0.3238\textwidth]{$n_{\max}=2$, after $20$ ps}\hfill\makebox[0.3238\textwidth]{$n_{\max}=3$, after $10$ ps}}
\caption{Ribbon box, seen along the ribbon. Dark: the ribbon; pale: its periodic images; dashed: the cell. With $n_{\max}=2$ the box closes into stacks, with $n_{\max}=3$ into sheets. The runs with $n_{\max}=4$ end like the one on the right.}
\label{fig:ribbon_box}
\end{figure}
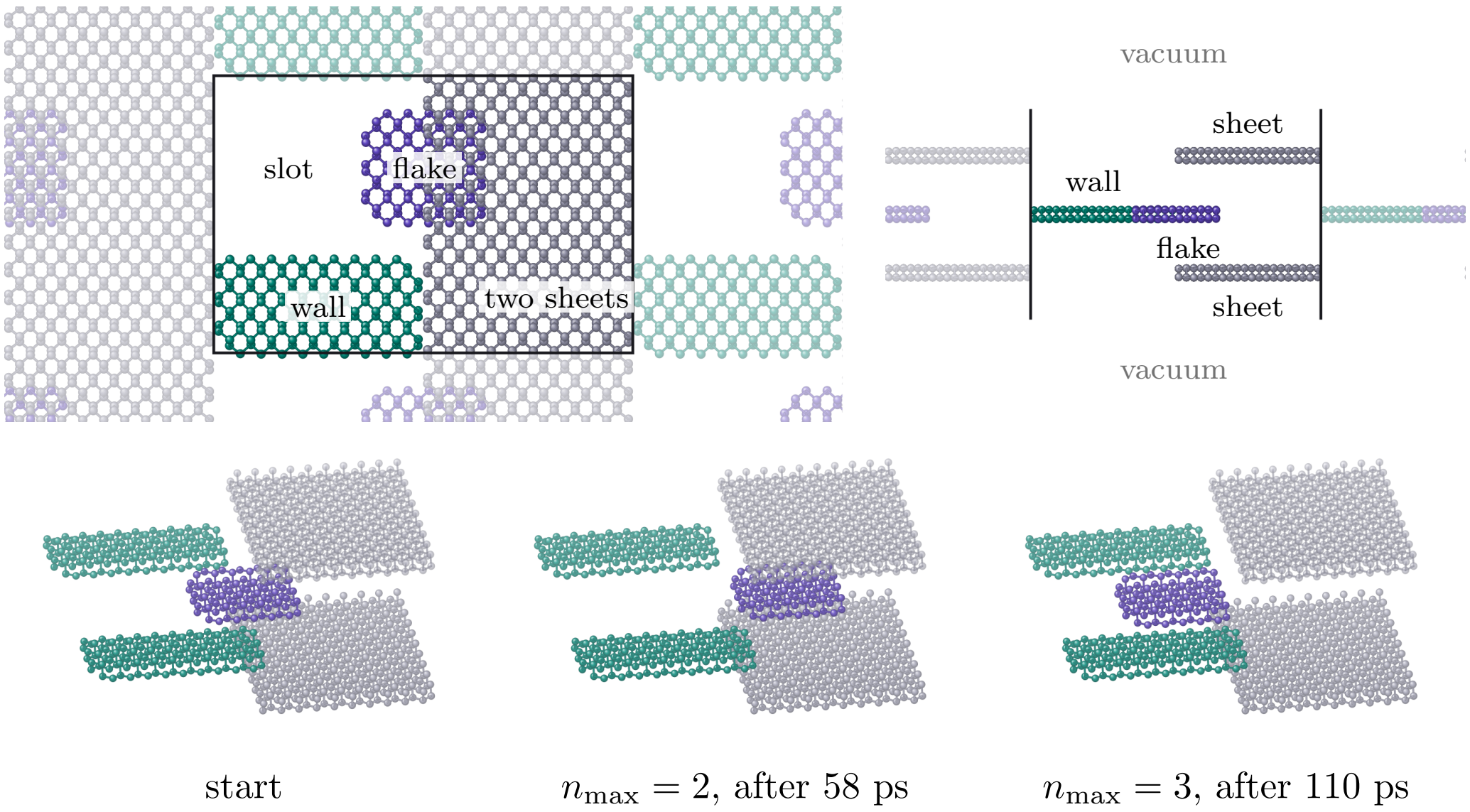
\begin{figure}[h]
\centering
\begin{tikzpicture}
\node[anchor=south west, inner sep=0] (img) at (0,0) {\includegraphics[width=0.85\textwidth]{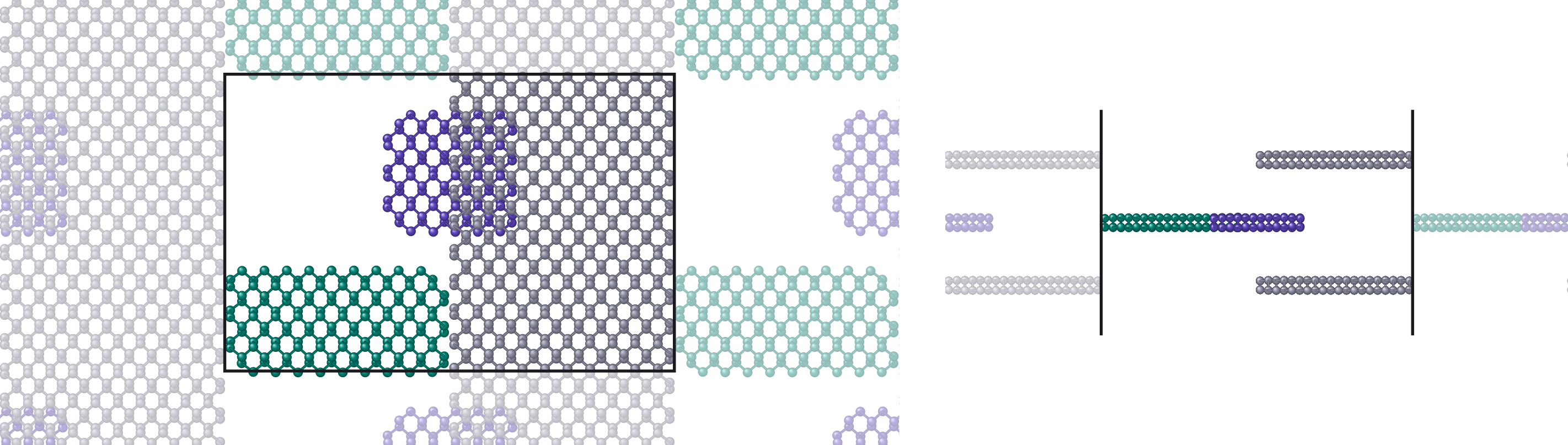}};
\begin{scope}[x={(img.south east)}, y={(img.north west)}, font=\scriptsize, lab/.style={fill=white, fill opacity=0.85, text opacity=1, inner sep=1.3pt}]
\node[lab] at (0.2878,0.6113) {flake};
\node[lab] at (0.2150,0.2780) {wall};
\node[lab] at (0.3780,0.3000) {two sheets};
\node at (0.1950,0.6113) {slot};
\node at (0.7450,0.5800) {wall};
\node at (0.8100,0.4200) {flake};
\node at (0.8511,0.7200) {sheet};
\node at (0.8511,0.2800) {sheet};
\node[black!55] at (0.8000,0.8800) {vacuum};
\node[black!55] at (0.8000,0.1200) {vacuum};
\end{scope}
\end{tikzpicture}

\smallskip
\includegraphics[width=0.85\textwidth]{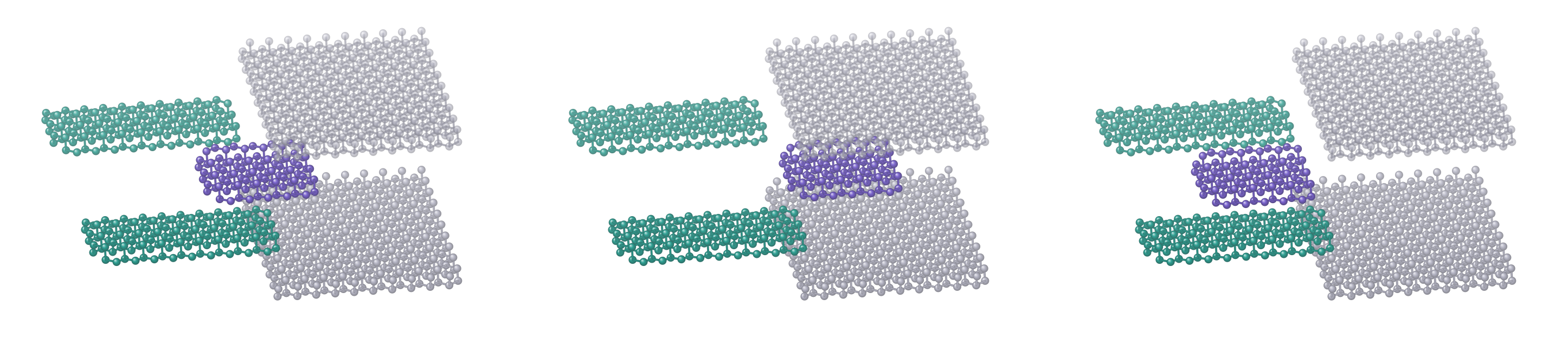}

{\small\makebox[0.85\textwidth]{\makebox[0.2786\textwidth]{start}\hfill\makebox[0.2786\textwidth]{$n_{\max}=2$, after $58$ ps}\hfill\makebox[0.2786\textwidth]{$n_{\max}=3$, after $110$ ps}}}
\caption{Slot. Violet: the flake; green: the wall; grey: the two sheets. Top: the cell, outlined, and its periodic images, pale, seen along $z$ (left) and along $y$ (right); nothing repeats along $z$. Bottom: with $n_{\max}=2$ the flake goes between the sheets, with $n_{\max}=3$ into the slot. The runs with $n_{\max}=4$ end like the one on the right.}
\label{fig:slot}
\end{figure}
\begin{table}[!ht]
\centering
\small
\renewcommand{\arraystretch}{1.12}
\begin{tabular}{@{}lccccc@{}}
\toprule
 & $n_{\max}=2$ & $n_{\max}=3$ & $n_{\max}=4$ & pseudo-MBD & PBE+MBD\\
\midrule
ribbon box: $\mathrm{d}E/\mathrm{d}s$ (meV/period) & $-7.8$ & $+7.0$ & $+11.0$ & $+8.3$ to $+10.8$ & about $+50$\\
slot: force on the flake (meV/\angstrom) & $+0.92$ & $-0.84$ & $-1.16$ & $-1.03$ to $-0.85$ & about $-3$\\
\bottomrule
\end{tabular}
\caption{Directions at the start, for the rigid structures of the model with $n_{\max}=4$: a positive slope closes the ribbon box into sheets, a negative force pulls the flake into the slot. Pseudo-MBD: with the parameters of the three models. PBE+MBD: spin-restricted, $+26$ from PBE and $+23$ to $+25$ from MBD@rsSCS for the ribbon box, $-1.3$ to $-1.0$ and $-2.0$ to $-1.9$ for the slot.}
\label{tab:directions}

\bigskip
\begin{tabular}{@{}lcccccc@{}}
\toprule
 & & & \multicolumn{2}{c}{ribbon box} & \multicolumn{2}{c}{slot}\\
\cmidrule(lr){4-5}\cmidrule(l){6-7}
model & factor & runs & outcome & time (ps) & outcome & time (ps)\\
\midrule
$n_{\max}=2$ & $0.6$ & $5$ & stacks & $28$ ($24$ to $30$) & between the sheets & $77$ ($71$ to $114$)\\
$n_{\max}=2$ & $1$ & $10$ & stacks & $20$ ($18$ to $21$) & between the sheets & $72$ ($58$ to $117$)\\
$n_{\max}=2$ & $1.3$ & $5$ & stacks & $17$ ($16$ to $18$) & between the sheets & $55$ ($52$ to $71$)\\
$n_{\max}=3$ & $1$ & $10$ & sheets & $10$ ($9$ to $14$) & into the slot & $86$ ($56$ to $110$)\\
$n_{\max}=4$ & $1$ & $10$ & sheets & $9$ ($8$ to $11$) & into the slot & $71$ ($50$ to $86$)\\
\bottomrule
\end{tabular}
\caption{Outcomes of the runs; all runs of a row end in the same way. Factor: the number that multiplies the long-range energy. Runs: for each system. Time from the release, after the thermostat, to the end of a run: the median and, in parentheses, the shortest and the longest.}
\label{tab:outcomes}
\end{table}

The structures are relaxed with the model, and the runs are at $10$ K, since the forces that decide are small. A Langevin thermostat acts for the first $8$ ps on the ribbon, with the cell held, and for the first $6$ ps on the slot, with the flake held. Then the cell or the flake is released with a thermal velocity, and the dynamics conserve the energy. The time step is $2$ fs, the arithmetic is in double precision, and all forces are computed at every step.

Each model has ten runs with different random numbers. For $n_{\max}=2$ the long-range energy is the pair term, and no positive factor changes its direction. This model therefore has five more runs with its long-range energy multiplied by $0.6$, and five with $1.3$.

The gaps are chosen so that the models disagree. The model with $n_{\max}=2$ closes the ribbon box into sheets only if the gap between the edges is below $6.46$ \angstrom, and the models with $n_{\max}=3$ and $4$ if it is below $6.75$ and $6.88$ \angstrom. The start at $6.63$ \angstrom\ lies between. Table \ref{tab:directions} lists, for the rigid structures at the start, the slope $\mathrm{d}E/\mathrm{d}s$ of the energy of the ribbon box and the force on the flake. Two references decide which direction is right.
\begin{enumerate}[label=(\roman*)]
    \item Pseudo-MBD with the parameters of each model sums all orders by diagonalization, as in Section \ref{subsec:two_energies}. It closes the box into sheets below $6.8$ \angstrom\ and pulls the flake into the slot.
    \item Spin-restricted PBE \cite{pbe} with MBD@rsSCS \cite{mbd_theory2}, as in the training data \cite{deringer2020}, computed with GPAW \cite{gpaw} and libMBD \cite{libmbd}, gives the same directions as pseudo-MBD and the models with $n_{\max}=3$ and $4$. It is computed for one period of the ribbon, with $24$ atoms. For the slot, the MBD part is computed for the whole cell, with $1\,032$ atoms, and the PBE part is an estimate from cells of one period, with up to $30$ atoms. The slope and the force are about $4.5$ and $2.5$ times those of the model with $n_{\max}=4$, so we rely on them for the direction only.
\end{enumerate}
Sheets and slot are thus the right outcomes.
Table \ref{tab:outcomes} lists the runs. The model with $n_{\max}=2$ ends in stacks and between the sheets in all $40$ of its runs, at each of the three factors, and a larger factor only takes it there faster. The models with $n_{\max}=3$ and $4$ end in sheets and in the slot in all $40$ of theirs. In every run the conserved energy changes by less than $3\times10^{-4}$ meV/atom.

The pair term is not small here: in the model with $n_{\max}=4$ the terms of orders two, three and four contribute $+1.1$, $-3.2$ and $+1.0$ meV/\angstrom\ to the force on the flake. The direction is decided at order three, and the term of order four does not change it. The comparison is between models trained on the same data. It shows that the pair term of the model with $n_{\max}=2$ cannot be rescaled to the right outcome, and not that no pair potential reaches it.

\FloatBarrier
\subsection{Liquid phosphorus}
\label{subsec:liquid}
The liquid of P$_4$ molecules tests the models in ordinary dynamics. We simulate it at a state point of \cite{deringer2020}, at the density $1.5$ g/cm$^3$ and the temperature $1000$ K, with each of the four models. At this density the spectrum stays inside $(-1,1)$: for cells of $248$ atoms the spectral intervals of the three long-range models, with their learned polarizabilities, lie between $[-0.71,\,0.38]$ and $[-0.74,\,0.39]$.

The cell is a cube of edge $81.6$ \angstrom\ with $3\,968$ molecules, that is, $15\,872$ atoms. It consists of eight copies of a cell of $496$ molecules equilibrated at the same density and temperature, with new velocities. The time step is $1$ fs, the arithmetic is in double precision, and all forces, the long-range part included, are computed at every step. A Langevin thermostat acts for the first $5$ ps, which brings the translations, rotations and vibrations of the molecules to one temperature, and the stochastic velocity rescaling of Bussi et al. \cite{bussi2007}, with a time constant of $100$ fs, for the following $30$ ps. We analyse the last $25$ ps.
\begin{table}[h]
\centering
\small
\renewcommand{\arraystretch}{1.12}
\begin{tabular}{@{}lccccccc@{}}
\toprule
 & $P$ (GPa) & $E-E_{\mathrm{SR}}$ (meV/atom) & $T_{\mathrm{tr}}$ (K) & $T_{\mathrm{rot}}$ (K) & $T_{\mathrm{vib}}$ (K) & $D$ (\angstrom$^2$/ps) & closed P$_4$\\
\midrule
short range & $0.3943(9)$ & $0$ & $997$ & $996$ & $1002$ & $0.91$ & $3\,964$\\
$n_{\max}=2$ & $0.4309(19)$ & $-5.14(9)$ & $1006$ & $1001$ & $995$ & $0.93$ & $3\,954$\\
$n_{\max}=3$ & $0.4306(8)$ & $-5.31(8)$ & $999$ & $1002$ & $998$ & $0.90$ & $3\,957$\\
$n_{\max}=4$ & $0.4173(9)$ & $-4.74(9)$ & $1002$ & $1005$ & $995$ & $0.88$ & $3\,954$\\
\bottomrule
\end{tabular}
\caption{The liquid at $1.5$ g/cm$^3$ and $1000$ K with the four models: averages over the last $25$ ps, with the standard error of the last digits, from ten blocks, in parentheses. $P$: pressure. $E-E_{\mathrm{SR}}$: potential energy per atom relative to the short-range model. $T_{\mathrm{tr}}$, $T_{\mathrm{rot}}$, $T_{\mathrm{vib}}$: temperatures of the translations, rotations and vibrations of the molecules, with standard errors of at most $2$ K. $D$: diffusion coefficient of the centres of the molecules, from their mean squared displacement over $3$ to $10$ ps, with a standard error of $0.01$. Last column: the number of tetrahedra with all six distances below $2.7$ \angstrom\ in the last frame, out of $3\,968$.}
\label{tab:liquid}
\end{table}

\begin{figure}[h]
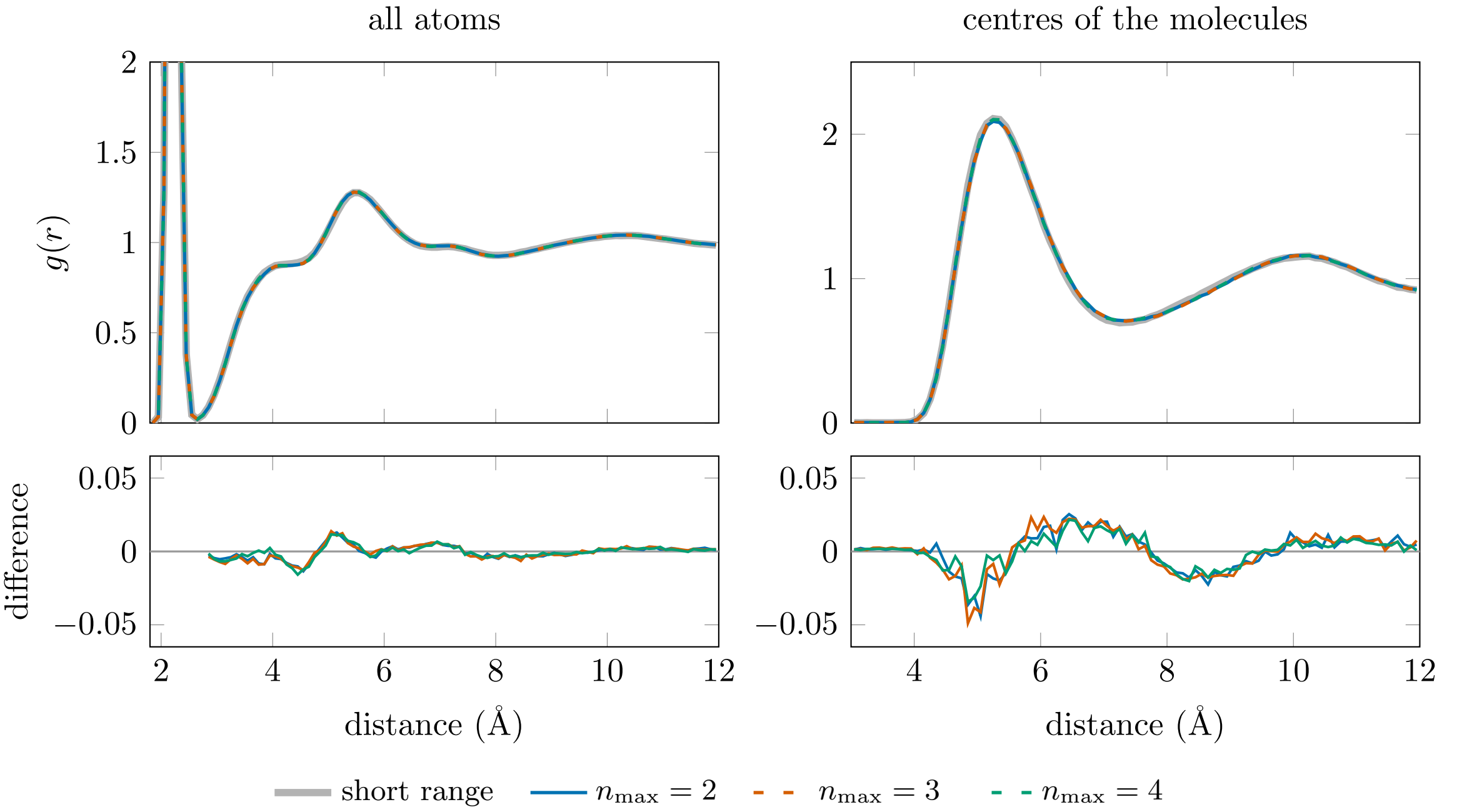

\centering


\smallskip
\ref{rdflegend}
\caption{Pair distribution functions of the liquid for the four models, from $125$ frames of the last $25$ ps, in bins of $0.1$ \angstrom. Left: all atoms; the peak of the bonds at $2.2$ \angstrom\ is cut off. Right: the centres of the molecules. Bottom: the differences from the short-range model, with standard errors of at most $0.003$ (left) and $0.012$ (right).}
\label{fig:liquid_rdf}
\end{figure}

Table \ref{tab:liquid} lists the averages. The four liquids are alike.
\begin{enumerate}[label=(\roman*)]
    \item The temperatures of the three kinds of motion of the molecules lie within $6$ K of $1000$ K.
    \item The centres of the molecules diffuse with $D=0.88$ to $0.93$ \angstrom$^2$/ps.
    \item The liquid stays molecular: in the last frame $3\,954$ to $3\,964$ of the $3\,968$ tetrahedra are closed, against $3\,961$ to $3\,967$ in the first frame of the $30$ ps.
    \item The pair distribution functions of Figure \ref{fig:liquid_rdf} coincide on the scale of the plot. Those of the long-range models differ from that of the short-range model by at most $0.016$ for the atoms and by at most $0.05$ for the centres, where the first peak of the centres rises, and from each other by at most $0.010$ and $0.020$.
\end{enumerate}

The models differ in energy and pressure. The long-range models lie $4.7$ to $5.3$ meV/atom below the short-range model, and their pressures are higher than that of the short-range model, by $0.037$ and $0.036$ GPa for $n_{\max}=2$ and $3$ and by $0.023$ GPa for $n_{\max}=4$. These are differences between separately trained models, whose short-range parts differ as well. They are not the contributions of the orders, and the liquid does not tell the orders apart.

Table \ref{tab:liquid_cost} lists the cost of a step.
\begin{table}[!ht]
\centering
\small
\renewcommand{\arraystretch}{1.12}
\begin{tabular}{@{}lcccc@{}}
\toprule
 & short range & $n_{\max}=2$ & $n_{\max}=3$ & $n_{\max}=4$\\
\midrule
time of a step (ms) & $22$ & $26$ & $51$ & $57$\\
simulated time (ns per day) & $3.9$ & $3.3$ & $1.7$ & $1.5$\\
memory (GB) & $3.7$ & $3.8$ & $4.1$ & $6.6$\\
\bottomrule
\end{tabular}
\caption{Cost of a step for the liquid of $15\,872$ atoms: time step $1$ fs, one NVIDIA H100 GPU, double precision. The time and the memory are measured in a short run of a liquid of the same size, over $480$ steps after the start, with a line of output every $10$ steps. Memory: the peak allocated on the GPU.}
\label{tab:liquid_cost}
\end{table}

\FloatBarrier
\appendix
\section{Proof of Lemma \ref{lem:angular}}
\label{app:approximation_proofs}
The function $\theta_L$ of Lemma \ref{lem:angular} is given by
\begin{equation}
    \label{eq:theta}
    \theta_L(t)^2=\frac{4}{\sqrt{\pi}}\int_0^\infty\calB_{L-2}\left(\sqrt{2}\,t\,y\right)y^2e^{-y^2}\,dy, \hspace{0.6cm} \calB_L(z)=\sum_{\ell>L}(2\ell+1)\,j_\ell(z)^2
\end{equation}
where $j_\ell$ are the spherical Bessel functions. We restate the lemma. Here $\tau$ is the constant of Theorem \ref{thm:near_far}, and $P_{>L}$ is the projection defined at the beginning of Section \ref{subsec:one_variable_error}.
\newtheorem*{lemmaangular}{Lemma \ref{lem:angular}}
\begin{lemmaangular}[Angular error]
    For $L\geq 2$ let $\theta_L:[0,\infty)\to[0,1]$ be the function given by Eq. \eqref{eq:theta}. Then $\theta_L(0)=0$, $\theta_L(t)\to 1$ as $t\to\infty$, and
    \begin{align*}
        \theta_L(t)^2\leq\frac{3\,t^{2L-2}}{(2L-3)!!} \hspace{0.3cm} \text{for } t^2\leq L, \hspace{1.2cm} \theta_L(t)^2\leq 6\cdot 4^{-L}+2\,e^{-(L/8t)^2} \hspace{0.3cm} \text{for } t>0
    \end{align*}
    \begin{enumerate}[label=(\roman*)]
        \item Every entry $f=T_\eta(\cdot-\ba)_{ij}$ of a shifted coupling satisfies $\norm{P_{>L}f}_{L^2}\leq\tau\,\theta_L(\eta|\ba|)$.
        \item Every product of two entries $f=T_\eta(\cdot-\ba)_{ij}$ and $h=T_\eta(\cdot-\ba')_{kl}$ satisfies
        \begin{align*}
            \norm{P_{>2L}(fh)}_{L^2}\leq c_\infty\tau\left[\theta_L(\eta|\ba|)+\theta_L(\eta|\ba'|)\right], \hspace{0.6cm} c_\infty=\frac{4}{3\sqrt{2\pi}\,\so^3}
        \end{align*}
    \end{enumerate}
\end{lemmaangular}
\begin{proof}[Proof of Lemma \ref{lem:angular}]
    (i) The Fourier transform commutes with rotations and hence with $P_{>L}$. By Plancherel's theorem,
    \begin{align*}
        \norm{P_{>L}f}_{L^2}^2=\frac{1}{(2\pi)^3}\int_0^\infty\norm{P_{>L}\hat{f}(k\,\cdot\,)}_{L^2(\bbS^2)}^2\,k^2\,dk
    \end{align*}
    where on the right $P_{>L}$ acts on functions on the unit sphere $\bbS^2$. By Eq. \eqref{eq:shifted_coupling},
    \begin{align*}
        \hat{f}(k\hat{\bk})=A(k\hat{\bk})\,e_k(\hat{\bk}), \hspace{0.6cm} A=\hat{T_\eta}(\cdot)_{ij}, \hspace{0.6cm} e_k(\hat{\bk})=e^{-\ii k\hat{\bk}\cdot\ba}
    \end{align*}
    On the sphere $|\bk|=k$, $A$ is a spherical harmonic of degree $2$ with $|A|\leq\frac{8\pi}{3}e^{-\so^2k^2/2}$, and its product with spherical harmonics of degree at most $L-2$ is a sum of spherical harmonics of degree at most $L$ \cite[Ch.~IV, Thm.~2.1]{stein_weiss}. Hence $P_{>L}(A\,e_k)=P_{>L}(A\,P_{>L-2}\,e_k)$, and
    \begin{align*}
        \norm{P_{>L}\hat{f}(k\,\cdot\,)}_{L^2(\bbS^2)}^2\leq\left(\frac{8\pi}{3}\right)^2e^{-\so^2k^2}\,\norm{P_{>L-2}\,e_k}_{L^2(\bbS^2)}^2
    \end{align*}
    By the plane-wave expansion in the proof of Theorem \ref{thm:shift},
    \begin{align*}
        e_k(\hat{\bk})=\sum_{\ell\geq 0}e_{k,\ell}(\hat{\bk}), \hspace{0.6cm} e_{k,\ell}(\hat{\bk})=4\pi\,(-\ii)^\ell j_\ell(k|\ba|)\sum_mY_\ell^m(\hat{\ba})\,Y_\ell^m(\hat{\bk})
    \end{align*}
    The $Y_\ell^m$ are orthonormal on $\bbS^2$, and $\sum_mY_\ell^m(\hat{\ba})^2=\frac{2\ell+1}{4\pi}$ by the addition theorem, so
    \begin{align*}
        \norm{e_{k,\ell}}_{L^2(\bbS^2)}^2=(4\pi)^2j_\ell(k|\ba|)^2\sum_mY_\ell^m(\hat{\ba})^2=4\pi\,(2\ell+1)\,j_\ell(k|\ba|)^2
    \end{align*}
    Summing over $\ell>L$ gives
    \begin{equation}
        \label{eq:plane_wave_tail}
        \norm{P_{>L}\,e_k}_{L^2(\bbS^2)}^2=\sum_{\ell>L}\norm{e_{k,\ell}}_{L^2(\bbS^2)}^2=4\pi\,\calB_L(k|\ba|)
    \end{equation}
    We use Eq. \eqref{eq:plane_wave_tail} with $L-2$ in place of $L$, integrate over $k$ and substitute $k=y/\so$, where $|\ba|/\so=\sqrt{2}\,\eta|\ba|$,
    \begin{align*}
        \norm{P_{>L}f}_{L^2}^2\leq\frac{32}{9}\int_0^\infty\calB_{L-2}(k|\ba|)\,e^{-\so^2k^2}\,k^2\,dk=\frac{8\sqrt{\pi}}{9\so^3}\,\theta_L(\eta|\ba|)^2
    \end{align*}
    and it remains to show that $\tau^2=\frac{8\sqrt{\pi}}{9\so^3}$. Both $T_\eta(\br)$ and $\hat{T_\eta}(\bk)$ are multiples of matrices of the form $\hat{\mathbf{x}}\hat{\mathbf{x}}^T-\frac13I$, whose spectral and Frobenius norms have a fixed ratio, so Plancherel's theorem for the entries of $T_\eta$ gives
    \begin{align*}
        \tau^2=\int\norm{T_\eta(\br)}_2^2\,d\br=\frac{1}{(2\pi)^3}\int\norm{\hat{T_\eta}(\bk)}_2^2\,d\bk=\frac{32}{9}\int_0^\infty e^{-\so^2k^2}k^2\,dk=\frac{8\sqrt{\pi}}{9\so^3}
    \end{align*}

    We now prove the bounds on $\theta_L$. Since $|e_k|=1$, the sum of the squared norms of all parts of $e_k$ is $4\pi$, so $\calB_L\leq 1$, and $\theta_L\leq 1$ because $\frac{4}{\sqrt{\pi}}\int_0^\infty y^2e^{-y^2}\,dy=1$. Since $j_\ell(0)=0$ for $\ell\geq 1$, we have $\calB_{L-2}(0)=0$ and $\theta_L(0)=0$. Moreover $j_\ell(z)\to 0$ as $z\to\infty$, so $\calB_L(z)\to 1$, and $\theta_L(t)\to 1$ as $t\to\infty$ by dominated convergence. For the first bound we use $|j_\ell(z)|\leq z^\ell/(2\ell+1)!!$ and $\frac{4}{\sqrt{\pi}}\int_0^\infty y^{2\ell+2}e^{-y^2}\,dy=2^{-\ell}\,(2\ell+1)!!$,
    \begin{align*}
        \theta_L(t)^2\leq\sum_{\ell\geq L-1}\frac{(2\ell+1)\,(2t^2)^{\ell}}{\left((2\ell+1)!!\right)^2}\cdot\frac{(2\ell+1)!!}{2^{\ell}}=\sum_{\ell\geq L-1}\frac{t^{2\ell}}{(2\ell-1)!!}
    \end{align*}
    The ratio of consecutive terms is $t^2/(2\ell+1)\leq L/(2L-1)\leq\frac23$ for $t^2\leq L$, so the sum is at most three times its first term. For the second bound, $\ln\left[(2\ell+1)!!\right]\geq\int_0^\ell\ln(2x+1)\,dx$ gives $(2\ell+1)!!\geq\sqrt{2\ell+1}\,\left((2\ell+1)/e\right)^{\ell}$, hence $(2\ell+1)\,j_\ell(z)^2\leq\left(ez/(2\ell+1)\right)^{2\ell}\leq 4^{-\ell}$ for $\ell\geq L-1$ and $z\leq\frac{2L-1}{2e}$, and therefore $\calB_{L-2}(z)\leq\frac{16}{3}\,4^{-L}$ for these $z$. Using $\calB_{L-2}\leq 1$ for the remaining $z$, that is, for $y>x=\frac{2L-1}{2\sqrt{2}\,e\,t}$,
    \begin{align*}
        \theta_L(t)^2\leq\frac{16}{3}\,4^{-L}+\frac{4}{\sqrt{\pi}}\int_x^\infty y^2e^{-y^2}\,dy=\frac{16}{3}\,4^{-L}+\frac{2x}{\sqrt{\pi}}\,e^{-x^2}+\operatorname{erfc}(x)
    \end{align*}
    Here $\operatorname{erfc}(x)\leq e^{-x^2}$ and $1+\frac{2x}{\sqrt{\pi}}\leq e^{2x/\sqrt{\pi}}\leq e^{2/\pi}e^{x^2/2}\leq 2\,e^{x^2/2}$, so the last two terms are at most $2\,e^{-x^2/2}$, and $x^2/2\geq(L/8t)^2$ because $2L-1\geq\frac32L$ and $e\leq 3$.

    (ii) Write $f_{\leq L}=P_{\leq L}f$ and $f_{>L}=P_{>L}f$, and likewise for $h$. The product $f_{\leq L}\,h_{\leq L}$ has angular momentum at most $2L$, so
    \begin{align*}
        \norm{P_{>2L}(fh)}_{L^2}\leq\norm{fh-f_{\leq L}\,h_{\leq L}}_{L^2}\leq\norm{f_{>L}}_{L^2}\norm{h}_{L^\infty}+\norm{f_{\leq L}}_{L^\infty}\norm{h_{>L}}_{L^2}
    \end{align*}
    Both sup norms are at most $c_\infty$. Indeed, for $g=h$ and for $g=f_{\leq L}$, the Cauchy--Schwarz inequality on each sphere gives
    \begin{align*}
        \norm{g}_{L^\infty}&\leq\frac{1}{(2\pi)^3}\int|\hat{g}(\bk)|\,d\bk\leq\frac{1}{(2\pi)^3}\int_0^\infty\sqrt{4\pi}\,\norm{\hat{g}(k\,\cdot\,)}_{L^2(\bbS^2)}\,k^2\,dk\\
        &\leq\frac{1}{(2\pi)^3}\int_0^\infty 4\pi\cdot\frac{8\pi}{3}\,e^{-\so^2k^2/2}\,k^2\,dk=c_\infty
    \end{align*}
    With (i), this gives (ii).
\end{proof}

\section{Numerical evaluation of the radial error}
\label{app:radial_test}
This appendix defines the errors listed in Table \ref{tab:radial} and describes how they are computed. We use units in which $\eta=1$.

\textit{The errors.} Let $F=T_\eta(\cdot-\ba)_{ij}\,T_\eta(\cdot-\ba')_{kl}$ be a product of two entries. Eq. \eqref{eq:angular_radial} splits its distance from $\mathcal{W}$ into an angular and a radial error, and we measure both relative to the norm of $F$,
\begin{align*}
    \rho_{\mathrm{ang}}(F)=\frac{\norm{P_{>\lmax}F}_{L^2}}{\norm{F}_{L^2}}, \hspace{0.6cm} \rho_{\mathrm{rad}}(F)=\frac{\operatorname{dist}_{L^2}\left(P_{\leq\lmax}F,\,\mathcal{W}\right)}{\norm{F}_{L^2}}
\end{align*}
The quantity $\rho_{\mathrm{rad}}(a_0)$ of Table \ref{tab:radial} is the supremum of $\rho_{\mathrm{rad}}(F)$ over all centres with $|\ba|,|\ba'|\leq a_0$ and all indices $i,j,k,l$. The last two rows of the table list the supremum of $\rho_{\mathrm{ang}}(F)$ over the same set.

Both errors can be written in terms of the components of $F$ in spherical harmonics,
\begin{align*}
    F(\bu)=\sum_{\ell\geq 0}\sum_{m=-\ell}^{\ell}F_{\ell m}(u)\,Y_\ell^m(\hat{\bu}), \hspace{0.6cm} F_{\ell m}(u)=\int_{\bbS^2}F(u\,\omega)\,Y_\ell^m(\omega)\,d\omega
\end{align*}
where $u=|\bu|$. For a function $g$ of the radius let $\norm{g}_{\mathrm{rad}}^2=\int_0^\infty g(u)^2\,u^2\,du$. The spherical harmonics are orthonormal, so
\begin{align*}
    \norm{P_{\leq\lmax}F}_{L^2}^2=\sum_{\ell\leq\lmax}\sum_m\norm{F_{\ell m}}_{\mathrm{rad}}^2, \hspace{0.6cm} \norm{P_{>\lmax}F}_{L^2}^2=\norm{F}_{L^2}^2-\norm{P_{\leq\lmax}F}_{L^2}^2
\end{align*}
which gives the angular error. For the radial error, recall that in the channel $(\ell,m)$ the functions of the finite basis are products of $Y_\ell^m(\hat{\bu})$ with the radial functions
\begin{align*}
    u^\ell e^{-u^2/2s_i^2}, \hspace{0.3cm} 0\leq i\leq\Ns-1, \hspace{0.9cm} u^{\ell+2p}e^{-u^2/2\smin^2}, \hspace{0.3cm} 1\leq p\leq\Pmax
\end{align*}
where the second family spans, together with the first ladder rung, the same space as the derivative rungs. Let $\mathcal{W}_\ell$ be the span of these $\Ns+\Pmax$ radial functions, and $\Pi_\ell$ the orthogonal projection onto $\mathcal{W}_\ell$ with respect to $\norm{\cdot}_{\mathrm{rad}}$. A function in $\mathcal{W}$ can be chosen independently in each channel, so the best approximation of $P_{\leq\lmax}F$ in $\mathcal{W}$ has the radial part $\Pi_\ell F_{\ell m}$ in the channel $(\ell,m)$, and
\begin{equation}
    \label{eq:radial_error_channels}
    \operatorname{dist}_{L^2}\left(P_{\leq\lmax}F,\,\mathcal{W}\right)^2=\sum_{\ell\leq\lmax}\sum_m\norm{F_{\ell m}-\Pi_\ell F_{\ell m}}_{\mathrm{rad}}^2
\end{equation}
We call $F_{\ell m}-\Pi_\ell F_{\ell m}$ the \textit{radial residual} of $F$ in the channel $(\ell,m)$. It is what remains of $F_{\ell m}$ after its least-squares approximation by the radial functions above.

\textit{Reduction to three parameters.} Neither error changes when $F$ is composed with a rotation $R$, since rotations preserve the $L^2$ norm and map both $\mathcal{W}$ and the range of $P_{\leq\lmax}$ onto themselves. The coupling satisfies $T_\eta(R\bu-R\ba)=R\,T_\eta(\bu-\ba)\,R^T$ for every point $\bu$. Hence the product for the rotated centres $R\ba$ and $R\ba'$, composed with $R$, is
\begin{align*}
    T_\eta(R\bu-R\ba)_{ij}\,T_\eta(R\bu-R\ba')_{kl}=\left[\mathbf{f}_i^T\,T_\eta(\bu-\ba)\,\mathbf{f}_j\right]\left[\mathbf{f}_k^T\,T_\eta(\bu-\ba')\,\mathbf{f}_l\right], \hspace{0.6cm} \mathbf{f}_i=R^T\mathbf{e}_i
\end{align*}
where $\mathbf{e}_1,\mathbf{e}_2,\mathbf{e}_3$ are the coordinate unit vectors. Rotating both centres therefore has the same effect on the errors as keeping them fixed and taking the entries of the two couplings in the orthonormal frame $(\mathbf{f}_1,\mathbf{f}_2,\mathbf{f}_3)$. It thus suffices to consider the centres
\begin{align*}
    \ba=(0,0,r), \hspace{0.6cm} \ba'=r'(\sin\gamma,0,\cos\gamma), \hspace{0.6cm} 0\leq r'\leq r\leq a_0, \hspace{0.6cm} 0\leq\gamma\leq\pi
\end{align*}
and, for each of them, the products
\begin{equation}
    \label{eq:frame_product}
    F=\left[\mathbf{f}_i^T\,T_\eta(\cdot-\ba)\,\mathbf{f}_j\right]\left[\mathbf{f}_k^T\,T_\eta(\cdot-\ba')\,\mathbf{f}_l\right]
\end{equation}
for all orthonormal frames $(\mathbf{f}_1,\mathbf{f}_2,\mathbf{f}_3)$ and all indices $i,j,k,l$.

\textit{One pair of centres.} Fix $r$, $r'$ and $\gamma$, and let $F_1,\dots,F_{36}$ be the products of the six distinct entries of $T_\eta(\cdot-\ba)$ with those of $T_\eta(\cdot-\ba')$. Every product of the form \eqref{eq:frame_product} is a combination $F=\sum_cx_cF_c$, with coefficients $x_c$ that are polynomials in the components of the frame vectors. Projections are linear, so each of the squared norms above is a quadratic form in the coefficients $x_c$. With the $36\times 36$ matrices
\begin{align*}
    N_{cc'}&=\int_{\R^3}F_c\,F_{c'}\,d\bu\\
    N^{\leq}_{cc'}&=\sum_{\ell\leq\lmax}\sum_m\int_0^\infty F_{c,\ell m}\,F_{c',\ell m}\,u^2\,du\\
    G_{cc'}&=\sum_{\ell\leq\lmax}\sum_m\int_0^\infty\left(F_{c,\ell m}-\Pi_\ell F_{c,\ell m}\right)\left(F_{c',\ell m}-\Pi_\ell F_{c',\ell m}\right)u^2\,du
\end{align*}
we therefore have
\begin{align*}
    \norm{F}_{L^2}^2=x^TNx, \hspace{0.6cm} \norm{P_{\leq\lmax}F}_{L^2}^2=x^TN^{\leq}x, \hspace{0.6cm} \operatorname{dist}_{L^2}\left(P_{\leq\lmax}F,\,\mathcal{W}\right)^2=x^TGx
\end{align*}
where the last equality follows from Eq. \eqref{eq:radial_error_channels}. Hence
\begin{equation}
    \label{eq:error_ratios}
    \rho_{\mathrm{rad}}(F)=\left(\frac{x^TGx}{x^TNx}\right)^{1/2}, \hspace{0.6cm} \rho_{\mathrm{ang}}(F)=\left(\frac{x^T\left(N-N^{\leq}\right)x}{x^TNx}\right)^{1/2}
\end{equation}
The matrices depend on the centres, and $G$ also on the parameters of the basis. The frame enters only through $x$.

\textit{Quadrature.} The entries of $N$, $N^{\leq}$ and $G$ are integrals over $\R^3$ or over the radius, which we compute by quadrature in the radius $u$ and on the sphere of directions. Let $u_n$ and $w_n$ be the nodes and weights of the rule in the radius, $\omega_d$ and $v_d$ the directions and weights of the rule on the sphere, and
\begin{align*}
    \left\langle g,h\right\rangle=\sum_nw_n\,u_n^2\,g(u_n)\,h(u_n)\approx\int_0^\infty g(u)\,h(u)\,u^2\,du
\end{align*}
The components of the products and the three matrices are computed as
\begin{align*}
    F_{c,\ell m}(u_n)&=\sum_dv_d\,F_c(u_n\omega_d)\,Y_\ell^m(\omega_d)\\
    N_{cc'}&=\sum_nw_n\,u_n^2\sum_dv_d\,F_c(u_n\omega_d)\,F_{c'}(u_n\omega_d)\\
    N^{\leq}_{cc'}&=\sum_{\ell\leq\lmax}\sum_m\left\langle F_{c,\ell m},\,F_{c',\ell m}\right\rangle\\
    G_{cc'}&=\sum_{\ell\leq\lmax}\sum_m\left\langle F_{c,\ell m}-\Pi_\ell F_{c,\ell m},\,F_{c',\ell m}-\Pi_\ell F_{c',\ell m}\right\rangle
\end{align*}
Here $\Pi_\ell$ is taken with respect to $\left\langle\cdot,\cdot\right\rangle$, that is,
\begin{align*}
    \Pi_\ell\,g=\sum_{b=1}^{\Ns+\Pmax}\left\langle g_{\ell b},\,g\right\rangle g_{\ell b}
\end{align*}
where $g_{\ell 1},\dots,g_{\ell,\Ns+\Pmax}$ is a basis of $\mathcal{W}_\ell$ that is orthonormal with respect to $\left\langle\cdot,\cdot\right\rangle$. We obtain it by a QR factorisation of the matrix with the entries $\sqrt{w_n}\,u_n\,g(u_n)$, where $g$ runs over the $\Ns+\Pmax$ radial functions that span $\mathcal{W}_\ell$.

The rule in the radius is the Gauss--Legendre rule with $14$ nodes on each of the $37$ intervals $[e_{k-1},e_k]$, where
\begin{align*}
    e_k=\frac{k}{4}, \hspace{0.3cm} 0\leq k\leq 24, \hspace{0.9cm} e_{24+k}=6\cdot 1.25^{k}, \hspace{0.3cm} 1\leq k\leq 13
\end{align*}
This gives $518$ radii. The first $24$ intervals cover $[0,6]$, where the products vary on the scale of the damping length, and the others the smooth tail up to $e_{37}\approx 109$. Since $\norm{T_\eta(\br)}_2\leq 2/r^3$, every product \eqref{eq:frame_product} with $|\ba|,|\ba'|\leq 2$ satisfies $|F(\bu)|\leq 4/(u-2)^6$ for $u>2$, and the part of its squared norm beyond $e_{37}$, which we neglect, is below $10^{-16}$. The rule on the sphere is the product of the Gauss--Legendre rule with $48$ nodes in the cosine of the polar angle and of $96$ equally spaced azimuths.

\textit{All frames.} For a symmetric $3\times 3$ matrix $T$,
\begin{align*}
    \mathbf{f}_i^T\,T\,\mathbf{f}_j=\sum_{\mu\leq\nu}y^{ij}_{\mu\nu}\,T_{\mu\nu}, \hspace{0.6cm} y^{ij}_{\mu\nu}=\begin{cases}(\mathbf{f}_i)_\mu(\mathbf{f}_j)_\mu, & \mu=\nu\\[2pt] (\mathbf{f}_i)_\mu(\mathbf{f}_j)_\nu+(\mathbf{f}_i)_\nu(\mathbf{f}_j)_\mu, & \mu<\nu\end{cases}
\end{align*}
where $(\mathbf{f}_i)_\mu$ is the component $\mu$ of $\mathbf{f}_i$. If $F_c$ is the product of the entry $\mu\nu$ of $T_\eta(\cdot-\ba)$ with the entry $\mu'\nu'$ of $T_\eta(\cdot-\ba')$, the product \eqref{eq:frame_product} therefore has the coefficients
\begin{align*}
    x_c=y^{ij}_{\mu\nu}\,y^{kl}_{\mu'\nu'}
\end{align*}
For the centres given by $r$, $r'$ and $\gamma$ we compute
\begin{equation}
    \label{eq:max_frames}
    \rho_{\mathrm{rad}}(r,r',\gamma)=\max_{i,j,k,l}\ \max_{\mathbf{f}_1,\mathbf{f}_2,\mathbf{f}_3}\left(\frac{x^TGx}{x^TNx}\right)^{1/2}
\end{equation}
where the inner maximum is over all orthonormal frames, and in the same way $\rho_{\mathrm{ang}}(r,r',\gamma)$ with $N-N^{\leq}$ in place of $G$, and $\delta_{\mathrm{rad}}(r,r',\gamma)$ with $(x^TGx)^{1/2}$ in place of the ratio.

Two symmetries reduce the search. The inner maximum does not change when a permutation of $\{1,2,3\}$ is applied to the indices, since relabelling the vectors of a frame gives another frame, nor when $i$ is exchanged with $j$ or $k$ with $l$, since the couplings are symmetric. This leaves the eight choices
\begin{align*}
    (ij)(kl)\in\left\{(11)(11),\ (11)(22),\ (11)(12),\ (11)(23),\ (12)(11),\ (12)(33),\ (12)(12),\ (12)(13)\right\}
\end{align*}
Reversing a frame vector changes $F$ at most by a sign, so it suffices to take the frames $\mathbf{f}_i=R(\mathbf{t})\,\mathbf{e}_i$, where $R(\mathbf{t})$ is the rotation by the angle $|\mathbf{t}|$ about the axis $\mathbf{t}\in\R^3$. For each of the eight choices we maximise the ratio over $\mathbf{t}$ by the Nelder--Mead method, starting from $\mathbf{t}=\mathbf{0}$ and from five random points.

\textit{All centres.} For each $a_0$ let
\begin{align*}
    \mathcal{S}(a_0)=\ &\left\{(r,r',\gamma)\,:\,r,r'\in\left\{0,\tfrac12,\tfrac34,1\right\}a_0,\ \ r'\leq r,\ \ \gamma\in\{0,15,30,45,60,90,135,180\}^\circ\right\}\\
    \cup\ &\left\{(a_0,a_0,\gamma)\,:\,\gamma\in\{2.5,5,7.5,10,20,25,35,40,50,75,105,120,150,165,172.5\}^\circ\right\}
\end{align*}
The angle plays no role when $r'=0$, so these are $67$ different pairs of centres. In place of the supremum $\rho_{\mathrm{rad}}(a_0)$ over all centres, Table \ref{tab:radial} lists
\begin{equation}
    \label{eq:max_centres}
    \max_{(r,r',\gamma)\in\mathcal{S}(a_0)}\rho_{\mathrm{rad}}(r,r',\gamma)
\end{equation}
Its last two rows are the same maxima of $\rho_{\mathrm{ang}}(r,r',\gamma)$, and the values of $\delta_{\mathrm{rad}}(a_0)$ quoted in Section \ref{subsec:one_variable_error} the same maxima of $\delta_{\mathrm{rad}}(r,r',\gamma)$. For the parameters of the first row, $\rho_{\mathrm{rad}}(r,r',\gamma)$ never increases with $\gamma$ on $\mathcal{S}(a_0)$, and $\rho_{\mathrm{rad}}(r,r',0)$ increases with $r$ and with $r'$, so the maximum \eqref{eq:max_centres} is $\rho_{\mathrm{rad}}(a_0,a_0,0)$. With $\lmax=4$ in place of $8$, the first row of the table reads $0.0049$, $0.086$ and $1.7$.

\textit{Accuracy.} With intervals of length $1/5$ on $[0,6]$ and $20$ nodes on every interval, that is, with $860$ radii, and with $72\times 144$ directions, the three entries $\rho_{\mathrm{rad}}(a_0,a_0,0)$ of the first row change by less than $10^{-5}$ of their value. For $(r,r',\gamma)=(1,1,0)$, $(1,\tfrac34,45^\circ)$, $(2,2,30^\circ)$ and $(\tfrac12,\tfrac14,135^\circ)$, with the parameters of the first row and with $q=1.44$, the maximum in Eq. \eqref{eq:max_frames} agrees with the largest value of the ratio over $40\,000$ random rotations and all indices to within $2\times 10^{-4}$ of its value.

\textit{Condition numbers.} The last column of Table \ref{tab:radial} is the condition number of the matrix with the entries $M_{bb'}/\sqrt{M_{bb}M_{b'b'}}$, where
\begin{align*}
    M_{bb'}=\int_0^\infty k^{2p}e^{-s^2k^2/2}\,k^{2p'}e^{-s'^2k^2/2}\,k^2\,dk=\frac12\,\Gamma\left(p+p'+\tfrac32\right)\left(\frac{2}{s^2+s'^2}\right)^{p+p'+3/2}
\end{align*}
Here $b=(s,p)$ and $b'=(s',p')$ run over the ladder rungs $(s_i,0)$, $0\leq i\leq\Ns-1$, and the derivative rungs $(\smin,p)$, $1\leq p\leq\Pmax$, and $k^{2p}e^{-s^2k^2/2}$ is the radial part of the transform of the basis function with $\ell=0$. We compute the condition number with $60$ digits.

\bibliography{ref}
\bibliographystyle{unsrt}

\end{document}